\documentclass[a4paper,11pt]{article}
\usepackage{portalgons-arxiv}
\usepackage{tikz}
\usetikzlibrary{arrows.meta,decorations.markings}
\usepackage{xspace}

\newcounter{ctr}
\loop
 \stepcounter{ctr}
 \expandafter\edef\csname c\Alph{ctr}\endcsname{\noexpand\mathcal{\Alph{ctr}}}
 \expandafter\edef\csname b\alph{ctr}\endcsname{\noexpand\mathbf{\alph{ctr}}}
 \expandafter\edef\csname b\Alph{ctr}\endcsname{\noexpand\mathbf{\Alph{ctr}}}
\ifnum\thectr<26
\repeat

\newcommand{\diam}{\mathrm{diam}}
\newcommand{\dist}{\mathrm{dist}}

\newcommand{\Area}{\mathrm{Area}}

\renewcommand{\leq}{\leqslant}
\renewcommand{\geq}{\geqslant}
\renewcommand{\rho}{\varrho}

\newcommand{\eps}{\varepsilon}
\renewcommand{\to}{\rightarrow}

\newcommand{\rli}[1]{\textcolor{blue}{{\textbf{R:}} #1}}

\newcommand{\ol}[1]{\overline{#1}}

\newcommand{\ii}{\item}
\newcommand{\RR}{\mathbb R}

\newcommand{\apo}{\widetilde{O}}

\newcommand{\pwvis}{\text{PWVIS}}
\newcommand{\wvis}{\text{WVIS}}
\newcommand{\vis}{\text{VIS}}

\newcommand{\pa}{\pi}

\title{Computing the geodesic diameter of portalgons}
\author{Yihe Gao\thanks{Carnegie Mellon University, Pittsburgh, United States.}
  \and S\'andor Kisfaludi-Bak\thanks{Department of Computer Science, Aalto University, Espoo, Finland. Supported by the Research Council of Finland, Grant 363444.}
  \and Roger Lid\'on\thanks{Polytechnic University of Catalonia, Barcelona, Spain.}}
\date{}

\begin{document}

\maketitle

\begin{abstract}
    Diameter is one of the fundamental measures of a metric space, and its computation in continuous settings remains a challenging algorithmic problem. We give algorithms to compute the geodesic diameter of polygonal surfaces, more precisely portalgons, which are surfaces obtained by gluing triangles.
    
    We prove that the diameter of any portalgon can be computed in polynomial time on a real RAM equipped with a square root operation. The key to our algorithm is a topological argument that yields a polynomial bound on the number of edge sequences that shortest paths can traverse. This is followed by optimization of the (squared) distance function over a set defined by a multivariate expression involving addition, multiplication, and square roots of constant size. To optimize over such sets, we propose a technique to convert them into Boolean expressions of polynomial inequalities.

    To obtain more efficient algorithms, we study $(1-\varepsilon)$-approximations for any $\varepsilon>0$. We give an FPTAS for the diameter of portalgons with truly subquadratic (or even near-linear) dependence on the input size under three conditions, all of which can be met by some triangulation of any portalgon. In particular, for fixed $\varepsilon>0$ our algorithm achieves near-linear running time for polygons with holes as well as for surfaces of constant Euler genus that can be immersed into Euclidean space whose triangulation has constant aspect ratio.
\end{abstract}

\noindent\textbf{2012 ACM Subject Classification} Theory of computation~\(\rightarrow\)~Computational geometry

\noindent\textbf{Keywords and phrases} Geodesic diameter, polyhedral surfaces, portalgons, approximation algorithms

%\tableofcontents

\section{Introduction}
\suppressfloats[t]

The diameter of a metric space is the supremum of its distance function. It is a basic global
measure of a metric space or shape, and computing it has been a central problem in both discrete
and continuous settings.
In a connected, unweighted, undirected graph with $n$ vertices and $m$ edges, running breadth-first
search from every vertex computes the diameter in $O(nm)$ time, which is quadratic when $m=O(n)$.
Under the Orthogonal Vectors Hypothesis (OVH), even distinguishing diameter $2$ from diameter $3$
in unweighted undirected graphs with $\widetilde O(n)$ edges\footnote{Throughout, $\widetilde O$ suppresses factors polylogarithmic in $n$ and,
when applicable, in $1/\varepsilon$.} requires
$n^{2-o(1)}$ time~\cite{RodittyWilliamsDiameter,BringmannEtAlDiameterOV}.
This rules out a truly subquadratic $(3/2-\eta)$-approximation for any fixed $\eta>0$.

For graphs embeddable on surfaces of bounded Euler genus and, more generally, for graphs excluding a
fixed minor, it is possible to break the quadratic barrier for exact diameter
computation~\cite{KlukEtAlDiameter,VCdimpaper,WeightedMinorFreeDiameter}.
Cabello~\cite{CabelloPlanarDiameter} gave the first truly subquadratic algorithm for exact planar
diameter. Gawrychowski, Kaplan, Mozes, Sharir, and Weimann~\cite{PlanarGraphDiameter} improved the
running time, and a recent preprint by Zheng and Prigan~\cite{ZhengPriganPlanarDiameter} gives the
best known bound of $\widetilde O(n^{3/2})$ for real-weighted planar digraphs.
For fixed $\varepsilon>0$, a $(1+\varepsilon)$-approximation takes near-linear time in weighted
undirected planar graphs~\cite{planarGraphDiamApprox}.
W\l{}odarczyk~\cite{GraphDiamApprox} gives a near-linear-time approximation scheme for weighted
graphs excluding a fixed apex graph as a minor. This covers graphs embeddable on any surface of
fixed Euler genus.

These results make it natural to ask whether truly subquadratic algorithms also exist for continuous settings, such as for computing the
diameter of simple convex shapes or polygonal surfaces. With ordinary Euclidean distance, a
convex polytope has the same diameter as its vertex set.
The diameter of a convex $n$-gon given in cyclic order can be computed in $O(n)$ time by scanning
antipodal pairs~\cite{ShamosThesis}, and the diameter of $n$ points in $\mathbb R^3$ can be computed
deterministically in $O(n\log n)$ time~\cite{RamosDiameter3D}. Exact algorithms remain truly
subquadratic in any fixed dimension~\cite{YaoFixedDimensionalDiameter}. In high-dimensional
Euclidean space, Saha, Xu, and Ye~\cite{SahaXuYeFurthestPair} build on earlier hardness
results~\cite{ChenFurthestPair} to show that exact diameter requires $n^{2-o(1)}$ time under OVH.

However, when paths must stay within a polygonal domain or on a polygonal surface, computing
the geodesic diameter poses additional combinatorial and computational-model difficulties.
The known bounds for exact diameter on polygonal surfaces remain far from those for embedded
graphs. In a polygonal domain, the geodesic distance between two points is the length of a
shortest path contained in the domain. In a simple polygon, a diametral pair can be chosen among
the vertices. Chazelle~\cite{ChazellePolygonCut} gave a quadratic-time algorithm for this case,
and Hershberger and Suri~\cite{HershbergerSuriDiameter} later obtained a linear-time algorithm.
In a polygonal domain with holes, both endpoints of a diametral pair can lie strictly in the
interior of the domain. Bae and Chwa~\cite{BaeChwaFarthestSite} gave a farthest-site Voronoi
diagram that can be used to find a diametral pair among a prescribed finite set of points.
Bae, Korman, and Okamoto~\cite{ExactDiameterPolygonalDomain} gave the first exact algorithms for
the diameter of an $n$-vertex polygonal domain with $k$ holes, running in $O(n^{7.73})$ or
$O(n^7(\log n+k))$ time.

% The effect of holes also shows up in shortest-path queries. In simple polygons, a linear-space
% data structure answers exact distance queries between arbitrary points in $O(\log n)$
% time~\cite{GuibasHershbergerShortestPathQueries}, and the region visible from a segment can be
% computed in linear time given a triangulation~\cite{GuibasEtAlPolygonVisibility}.
% For polygonal domains with holes, de Berg, Miltzow, and Staals~\cite{DeBergMiltzowStaalsShortestPathQueries}
% use $O(n^{10+\delta})$ space for $O(\log n)$ distance queries between arbitrary points, for any
% fixed $\delta>0$.

Beyond planar polygonal domains, a classical setting for intrinsic (geodesic) diameter is the
boundary of a convex polyhedron in $\mathbb R^3$. One can also consider possibly nonconvex
polyhedral surfaces, or more generally polygonal surfaces specified intrinsically by gluing
polygons. This gives a common and far-reaching generalization of polygonal domains and polyhedral
surfaces.

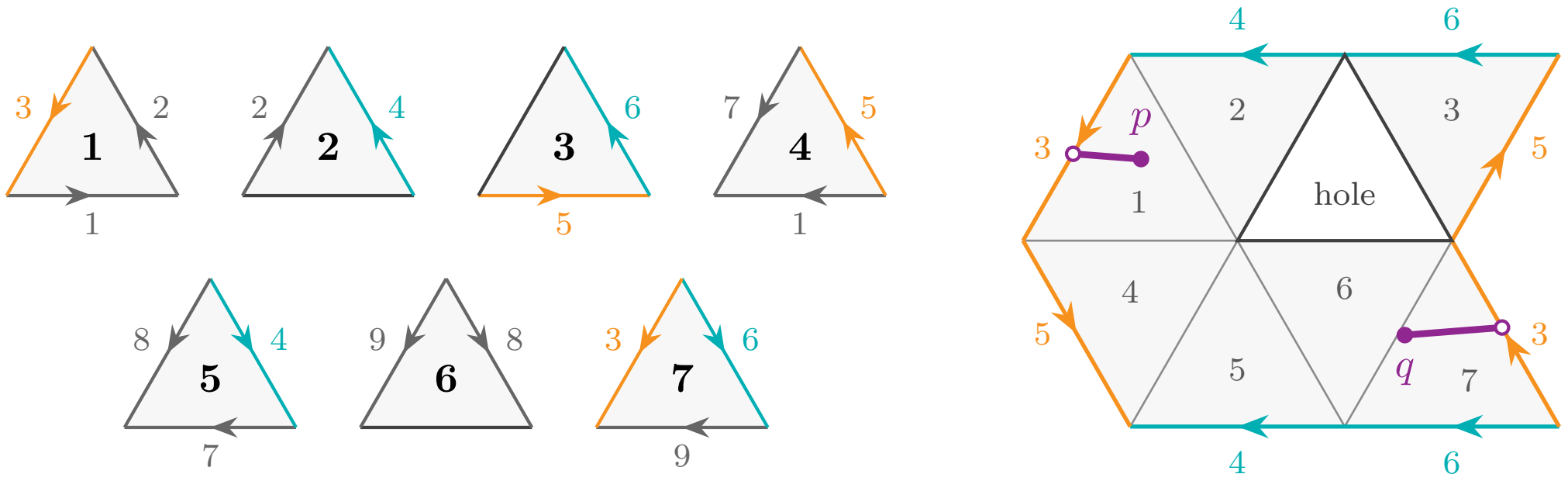
\begin{figure}[!tb]
\centering
\begin{tikzpicture}[
    x=1.83cm,y=1.83cm,font=\small,
    translation/.style={TealBlue,line width=1pt},
    reflection/.style={BurntOrange,line width=1pt},
    seam arrow/.style={postaction={decorate},
      decoration={markings,mark=at position .5 with {\arrow{Stealth}}}},
    geodesic/.style={Plum,line width=1.65pt,line cap=round},
    face number/.style={font=\scriptsize,text=black!65},
    side number/.style={font=\scriptsize}
  ]
  \pgfmathsetmacro{\triangleheight}{sqrt(3)/2}
  % Each row gives the face number, its drawing position, and its three
  % signed edge-pair numbers in counterclockwise order. Zero marks the boundary.
  \foreach \face/\fx/\fy/\edgeAB/\edgeBC/\edgeCA in {
      1/0/1.12/1/2/3, 2/1.10/1.12/0/4/-2,
      3/2.20/1.12/5/6/0, 4/3.30/1.12/-1/5/7,
      5/.55/.04/-7/-4/8, 6/1.65/.04/0/-8/9, 7/2.75/.04/-9/-6/3
    } {
    \begin{scope}[shift={(\fx,\fy)}]
      \coordinate (A) at (0,0);
      \coordinate (B) at (.8,0);
      \coordinate (C) at (.4,{.8*\triangleheight});
      \fill[black!3] (A)--(B)--(C)--cycle;
      \node[font=\small\bfseries] at (.4,.23) {\face};
      \foreach \signedpair/\from/\to/\lx/\ly in {
          \edgeAB/A/B/.4/-.13, \edgeBC/B/C/.72/.41, \edgeCA/C/A/.08/.41
        } {
        \ifnum\signedpair=0
          \draw[black!75,line width=.8pt] (\from)--(\to);
        \else
          \pgfmathtruncatemacro{\pairid}{abs(\signedpair)}
          \def\sidecolor{black!60}
          \ifnum\pairid=4 \def\sidecolor{TealBlue}\fi
          \ifnum\pairid=6 \def\sidecolor{TealBlue}\fi
          \ifnum\pairid=3 \def\sidecolor{BurntOrange}\fi
          \ifnum\pairid=5 \def\sidecolor{BurntOrange}\fi
          \ifnum\signedpair>0
            \draw[draw=\sidecolor,line width=.8pt,seam arrow] (\from)--(\to);
          \else
            \draw[draw=\sidecolor,line width=.8pt,seam arrow] (\to)--(\from);
          \fi
          \node[side number,text=\sidecolor] at (\lx,\ly) {\pairid};
        \fi
      }
    \end{scope}
  }
  \node at (2.05,-.35) {\textbf{(a)} Input triangles};

  \begin{scope}[shift={(4.74,.91)}]
    % The retained lower-right face was translated one unit to the left.
    \fill[black!3]
      (0,0)--(.5,\triangleheight)--(2.5,\triangleheight)--(2,0)--
      (2.5,-\triangleheight)--(.5,-\triangleheight)--cycle;
    \begin{scope}[draw=black!45,line width=.5pt]
      \draw (0,0)--(2,0);
      \foreach \i in {0,1,2} {
        \draw (\i,0)--({\i+.5},\triangleheight);
        \draw (\i,0)--({\i+.5},-\triangleheight);
      }
      \foreach \i in {0,1} {
        \draw ({\i+1},0)--({\i+.5},\triangleheight);
        \draw ({\i+1},0)--({\i+.5},-\triangleheight);
      }
    \end{scope}
    \foreach \x/\pairid in {1.5/4,2.5/6} {
      \draw[translation,seam arrow]
        (\x,\triangleheight)--({\x-1},\triangleheight)
        node[side number,midway,above=2pt] {\pairid};
      \draw[translation,seam arrow]
        (\x,-\triangleheight)--({\x-1},-\triangleheight)
        node[side number,midway,below=2pt] {\pairid};
    }
    \draw[reflection,seam arrow] (.5,\triangleheight)--(0,0)
      node[side number,midway,left=2pt] {3};
    \draw[reflection,seam arrow] (2.5,-\triangleheight)--(2,0)
      node[side number,midway,right=2pt] {3};
    \draw[reflection,seam arrow] (0,0)--(.5,-\triangleheight)
      node[side number,midway,left=2pt] {5};
    \draw[reflection,seam arrow] (2,0)--(2.5,\triangleheight)
      node[side number,midway,right=2pt] {5};
    \draw[draw=black!75,fill=white,line width=.8pt]
      (1,0)--(2,0)--(1.5,\triangleheight)--cycle;
    \node[side number,text=black!75] at (1.5,.22) {hole};
    \foreach \face/\fx/\fy in {
        1/.54/.18, 2/1/.61, 3/2/.61, 4/.5/-.24,
        5/1/-.6, 6/1.5/-.22, 7/2.08/-.65
      }
      \node[face number] at (\fx,\fy) {\face};

    % The lift of q reached from p is (-.22,.44) under the inverse glide.
    \coordinate (p) at (.55,.38);
    \coordinate (q) at (1.78,-.44);
    \pgfmathsetmacro{\pathslope}{.06/.77}
    \pgfmathsetmacro{\seamx}{(.38+.55*\pathslope)/(2*\triangleheight+\pathslope)}
    \pgfmathsetmacro{\seamy}{2*\triangleheight*\seamx}
    \coordinate (leftcrossing) at (\seamx,\seamy);
    \coordinate (rightcrossing) at ({2+\seamx},-\seamy);
    \draw[geodesic] (p)--(leftcrossing);
    \draw[geodesic] (rightcrossing)--(q);
    \foreach \crossing in {leftcrossing,rightcrossing}
      \draw[draw=Plum,fill=white,line width=.8pt] (\crossing) circle[radius=1.6pt];
    \fill[Plum] (p) circle[radius=2pt] node[above=2pt] {$p$};
    \fill[Plum] (q) circle[radius=2pt] node[below=2pt] {$q$};
    \node at (1.25,-1.26) {\textbf{(b)} Glued patch};
  \end{scope}
\end{tikzpicture}
\caption{A portalgon made of seven equilateral triangles. In (a), a possible input
consists of separate triangles whose paired sides have matching numbers and arrow
directions. In (b), some of the gluings have been done to form a single patch.
The three unpaired sides bound the hole of the resulting Klein bottle.
The purple path from $p$ to $q$ is shortest.}
\label{fig:klein-bottle-portalgon}
\end{figure}

Formally, a \emph{portalgon}~\cite{PortalgonShortestPaths} consists of simple Euclidean polygons
and a pairing of some of their sides, as illustrated in Figure~\ref{fig:klein-bottle-portalgon}.
Each pair consists of two equally long sides that are glued
isometrically.

Unpaired sides form the boundary of the resulting surface. We can triangulate all polygonal
faces in linear time~\cite{ChazelleLinearTriangulation}, so we assume without loss of generality
that the input portalgons have only triangular faces.
We require the input triangulation to be \emph{conforming}, meaning that no vertex of a
triangle lies in the relative interior of a side of another triangle on the glued surface.
In a general portalgon, a shortest path can visit the same polygon many times, even when the
portalgon has few faces. L\"offler, Ophelders, Silveira, and Staals~\cite{PortalgonShortestPaths}
call the maximum number of such visits the \emph{happiness} of the portalgon. They show that so-called
intrinsic Delaunay triangulations have bounded happiness. Dubois~\cite{DuboisIntrinsicDelaunay}
gives an algorithm to compute the intrinsic Delaunay triangulation of a closed orientable
surface represented by a triangular portalgon.

Even on the boundary of a convex polyhedron, known exact diameter algorithms are far from
subquadratic. Agarwal, Aronov, O'Rourke, and Schevon~\cite{AgarwalStarUnfolding} compute the exact
diameter in $O(n^8\log n)$ time, and Cook and Wenk~\cite{CookWenkDiameter} improve this to
$O(n^7\log n)$. For possibly nonconvex polyhedral surfaces, Mitchell, Mount, and
Papadimitriou~\cite{mitchell87} give a data structure that takes $O(n^2\log n)$ time and $O(n^2)$
space to construct and answers exact distance queries from a fixed source in $O(\log n)$ time.
The complexity of computing the geodesic diameter of more general surfaces remains unresolved.
In intrinsic dimension three, Pak~\cite[Theorem~1.1 and Section~11.5]{PakConvexityOverrated}
showed that deciding whether the geodesic distance between two given points is at most a given
threshold is NP-hard, even on the boundary of a rational convex $4$-polytope. The inputs in this
decision problem are rational and encoded in binary. Pak leaves the complexity of computing the
geodesic diameter in this setting open. For two-dimensional portalgons, we ask the following.

\begin{question}\label{question:exact-diameter}
Can the geodesic diameter of a general portalgon be computed exactly in polynomial time?
\end{question}

While truly subquadratic diameter computation seems out of reach, it should be easier to achieve if one allows approximation. For example, Har-Peled~\cite{HarPeledConvexDiameter} gives a $(1+\varepsilon)$-approximation
on the boundary of a convex polyhedron in $O(n+\varepsilon^{-5})$ time. In a polygonal domain with
holes, Bae, Korman, and Okamoto~\cite{ExactDiameterPolygonalDomain} outline a grid-based
$(1+\varepsilon)$-approximation in $O((n/\varepsilon^2+n^2/\varepsilon)\log n)$ time and ask
whether a $(1+\varepsilon)$-approximate diametral pair can be found in truly subquadratic time.
For a convex polygon with fat convex holes, Dumitrescu and T\'oth~\cite{DumitrescuTothDiameterDistortion}
show that the Euclidean diameter estimates the geodesic diameter to within a constant factor.
%Related work on distance approximation gives sparse Steiner spanners for a given set of points on a polyhedral surface of bounded genus~\cite{BhoreEtAlTerrainSpanners}.
More generally, we ask the following.

\begin{question}\label{question:approximate-diameter}
For every fixed $\varepsilon>0$, can the geodesic diameter of a general portalgon be approximated
within a factor of $1+\varepsilon$ in truly subquadratic time?
\end{question}

\subsection{Our contribution}

Our first theorem answers Question~\ref{question:exact-diameter} affirmatively.

\begin{restatable}[Exact diameter]{theorem}{ExactDiameterTheorem}\label{theorem_exactmain}
Let $S$ be a portalgon of complexity $n$ and aspect ratio $r$. We can compute the
geodesic diameter of $S$ and a pair of points realizing it in time
$O(n^{140}\log^{29}n\log^{169}r)$.
\end{restatable}

Theorem~\ref{theorem_exactmain} applies to surfaces with boundary and to nonorientable surfaces;
earlier surface algorithms assume closedness~\cite{mitchell87,DuboisIntrinsicDelaunay} or
orientability~\cite{DuboisIntrinsicDelaunay,EricksonNayyeriTracing}. It also extends beyond the
convex-polyhedral settings of previous diameter algorithms~\cite{AgarwalStarUnfolding,CookWenkDiameter}.
Our algorithm works on a real RAM with constant-time arithmetic, comparisons, and square
roots. Bae, Korman, and Okamoto~\cite{ExactDiameterPolygonalDomain} additionally assume
constant-time operations for solving bounded-size systems of constant-degree polynomial equations.

Our algorithm first preprocesses the input surface and finds a new triangulation of complexity $O(n\log r)$ and happiness $O(n\log n\log^2 r)$. We then apply an algorithm with running time $O(n^{111}h^{29})$ for portalgons with happiness $h$; see \autoref {theorem_exactnh} for a precise formulation. Suppose that the surface admits a \emph{piecewise-linear isometric immersion} into
Euclidean space, meaning a locally injective map whose restriction to each input
triangle is an isometry onto a congruent Euclidean triangle. This immediately bounds the happiness by $1$, so we get an $O(n^{111})$-time algorithm.

The dependence on the aspect ratio may be unavoidable, as suggested by a lower bound of Dubois~\cite[Theorem~2]{DuboisIntrinsicDelaunay} for a related problem on portalgons.
Notice, however, that if the input triangle coordinates are given as fixed-point integers with $N$ total bits, then $r=2^{O(N)}$ and the above running time is polynomial in the input size $N$.

\medskip
Toward Question~\ref{question:approximate-diameter}, we give truly subquadratic approximation
algorithms for portalgons satisfying the following geometric and topological conditions.

\begin{restatable}[Approximate diameter]{theorem}{ApproximateDiameterTheorem}\label{thm:approx_main_theorem}
Let $S$ be a portalgon of Euler genus $g$ that (i) is given by $n$ non-obtuse triangles,
(ii) is $\kappa$-happy for some constant $\kappa$, and (iii) has geodesic diameter
at least the length of its longest input edge.
For every $\varepsilon>0$, we can compute a pair of points on $S$ of geodesic distance at least $(1-\varepsilon)\diam(S)$.
For $g=0$, we give two deterministic algorithms with running times
$\widetilde O(n^{3/2}\varepsilon^{-21/4})$ and $\widetilde O(n\varepsilon^{-17/2})$.
For $g\ge 1$, we give a Las Vegas algorithm with expected running time
$\widetilde O_g\!\left((n\varepsilon^{-7/2})^{2-1/(7+5\sqrt g)}\right)$
and a deterministic algorithm with running time
$g^{O(g)}\,\widetilde O(n\varepsilon^{-(6g+47/2)})$, where the subscript $g$ indicates that the hidden constant may depend on $g$.
\end{restatable}

Even though Theorem~\ref{thm:approx_main_theorem} imposes three specific conditions on the
input triangulation, we will show that every portalgon admits a triangulation of the same
intrinsic surface satisfying all three. For a general portalgon, we start with a
so-called intrinsic Delaunay triangulation~\cite[Section~10]{RivinEuclideanStructures}.
Such triangulations, defined in
\autoref{subsec:intrinsic_delaunay}, have bounded happiness~\cite{PortalgonShortestPaths}.
Observation~\ref{obs:delaunay-edge-length}
shows how to achieve conditions (ii) and (iii) from an intrinsic Delaunay triangulation
in a constant number of refinement steps, each of which subdivides triangles of the
current triangulation.

To obtain condition (i), Saraf's construction gives a conforming refinement into
non-obtuse triangles~\cite{SarafNonobtusePolyhedral}. A shortest path follows a straight
segment during each visit to an original triangle and therefore visits each subtriangle
at most once per such visit. Each subtriangle lies within its original triangle, so
the maximum edge length cannot increase. The refinement thus preserves conditions (ii)
and (iii). Unfortunately, for general portalgons, bounding the size of a triangulation
satisfying all three conditions and finding efficient algorithms to construct one remain
largely open. Luckily, we can give more precise bounds for more restricted classes of surfaces.

If the surface admits a piecewise-linear isometric immersion, then
the input triangulation already satisfies conditions (ii) and (iii).
If the input triangulation contains obtuse triangles, we can apply Maehara's
construction~\cite{MaeharaAcutePolyhedral} to obtain a new triangulation. It refines the
input triangulation, consists only of acute triangles, and is conforming. It has
$n=O(n_0r^2)$ triangles, where $n_0$ is the number of input triangles and $r$ is the \emph{aspect ratio} of the triangulation, defined as the ratio
of the longest input edge to the smallest altitude of any input
triangle~\cite{DuboisIntrinsicDelaunay}. Lemma~\ref{lem:acute-refinement} gives a
$\widetilde O(n_0r^2)$-time algorithm for computing this refinement.

\begin{corollary}\label{corollary:immersed-surface}
Let $S$ be a surface of Euler genus $g$ given by $n_0$ triangles and admitting a
piecewise-linear isometric immersion into Euclidean space. For every $\varepsilon>0$,
we can compute a pair of points at geodesic distance at least $(1-\varepsilon)\diam(S)$ with the
following bounds.
\begin{enumerate}[(i)]
  \item If all input triangles are non-obtuse, the running times are those of
    Theorem~\ref{thm:approx_main_theorem} with $n=n_0$.
  \item For an input triangulation of aspect ratio $r$, the running times are those
    of Theorem~\ref{thm:approx_main_theorem} with $n$ replaced by $n_0r^2$.
\end{enumerate}
\end{corollary}

We obtain tighter running-time bounds when we specialize further to planar polygonal
domains with holes. Bern, Mitchell, and Ruppert gave an algorithm to triangulate an
$n$-vertex domain into $O(n)$ non-obtuse triangles in $O(n\log^2 n)$
time~\cite{BernMitchellRuppertNonobtuse}.
We obtain the following corollary.

\begin{corollary}\label{corollary:planar-diameter}
Given a planar polygonal domain $P$ with $n$ boundary vertices and any number of holes, and
$0<\varepsilon<1$, we can find a pair of points of $P$ whose geodesic distance is at least
$(1-\varepsilon)\diam(P)$ in deterministic time
$\widetilde O(n^{3/2}\varepsilon^{-21/4})$ or
$\widetilde O(n\varepsilon^{-17/2})$.
\end{corollary}

To our knowledge, this is the first truly subquadratic approximation scheme for geodesic
diameter in polygonal domains with holes. It answers the question of Bae, Korman, and
Okamoto~\cite{ExactDiameterPolygonalDomain}.

\section{Informal Overview}

\subparagraph*{Exact algorithm.}
%\rli{More on saddles. Why bounding number of edge sequences is difficult. More narrative less direct. Slightly longer, parts where we had issues. Key lemmas: 5.11, move some version overview of lemma 5.11 into overview. Also 5.16, and be more explicit how it's different to \cite{Hwang89}. Finally the bruteforce for the main thing (bruteforce shape + remove square roots)}

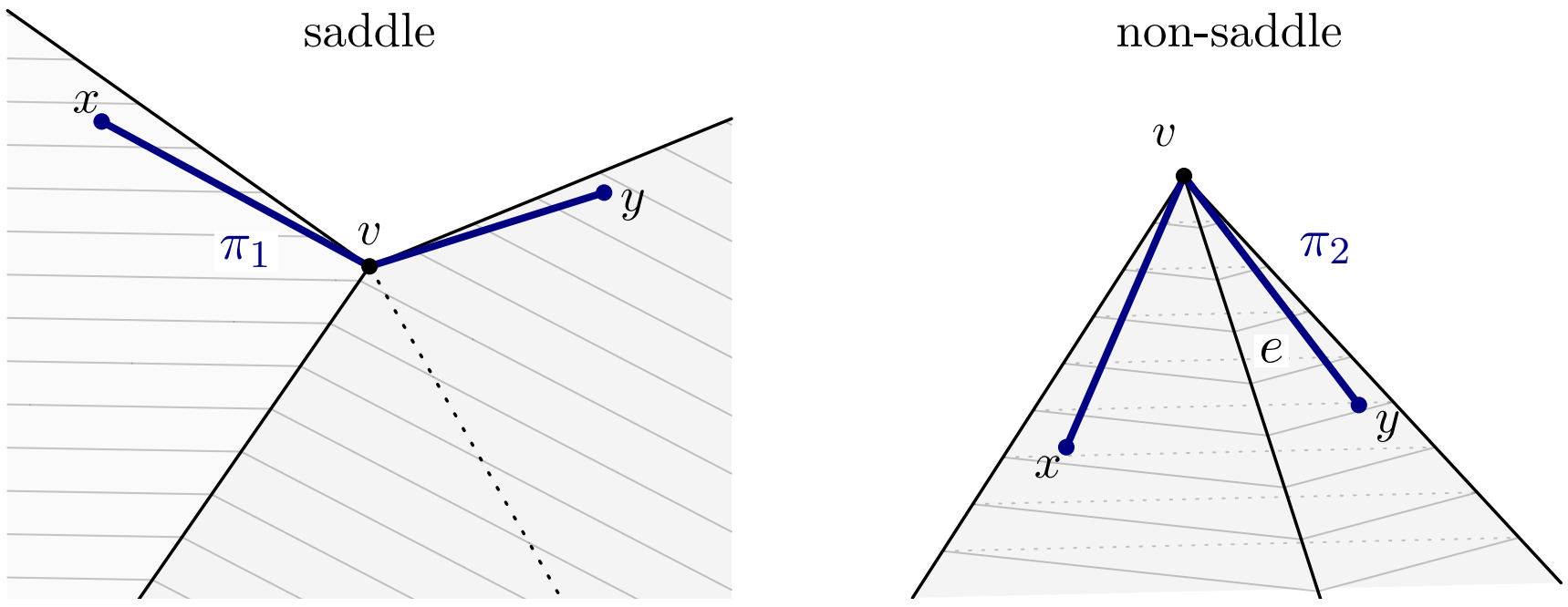
\begin{figure}[!tb]
    \centering
    % Converted from the selected Ipe version; requires \usepackage{tikz}.
\begin{tikzpicture}[x=0.62bp,y=0.62bp,line cap=round,line join=round]
\definecolor{saddlenavy}{rgb}{0,0,0.502}
\begin{scope}
\clip (20,35) rectangle (545,240);
\path[fill={rgb,1:red,0.955;green,0.955;blue,0.955}] (145.00000,145.00000) -- (25.00000,229.85280) -- (25.00000,15.00000) -- (220.00000,15.00000) -- cycle;
\path[fill={rgb,1:red,0.955;green,0.955;blue,0.955}] (145.00000,145.00000) -- (220.00000,15.00000) -- (265.00000,15.00000) -- (265.00000,193.98980) -- cycle;
\path[fill={rgb,1:red,0.98;green,0.98;blue,0.98}] (145.00000,145.00000) -- (55.00000,15.00000) -- (25.00000,15.00000) -- (25.00000,229.85280) -- cycle;
\path[fill={rgb,1:red,0.955;green,0.955;blue,0.955}] (145.00000,145.00000) -- (265.00000,193.98980) -- (265.00000,15.00000) -- (55.00000,15.00000) -- cycle;
\path[draw=black,line width=0.38bp,opacity=0.22] (63.18182,26.81818) -- (25.00000,27.46088);
\path[draw=black,line width=0.38bp,opacity=0.22] (73.00000,41.00000) -- (25.00000,41.80796);
\path[draw=black,line width=0.38bp,opacity=0.22] (82.81818,55.18182) -- (25.00000,56.15504);
\path[draw=black,line width=0.38bp,opacity=0.22] (92.63636,69.36364) -- (25.00000,70.50212);
\path[draw=black,line width=0.38bp,opacity=0.22] (102.45455,83.54545) -- (25.00000,84.84921);
\path[draw=black,line width=0.38bp,opacity=0.22] (112.27273,97.72727) -- (32.49524,99.07012);
\path[draw=black,line width=0.38bp,opacity=0.22] (32.49524,99.07012) -- (25.00000,99.19629);
\path[draw=black,line width=0.38bp,opacity=0.22] (122.09091,111.90909) -- (66.24667,112.84909);
\path[draw=black,line width=0.38bp,opacity=0.22] (66.24667,112.84909) -- (25.00000,113.54337);
\path[draw=black,line width=0.38bp,opacity=0.22] (131.90909,126.09091) -- (99.99810,126.62805);
\path[draw=black,line width=0.38bp,opacity=0.22] (99.99810,126.62805) -- (25.00000,127.89045);
\path[draw=black,line width=0.38bp,opacity=0.22] (141.72727,140.27273) -- (133.74952,140.40701);
\path[draw=black,line width=0.38bp,opacity=0.22] (133.74952,140.40701) -- (25.00000,142.23753);
\path[draw=black,line width=0.38bp,opacity=0.22] (25.00000,156.58462) -- (131.14359,154.79796);
\path[draw=black,line width=0.38bp,opacity=0.22] (25.00000,170.93170) -- (110.35898,169.49490);
\path[draw=black,line width=0.38bp,opacity=0.22] (25.00000,185.27878) -- (89.57437,184.19184);
\path[draw=black,line width=0.38bp,opacity=0.22] (25.00000,199.62586) -- (68.78976,198.88877);
\path[draw=black,line width=0.38bp,opacity=0.22] (25.00000,213.97295) -- (48.00515,213.58571);
\path[draw=black,line width=0.38bp,opacity=0.22] (25.00000,228.32003) -- (27.22055,228.28265);
\path[draw=black,line width=0.38bp,opacity=0.22] (85.93305,15.00000) -- (63.18182,26.81818);
\path[draw=black,line width=0.38bp,opacity=0.22] (123.05271,15.00000) -- (73.00000,41.00000);
\path[draw=black,line width=0.38bp,opacity=0.22] (160.17238,15.00000) -- (82.81818,55.18182);
\path[draw=black,line width=0.38bp,opacity=0.22] (197.29204,15.00000) -- (92.63636,69.36364);
\path[draw=black,line width=0.38bp,opacity=0.22] (234.41170,15.00000) -- (213.83285,25.68973);
\path[draw=black,line width=0.38bp,opacity=0.22] (213.83285,25.68973) -- (102.45455,83.54545);
\path[draw=black,line width=0.38bp,opacity=0.22] (265.00000,18.39273) -- (197.94834,53.22287);
\path[draw=black,line width=0.38bp,opacity=0.22] (197.94834,53.22287) -- (112.27273,97.72727);
\path[draw=black,line width=0.38bp,opacity=0.22] (265.00000,37.67463) -- (182.06384,80.75601);
\path[draw=black,line width=0.38bp,opacity=0.22] (182.06384,80.75601) -- (122.09091,111.90909);
\path[draw=black,line width=0.38bp,opacity=0.22] (265.00000,56.95652) -- (166.17934,108.28915);
\path[draw=black,line width=0.38bp,opacity=0.22] (166.17934,108.28915) -- (131.90909,126.09091);
\path[draw=black,line width=0.38bp,opacity=0.22] (265.00000,76.23842) -- (179.25072,120.78109);
\path[draw=black,line width=0.38bp,opacity=0.22] (179.25072,120.78109) -- (150.29483,135.82229);
\path[draw=black,line width=0.38bp,opacity=0.22] (150.29483,135.82229) -- (141.72727,140.27273);
\path[draw=black,line width=0.38bp,opacity=0.22] (158.85641,150.65685) -- (265.00000,95.52031);
\path[draw=black,line width=0.38bp,opacity=0.22] (179.64102,159.14214) -- (265.00000,114.80221);
\path[draw=black,line width=0.38bp,opacity=0.22] (200.42563,167.62742) -- (265.00000,134.08411);
\path[draw=black,line width=0.38bp,opacity=0.22] (221.21024,176.11270) -- (265.00000,153.36600);
\path[draw=black,line width=0.38bp,opacity=0.22] (241.99485,184.59798) -- (265.00000,172.64790);
\path[draw=black,line width=0.38bp,opacity=0.22] (262.77945,193.08326) -- (265.00000,191.92979);
\path[draw=black,line width=0.65bp] (145.00000,145.00000) -- (25.00000,229.85281);
\path[draw=black,line width=0.65bp] (145.00000,145.00000) -- (265.00000,193.98979);
\path[draw=black,line width=0.65bp] (145.00000,145.00000) -- (55.00000,15.00000);
\path[draw=black,line width=0.65bp,dash pattern=on 0.5bp off 3bp] (145.00000,145.00000) -- (220.00000,15.00000);
\path[draw=saddlenavy,line width=1.5bp] (56.20194,193.05560) -- (145.00000,145.00000) -- (222.75030,169.47350);
\path[fill=saddlenavy] (56.20194,193.05560) circle[radius=1.7bp];
\path[fill=saddlenavy] (222.75030,169.47350) circle[radius=1.7bp];
\path[fill=black] (145.00000,145.00000) circle[radius=1.7bp];
\node[anchor=base west,inner sep=0pt,font=\fontsize{10}{12}\selectfont] at (46.20194,196.05560) {$x$};
\node[anchor=base west,inner sep=0pt,font=\fontsize{10}{12}\selectfont] at (227.75030,163.47350) {$y$};
\node[anchor=south,inner sep=0pt,font=\fontsize{10}{12}\selectfont] at (145.00000,152.00000) {$v$};
\node[anchor=base,inner sep=0pt,font=\fontsize{10}{12}\selectfont] at (145.00000,218.00000) {saddle};
\path[fill=black,opacity=0.045] (415.00000,175.00000) -- (325.00000,35.00000) -- (540.00000,40.00000) -- cycle;
\path[draw=black,line width=0.38bp,opacity=0.22] (405.00000,159.44400) -- (420.55600,157.77800) -- (428.88900,160.00000);
\path[draw=black,line width=0.38bp,opacity=0.22,dash pattern=on 0.5bp off 2.2bp] (405.00000,159.44400) -- (428.88900,160.00000);
\path[draw=black,line width=0.38bp,opacity=0.22] (395.00000,143.88900) -- (426.11100,140.55600) -- (442.77800,145.00000);
\path[draw=black,line width=0.38bp,opacity=0.22,dash pattern=on 0.5bp off 2.2bp] (395.00000,143.88900) -- (442.77800,145.00000);
\path[draw=black,line width=0.38bp,opacity=0.22] (385.00000,128.33300) -- (431.66700,123.33300) -- (456.66700,130.00000);
\path[draw=black,line width=0.38bp,opacity=0.22,dash pattern=on 0.5bp off 2.2bp] (385.00000,128.33300) -- (456.66700,130.00000);
\path[draw=black,line width=0.38bp,opacity=0.22] (375.00000,112.77800) -- (437.22200,106.11100) -- (470.55600,115.00000);
\path[draw=black,line width=0.38bp,opacity=0.22,dash pattern=on 0.5bp off 2.2bp] (375.00000,112.77800) -- (470.55600,115.00000);
\path[draw=black,line width=0.38bp,opacity=0.22] (365.00000,97.22200) -- (442.77800,88.88900) -- (484.44400,100.00000);
\path[draw=black,line width=0.38bp,opacity=0.22,dash pattern=on 0.5bp off 2.2bp] (365.00000,97.22200) -- (484.44400,100.00000);
\path[draw=black,line width=0.38bp,opacity=0.22] (355.00000,81.66700) -- (448.33300,71.66700) -- (498.33300,85.00000);
\path[draw=black,line width=0.38bp,opacity=0.22,dash pattern=on 0.5bp off 2.2bp] (355.00000,81.66700) -- (498.33300,85.00000);
\path[draw=black,line width=0.38bp,opacity=0.22] (345.00000,66.11100) -- (453.88900,54.44400) -- (512.22200,70.00000);
\path[draw=black,line width=0.38bp,opacity=0.22,dash pattern=on 0.5bp off 2.2bp] (345.00000,66.11100) -- (512.22200,70.00000);
\path[draw=black,line width=0.38bp,opacity=0.22] (335.00000,50.55600) -- (459.44400,37.22200) -- (526.11100,55.00000);
\path[draw=black,line width=0.38bp,opacity=0.22,dash pattern=on 0.5bp off 2.2bp] (335.00000,50.55600) -- (526.11100,55.00000);
\path[draw=black,line width=0.65bp] (415.00000,175.00000) -- (325.00000,35.00000);
\path[draw=black,line width=0.65bp] (415.00000,175.00000) -- (540.00000,40.00000);
\path[draw=black,line width=0.65bp] (415.00000,175.00000) -- (465.00000,20.00000);
\path[draw=saddlenavy,line width=1.5bp] (376.00000,85.00000) -- (415.00000,175.00000) -- (473.00000,99.00000);
\path[fill=saddlenavy] (376.00000,85.00000) circle[radius=1.7bp];
\path[fill=saddlenavy] (473.00000,99.00000) circle[radius=1.7bp];
\path[fill=black] (415.00000,175.00000) circle[radius=1.7bp];
\node[anchor=base west,inner sep=0pt,font=\fontsize{10}{12}\selectfont] at (365.00000,75.00000) {$x$};
\node[anchor=base west,inner sep=0pt,font=\fontsize{10}{12}\selectfont] at (478.00000,90.00000) {$y$};
\node[anchor=base west,inner sep=0pt,font=\fontsize{10}{12}\selectfont] at (404.00000,185.00000) {$v$};
\node[anchor=base,inner sep=0pt,font=\fontsize{10}{12}\selectfont] at (430.00000,218.00000) {non-saddle};
\node[text=saddlenavy,fill=white,inner sep=1pt] at (104,150) {$\pi_1$};
\node[text=saddlenavy,fill=white,inner sep=1pt] at (462,151) {$\pi_2$};
\node[fill=white,inner sep=1pt] at (444,117) {$e$};
\end{scope}
\end{tikzpicture}
    \caption{The path $\pi_1$ cannot be shortened by local modifications. On the contrary, path $\pi_2$ can be shortened by lowering the point at which the path crosses edge $e$.}
    \label{fig:saddle-and-nonsaddle}
\end{figure}

%\rli{New attempt}
Before attempting to compute the diameter of a portalgon exactly, one must first understand the nature of a shortest path in such a surface. Shortest paths are split into two types: saddled shortest paths and saddle-free shortest paths, based on whether their relative interiors contain a vertex of the surface. These two kinds of paths need to be handled in very different ways in our algorithm. This difficulty was not encountered to this extent in previous work on surface diameter computation. On the one hand, it can be proved that shortest paths do not go through vertices in a convex surface (see \autoref{fig:saddle-and-nonsaddle}). Thus, saddled shortest paths are not a concern when finding the diameter of a convex polyhedron \cite{CookWenkDiameter}.

On the other hand, while previous work on polygonal domains \cite{ExactDiameterPolygonalDomain} did have to distinguish paths based on whether they contained vertices, vertex-free paths are just segments in the polygonal domain setup, so they become easier to handle. 

For each type of path, a combinatorial characterization is defined. Saddle-free paths are characterized by the sequence of edges they cross. Similarly, saddled paths are classified by their first and last traversed vertices and the edges they traverse between their endpoints and those vertices. Using so-called edge unfoldings, paths belonging to the same combinatorial kind can usually be handled together. An edge unfolding represents a sequence of adjacent faces in the plane by flattening the joints between them. Upon unfolding, saddle-free shortest paths become straight segments, allowing for easy computation of their lengths.

\begin{figure}[!tb]
    \centering
    % Requires \usepackage{tikz}.
\begin{tikzpicture}[x=1.15cm,y=1.15cm,line cap=round,line join=round,font=\small]
\definecolor{unfoldblue}{RGB}{0,0,128}
\definecolor{unfoldred}{RGB}{175,55,45}
\begin{scope}[xshift=0cm]
\path[fill=black!4,draw=black,line width=.55pt] (-0.7739,0.7798) -- (0.7350,0.3666) -- (0.4365,1.8334) -- cycle;
\path[fill=black!8,draw=black,line width=.55pt] (0.7350,0.3666) -- (2.4173,1.0914) -- (0.4365,1.8334) -- cycle;
\path[fill=black!12,draw=black,line width=.55pt] (0.7350,0.3666) -- (3.5466,0.4158) -- (2.4173,1.0914) -- cycle;
\path[fill=black!6,draw=black,line width=.55pt] (3.5466,0.4158) -- (4.7739,1.8315) -- (2.4173,1.0914) -- cycle;
\draw[unfoldblue,line width=1.1pt] (-0.2953,0.9779) -- (0.6181,0.9410) -- (1.7373,0.7985) -- (2.8030,0.8606) -- (3.8404,1.1434);
\fill[unfoldblue] (-0.2953,0.9779) circle[radius=1.25pt];
\node[text=unfoldblue,anchor=east,inner sep=0pt] at (-0.84,0.98) {$x_1$};
\fill[unfoldblue] (3.8404,1.1434) circle[radius=1.25pt];
\node[text=unfoldblue,below=3pt,inner sep=0pt] at (3.8404,1.1434) {$y_1$};
\node[text=unfoldblue,below=3pt,inner sep=0pt] at (2.2576,0.8288) {$\pi_1$};
\draw[unfoldred,line width=1.1pt] (0.1585,1.3409) -- (0.5423,1.3135) -- (2.2875,1.0355) -- (2.4972,1.0436) -- (3.9892,1.4119);
\fill[unfoldred] (0.1585,1.3409) circle[radius=1.25pt];
\node[text=unfoldred,above left=6pt,inner sep=0pt] at (0.1585,1.3409) {$x_2$};
\fill[unfoldred] (3.9892,1.4119) circle[radius=1.25pt];
\node[text=unfoldred,anchor=west,inner sep=0pt] at (4.02,1.91) {$y_2$};
\node[text=unfoldred,above=2pt,inner sep=0pt] at (1.3477,1.1852) {$\pi_2$};
\node[anchor=north,inner sep=1pt] at (-0.0194,0.5382) {$f_1$};
\node[anchor=south,inner sep=1pt] at (3.5956,1.4964) {$f_4$};
\node[anchor=south] at (2,2.7) {Surface};
\end{scope}
\begin{scope}[xshift=6.1cm]
\path[fill=black!4,draw=black,line width=.55pt] (0.0000,0.0000) -- (1.6000,-0.2000) -- (0.2000,2.0000) -- cycle;
\path[fill=black!8,draw=black,line width=.55pt] (1.6000,-0.2000) -- (2.4000,1.7000) -- (0.2000,2.0000) -- cycle;
\path[fill=black!12,draw=black,line width=.55pt] (1.6000,-0.2000) -- (4.1000,0.1500) -- (2.4000,1.7000) -- cycle;
\path[fill=black!6,draw=black,line width=.55pt] (4.1000,0.1500) -- (4.3000,2.4000) -- (2.4000,1.7000) -- cycle;
\draw[unfoldblue,line width=1.1pt] (0.2500,0.4500) -- (1.0517,0.6616) -- (2.0766,0.9320) -- (2.9806,1.1706) -- (3.8500,1.4000);
\fill[unfoldblue] (0.2500,0.4500) circle[radius=1.25pt];
\node[text=unfoldblue,left=8pt,inner sep=0pt] at (0.2500,0.4500) {$x_1$};
\fill[unfoldblue] (3.8500,1.4000) circle[radius=1.25pt];
\node[text=unfoldblue,below right=2pt,inner sep=0pt] at (3.8500,1.4000) {$y_1$};
\node[text=unfoldblue,below=3pt,inner sep=0pt] at (2.5180,1.0485) {$\pi_1$};
\draw[unfoldred,line width=1.1pt] (0.3500,1.1500) -- (0.6962,1.2202) -- (2.3383,1.5534) -- (2.5203,1.5903) -- (3.8000,1.8500);
\fill[unfoldred] (0.3500,1.1500) circle[radius=1.25pt];
\node[text=unfoldred,left=10pt,inner sep=0pt] at (0.3500,1.1500) {$x_2$};
\fill[unfoldred] (3.8000,1.8500) circle[radius=1.25pt];
\node[text=unfoldred,above right=2pt,inner sep=0pt] at (3.8000,1.8500) {$y_2$};
\node[text=unfoldred,above=2pt,inner sep=0pt] at (1.4540,1.3740) {$\pi_2$};
\node[anchor=north,inner sep=1pt] at (0.8000,-0.1350) {$f_1$};
\node[anchor=south,inner sep=1pt] at (3.3500,2.0850) {$f_4$};
\node[anchor=south] at (2,2.7) {Unfolding};
\end{scope}
\end{tikzpicture}
    \caption{Paths $\pi_1$ and $\pi_2$ with the same edge sequence can be handled together under the same unfolding. The same expression characterizes the length of both paths based on the position of their endpoints in their respective faces.}
    \label{fig:unfold}
\end{figure}
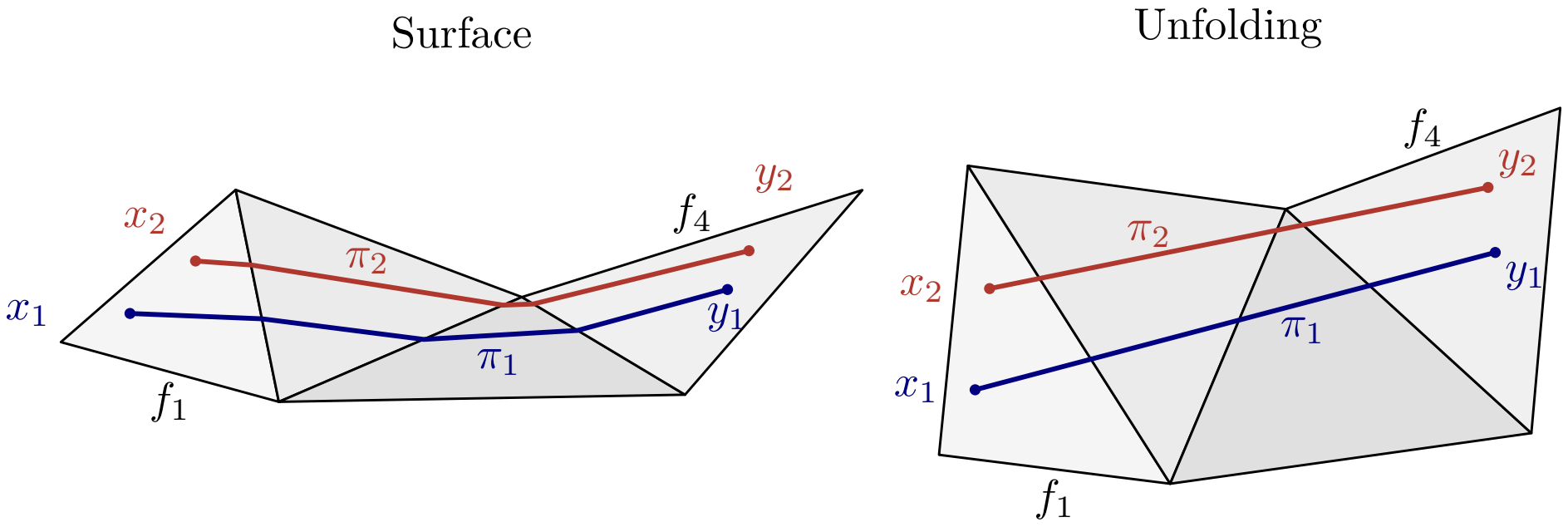

A key step of the proof is being able to find all combinatorial path kinds for saddled and saddle-free paths. This task is easier for saddled path kinds: once the first and last vertices traversed by a saddled path have been fixed, the combinatorial kind of the paths depends only on the positions of the path endpoints in the so-called shortest path map sourced at the corresponding saddle vertices. This argument allows us to both prove a bound on the number of saddled path kinds and compute a set containing all of them (up to a minor technicality).

Enumerating saddle-free paths is more difficult. For saddle-free path kinds, the problem amounts to finding all possible edge sequences that a saddle-free shortest path can have. Two paths with the same edge sequence are shown in \autoref{fig:unfold}. While finding all saddle-free edge sequences was also an important step for computing the diameter of a convex polyhedron \cite{CookWenkDiameter}, new ideas are needed to accomplish this in the portalgon setting.

The enumeration is done in two steps. First, we prove the following result. 

\begin{restatable}{theorem}{theoremnumberofsequencespolyhedral}
\label{theorem_numberofsequencespolyhedral}
    Let $S$ be an $h$-happy, possibly nonorientable portalgon of complexity $n$. There are $O(n^{10}h^2)$ saddle-free shortest path kinds in $S$.
\end{restatable}

\begin{figure}[!tb]
    \centering
    \input{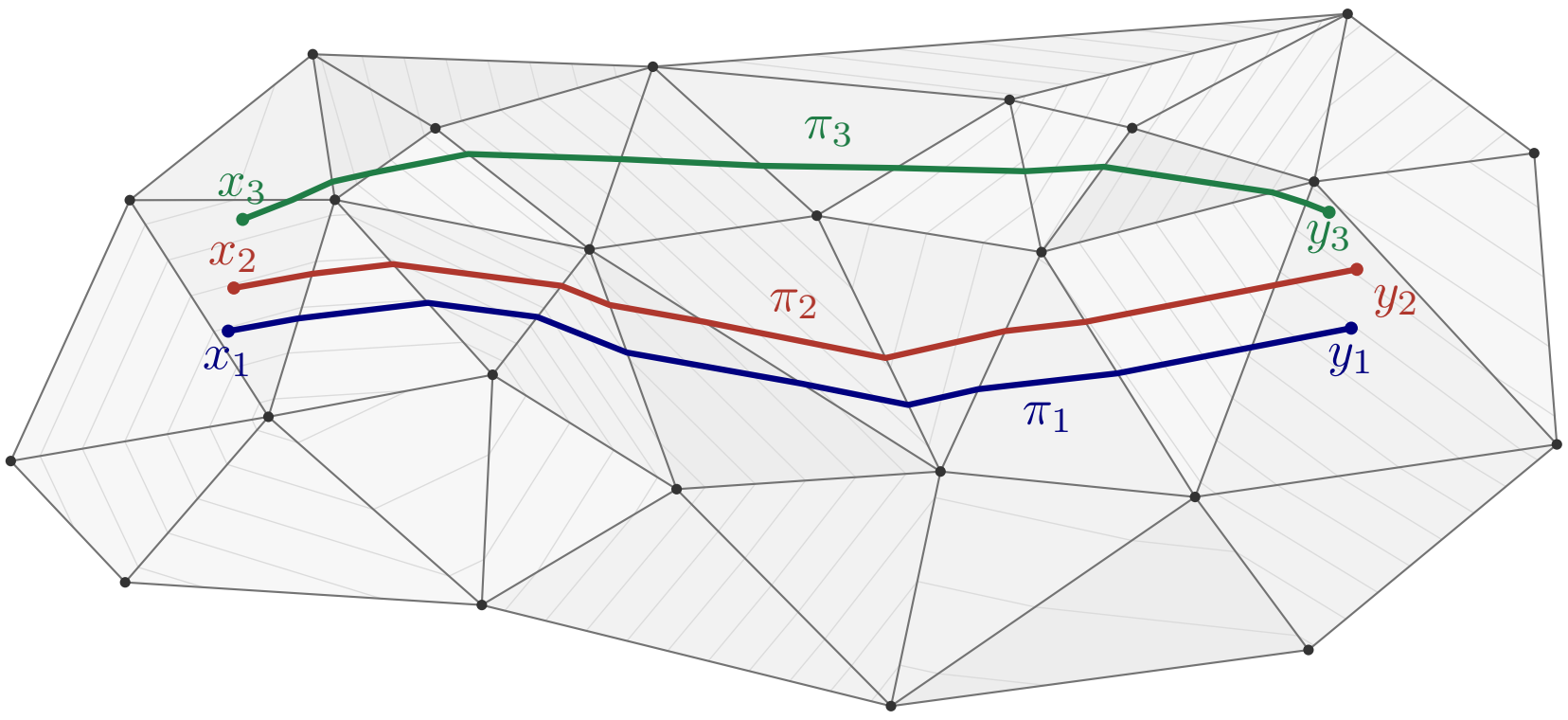}
    \caption{Paths $\pi_1$, $\pi_2$, $\pi_3$ have their endpoints on the same faces. We try to deform one path into the others while keeping the $x_i,y_i$ in the same faces and without going over any of the vertices of $S$. It is possible to deform $\pi_1$ into $\pi_2$ since they have the same edge sequence, but we cannot deform $\pi_1$ into $\pi_3$.}
    \label{fig:homotopyedgeseq}
\end{figure}

The proof of this result is topological in nature. The main idea is to establish a correspondence between the edge sequence of a path and its homotopy class in a punctured surface (see \autoref{fig:homotopyedgeseq}). This allows us to transform the problem into one of bounding the maximum number of pairwise non-homotopic loops one can fit into a punctured surface, given that any two of them don't intersect too many times. This problem can be solved using a result of Przytycki \cite{przytycki2014}.

Once the total number of saddle-free shortest path kinds is bounded, we take on the task of finding them. This takes the form of the following theorem.

\begin{restatable}{theorem}{theoremsaddlefreekinds}\label{theorem_saddlefreekinds}
    Given are the surface $S$ and an edge $e_0$ of $S$.
    In time $O(n^{82}h^{19})$, we may construct a rooted tree $T$ and a map $\phi\colon V(T)\to E(S)$ with the following property. 
    
    For $a\in V(T)$, define $\xi(a)$ as the edge sequence 
    \[
    (\phi(r), \phi(a_1), \phi(a_2), \dots, \phi(a_k), \phi(a)),
    \]
    where $r$ is the root of $T$ and $r,a_1,\dots,a_k,a$ is the path from $r$ to $a$ in $T$. Then, for every shortest path edge sequence $\xi$ in $S$ starting at $e_0$, there is exactly one non-leaf vertex $a$ of $T$ such that $\xi(a) = \xi$.

    In particular, we can compute all shortest path edge sequences starting at edge $e_0$ in time $O(n^{82}h^{19})$.
\end{restatable}

To prove this result, our starting point is an algorithm introduced in \cite{Hwang89} that solves the task in the convex polyhedron setup. As can be seen in \autoref{theorem_saddlefreekinds}, the broad approach is to build a tree $T$ whose vertices represent edges of $S$, so that shortest saddle-free path edge sequences correspond exactly to paths from the root to non-leaf nodes in $T$. The expansion of the tree is done in a greedy fashion reminiscent of Dijkstra's algorithm. At each step, we expand the tree by adding children to a leaf minimizing a certain weight function.
An obvious issue with the algorithm is that we need to take saddled shortest paths into account in our setup, since a saddle-free path might stop being shortest due to being longer than a saddled one. Another issue is that, a priori, the minimum of the weight function we minimize to choose the leaf might correspond to a saddled path. Some other complications are introduced by shortest paths that revisit edges if happiness is not $1$. In order to overcome all of these issues, we modify the way the weight function is defined. While the weight function in \cite{Hwang89} was simple enough that it could be computed through elementary tools, we need more powerful tools to compute our weight function. We will talk about these tools later in the overview.

Once we have enumerated the combinatorial kinds of both saddled and saddle-free paths, we are able to compute the diameter through a complete search argument. Our approach here is different from that employed in \cite{ExactDiameterPolygonalDomain,CookWenkDiameter}. Indeed, their approach depended on proving that if $x,y$ is a diametral pair, then it must be joined by a shortest path under a few different path kinds. This allowed them to find all candidate diametral pairs by looking for pairs of points that were at the same distance under a few different path kinds. However, this method proved difficult to replicate in our setup, so we opted for a different approach. While our approach leads to much higher exponents in the running time, we believe it is more flexible than previous methods.

The rough idea is the following: we iterate over all tuples $(f_1,f_2,\xi)$ where $f_1,f_2$ are faces of $S$ and $\xi$ is a path kind. For each such choice, we find the pair of points $(x_1,y_1)\in f_1\times f_2$ that is joined by a shortest path of kind $\xi$ of maximum length. Over this process, a set of candidate diametral pairs $(x,y)$ is generated, and we choose the pair with the highest distance between $x$ and $y$ to obtain the diameter of $S$. As with the computation of all saddle-free shortest path kinds, this approach requires stronger algebraic solving tools than those used in the literature.

Concretely, we need to optimize polynomials over domains defined by equalities and inequalities involving polynomials and square roots. In \autoref{appendix_algebraictools}, we extend a result of Basu, Pollack, and Roy \cite[Algorithm 14.9]{AlgInRealAlgGeo}. To this end, we use quantifier elimination to give a simple way of transforming Boolean formulas involving polynomials and square roots into Boolean formulas involving only polynomials. These formulas are often called \emph{quantifier-free first-order formulas} and are handled by the results in \cite{AlgInRealAlgGeo}. While these algebraic tools are convenient, their use can result in very high complexities, even if polynomial.

\subparagraph*{Approximation algorithm.}
The techniques we use for the approximation algorithm are completely different from the ones used in the exact algorithm. Indeed, if we want subquadratic time, it is hopeless to try to work with combinatorial characterizations of shortest paths in a meaningful way, since there are way too many of those. To achieve a truly subquadratic running time, we avoid constructing explicit shortest path maps, since the complexity of a single such map may already be quadratic on the boundary of a convex polyhedron~\cite[p.~504, footnote~2]{SchreiberSharirConvexShortestPaths}. The basic idea of our approach is to build a simplified model of the surface $S$ as an edge-weighted graph embedded in $S$, then apply known subquadratic algorithms for computing or approximating the diameter of planar and minor-free edge-weighted graphs~\cite{planarGraphDiamApprox,ZhengPriganPlanarDiameter,GraphDiamApprox,WeightedMinorFreeDiameter}.

The main result of the approximation section is the construction of said graph, which is encapsulated in the following main lemma.

\begin{restatable}{lemma}{lemmamaindiscretization}
\label{lem:main_discretization}
Under the same assumptions for $S$ as in Theorem~\ref{thm:approx_main_theorem}, there exists a constant $c^\star>0$ such that for every $\delta\in(0,1]$, we can construct a set of points $Q_\delta\subset S$ and a weighted graph $G_\delta$ embedded on $S$ in time $\apo(n\delta^{-7/2})$.
The graph is connected and has $\apo(n\delta^{-7/2})$ vertices and edges. Its vertex set contains $Q_\delta$, and its edge weights equal the lengths of the corresponding surface paths.
Every point of $S$ is within geodesic distance $c^\star\delta L_{\max}$ of $Q_\delta$.
Moreover, for all $x,y\in Q_\delta$,
\begin{equation}\label{eq:approx_terminal_distances}
 d_S(x,y)\le d_{G_\delta}(x,y)
 \le d_S(x,y)+c^\star\delta\log n\bigl(d_S(x,y)+L_{\max}\bigr),
\end{equation}
\end{restatable}

Conceptually, the graph $G_\delta$ is able to give a decent approximation of the distance between any two points on $S$, given that they are far apart. This is enough for our purposes, since the diameter will always join far apart points. This notion of ``far apart'' is relative to $L_{\max}$, which denotes the length of the longest edge of $S$, and crucially doubles as a lower bound for the diameter of $S$.

We begin by discussing a naive way to build $G_\delta$, and why it doesn't quite work. Before, however, we need to introduce the notion of noncrossing Steiner spanners, which is a crucial tool for the construction.

A \emph{noncrossing Steiner $(1+\delta)$-spanner} for a planar
point set $P$ is a straight-line graph with no edge crossings whose
vertices include $P$ and may include extra points. It connects each
pair of points in $P$ by a path whose length is at most $1+\delta$
times their straight-line distance. Bhore, Kisfaludi-Bak, Milenkovi\'c, T\'oth, W\k{e}grzycki,
and Wong~\cite[Theorem~3]{spanner2026} construct such a spanner with
$O(|P|/\delta^{3/2})$ extra vertices. Since the spanner is planar, it
also has $O(|P|/\delta^{3/2})$ edges for $0<\delta\le 1$.

\begin{figure}[!b]
    \centering
    \input{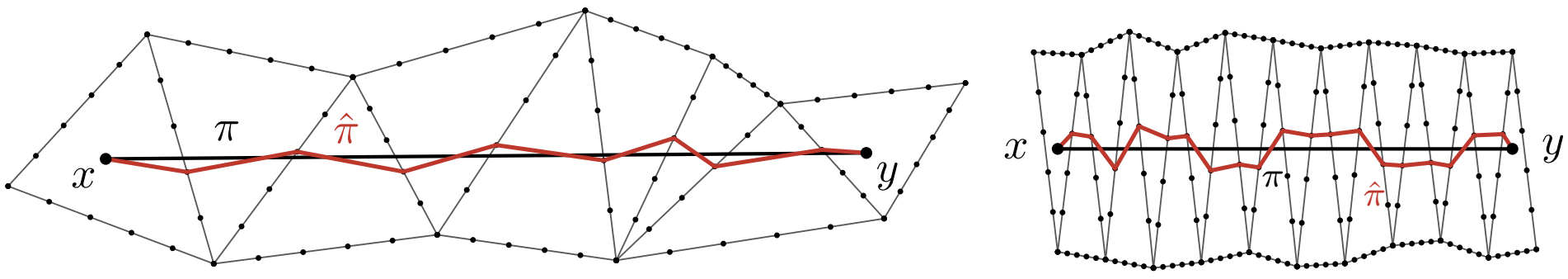}
    \caption{The triangles on the left are fat, thus one can prove the error does not blow up. However, the error blows up in the right picture.}
    \label{fig:blowingup}
\end{figure}

The naive construction is illustrated in \autoref{fig:blowingup}. We will place $m$ equally spaced discretization points on each edge of the surface. For each face, we take $m$ points on each side and a grid of $\Theta(m^2)$ points in the interior. We build a noncrossing Steiner spanner on these points, yielding a planar graph embedded in the face whose vertex set contains all the discretization points. We build our candidate $G_\delta$ by joining all these face graphs along the $m$ common discretization points they share on the edges of $S$. Suppose $x,y$ are vertices of $G_\delta$. We would like to have $d_{G_\delta}(x,y) \le (1+\delta)d_{S}(x,y)$ for some small constant $\delta$. For the sake of the argument, let's suppose that our Steiner spanner incurs no error. Let $\pi$ be a shortest path from $x$ to $y$ in $S$. We would like to modify $\pi$ into another path $\hat\pi$ that moves in a straight line through faces and can only cross edges of $S$ at discretization points. Indeed, we need $\vert \hat\pi\vert$ to be at most $(1+\delta)\vert\pi\vert$. Is it reasonable to expect this with our current discretization?

The right panel of \autoref{fig:blowingup} shows why the answer is no. Rounding each crossing adds $O(L_{\max}/m)$ to the path length. A path can cross $\Theta(n)$ long edges of thin triangles even when its length is comparable to $L_{\max}$. Using this estimate to bound the total error by $\delta|\pi|$ would require taking $m$ of order $n/\delta$. The resulting $\Theta(nm^2)=\Theta(n^3/\delta^2)$ discretization points already make this approach too expensive.

The way we discretize $S$, which we now describe, is mostly motivated by trying to deal with this case where a lot of very thin triangles are joined together by their long sides.
For concreteness, we call a triangle \emph{thin} if its smallest angle is at most some very small constant $\alpha$. We pick $\alpha = 10^{-10}$. All other triangles are called \emph{fat}.

\begin{figure}[!tb]
    \centering
    \resizebox{\linewidth}{!}{\input{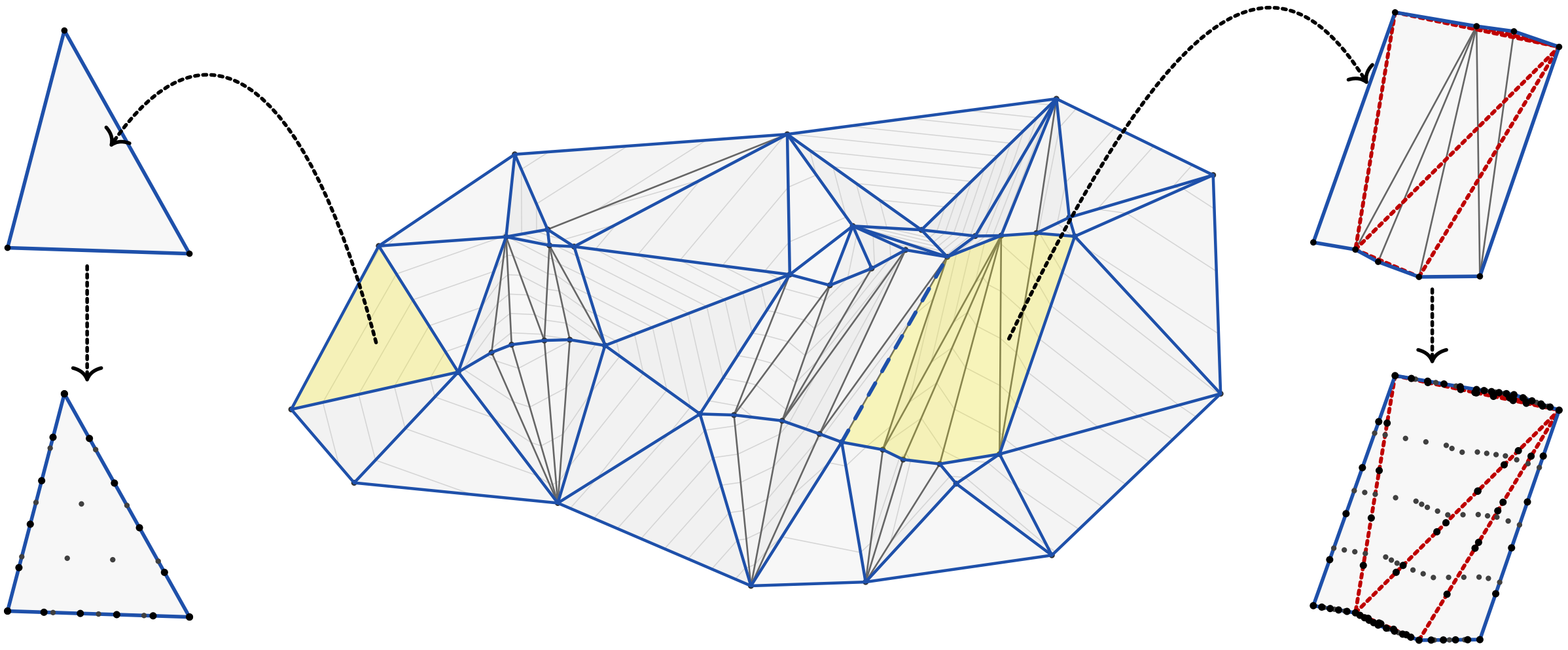}}
    \caption{Overview of the discretization. A fat face (left) is sampled
    directly. A chain of thin triangles (right) is unfolded and
    retriangulated before sampling. The selected face and chain are
    highlighted in the input triangulation (center).}
    \label{fig:mainapproxconstruction}
\end{figure}

The first step is to partition the surface, as illustrated in
\autoref{fig:mainapproxconstruction}. We group together any thin triangles that stand side by side joined by their long sides. This partitions $S$ into fat triangles and strips of thin triangles. For every fat triangle, we discretize its edges and interior, and build a Steiner spanner on those points.

Handling the chains of thin triangles is harder. A first natural attempt would be to unfold these chains, discretize their boundaries, and build a spanner there. The problem is that the unfolded chains might self-intersect. This is fixed somewhat easily by slicing them at certain edges, thus splitting thin triangle chains that we can't unfold into shorter ones that we can. We also cut when the last long edge of a patch first becomes disjoint from a square centered at the midpoint of its first long edge, with side length twice the length of that edge. Intuitively, the cuts make the unfolded patches fat, with the possible exception of the last patch of each chain. However, even if an unfolded chain of thin triangles does not self-intersect, there's a deeper issue: the unfolded region need not be convex. Indeed, if the unfolded region is nonconvex, we cannot guarantee that a spanner built from a discretization of the boundary will be contained inside the region. This makes it impossible to guarantee that $G_\delta$ is embedded in $S$, which in turn makes it impossible to obtain an upper bound on its Euler genus.

We solve this issue as follows. The patch of thin triangles is unfolded. Then, using the construction of Hershberger and Suri~\cite[Theorem~6.1]{logTriangulationJournal}, we retriangulate it into a so-called low-stabbing triangulation: a triangulation in which any line segment contained in the region crosses only logarithmically many triangles. The low-stabbing property allows us to bound the error a path may incur when traversing the patch of thin triangles, and is key in avoiding the situation displayed on the right of \autoref{fig:blowingup}. We discretize the boundary of the region and the edges of the retriangulation, and build a Steiner spanner independently in each triangle of the retriangulation.

Another point of concern is the following. The triangles of the surface, while non-obtuse, need not be isosceles. Thus, along a patch of thin triangles, the length of the shared long edges may vary through the patch. However, acute triangles with a very small angle are close to isosceles, so this variation is small enough that it does not hinder our error bounds.

Once \autoref{lem:main_discretization} has been proved, we still need to recover an approximation of the diameter of $S$ from $G_\delta$. The obvious approach, which is approximating $\diam(S)$ by $\diam(G_\delta)$, might fail. Indeed, the lemma only guarantees that graph distances approximate surface distances between points in $Q_\delta$, whereas a farthest pair in $G_\delta$ might involve other vertices, thus potentially overestimating the diameter of $S$. We therefore need a way to maximize graph distance only over pairs in $Q_\delta$. We do this by reducing this maximization problem to an ordinary graph diameter computation, all of this without increasing the asymptotic size or Euler genus of the graph. Applying existing graph diameter algorithms then gives the desired approximation. There are different diameter algorithms to choose from, each leading to a different final complexity.

\section{Preliminaries}
\subsection{Portalgons and shortest paths}
Throughout the paper, we work with a compact, connected polygonal surface $S$ represented by a portalgon, as defined in the introduction. The surface may have a boundary and may be nonorientable. $S$ will be given as a set of faces and gluing rules. Formally, each face of $S$ is given as a non-self-intersecting polygon by the coordinates of its points in $\RR^2$ in any orthonormal reference. The gluing rules identify disjoint pairs of equally long sides of distinct faces. Note that a portalgon $S$ may not be isometrically embeddable in $\RR^3$ with each input face mapped to a flat triangle, possibly not even in $\RR^n$ for any $n$. However, thinking of $S$ as a surface embedded in $\RR^3$ still gives the right intuition for most of our arguments and might be found less abstract by some.

If $S$ has $b$ boundary components, its Euler genus is
$g=2-\chi(S)-b$. This is twice the number of handles in the orientable case
and the number of crosscaps in the nonorientable case. Equivalently, it is
the Euler genus of the closed surface obtained by capping each boundary
component with a disk.

We let $n$ denote the \emph{complexity} of $S$, which we may define as the number of edges of $S$. Throughout the whole paper, we assume that all faces of $S$ are triangles. As noted in the introduction, triangulating the input polygons takes linear time and increases the complexity of the surface by at most a constant factor. We will use $E(S)$, $V(S)$, and $F(S)$ to respectively denote the sets of edges, vertices, and faces of $S$. Unless stated otherwise, we consider faces of $S$ to contain their boundary and edges of $S$ to contain their endpoints.

The \emph{geodesic distance} $d_S(x,y)$ between two points $x,y$ of $S$ is the length of any shortest path on $S$ connecting $x$ to $y$. We say a path on $S$ is a \emph{shortest path} if it is a shortest path connecting its endpoints. Unless otherwise stated, we consider paths on the surface to contain their endpoints.
The \emph{geodesic diameter} of $S$ is the maximum possible geodesic distance between two points on $S$, which is well defined since $S$ is compact. A \emph{diametral pair} is a pair of points the distance between which is the diameter of $S$. It is easy to prove that the diameter always exists, since geodesic distance is a continuous function from $S\times S$ to the nonnegative reals, and $S\times S$ is compact under the product topology.

In the literature, it is common to call a vertex $v\in V(S)$ a \emph{saddle} if the sum of the angles around $v$ is at least $360^\circ$. One reason behind this is that it can be proved \cite[Section~2.1]{AgarwalStarUnfolding} that shortest paths never go through interior non-saddle vertices of the surface. However, we ignore this distinction and treat all vertices as saddles, using the terms ``vertex'' and ``saddle'' interchangeably. 

If a path $\pi$ on $S$ does not contain any vertices of $S$ in its interior, we define its \emph{edge sequence} as the sequence of edges it traverses. Unless otherwise stated, our convention is that edge sequences do not include the starting (resp. ending) edge if the start (resp. end) of the path lies on said edge. This convention will only be broken in \autoref{subsection_sequencecomputation}. We say a path $\pi$ in $S$ is \emph{saddled} if it contains at least one vertex of $S$, possibly at its endpoints. Otherwise, $\pi$ is said to be \emph{saddle-free}. If $\pi$ is saddle-free, we define its \emph{combinatorial path kind} as its edge sequence. If $\pi$ is saddled, we define \emph{combinatorial path kind} as follows. Let $u$ and $v$ be the first and last vertices of $S$ contained in $\pi$, and let $s$ and $t$ be the start and end of $\pi$. Note that $\pi$ can be split into $\pi_{su}$, $\pi_{uv}$, and $\pi_{vt}$, where $\pi_{xy}$ denotes the subpath of $\pi$ from $x$ to $y$. The path kind of $\pi$ is given by the edge sequence of $\pi_{su}$, the vertices $u$ and $v$, and the edge sequence of $\pi_{vt}$. 

%%% ai start
Given a path $\pi$ whose interior contains no vertices, we define its \emph{unfolding} as follows. We take the faces traversed by $\pi$, in order, and place them in the plane. Consecutive faces are joined along their common crossed edge according to the gluing rule, with their interiors on opposite sides of that edge. If $\pi$ visits a face several times, we take a separate copy for each visit. Note that nonconsecutive copies may overlap in the plane; these copies are still treated as distinct. When specifying an unfolding by an edge sequence $\xi$, we also fix the starting face and the side identifications used along the sequence.

If $\pi$ is a shortest path, it becomes a straight segment in its unfolding. Indeed, a turn inside a face, or across an edge after unfolding its incident faces, could be replaced by a shorter segment. In particular, a shortest path whose interior contains no vertices is uniquely determined by its endpoints and its specified unfolding. The converse need not hold: a straight segment in an unfolding may correspond to a path that is not shortest on $S$.

Fix an edge sequence $\xi$ and its unfolding. We say points $x,y$ in its starting and ending faces are \emph{visible} under $\xi$ if the straight segment from $x$ to $y$ follows the prescribed face copies and crosses the prescribed edges in order, without containing any vertex in its interior. We say $x,y$ are \emph{weakly visible} under $\xi$ if we also allow vertex contacts and portions along edges. In both cases, the segment must remain within the prescribed face copies; lying in the union of their planar images is not sufficient when those images overlap. Whenever $x,y$ are weakly visible under $\xi$, we denote by $\pi_\xi(x,y)$ the resulting path on $S$.

We extend these notions to saddled path kinds. Suppose a saddled kind $\xi$ consists of terminal edge sequences $\xi_u,\xi_v$ and initial and final vertices $u$ and $v$. We say $x,y$ are visible under $\xi$ if $x,u$ are visible under $\xi_u$ and $v,y$ are visible under $\xi_v$. Weak visibility is defined in the same way using weak visibility of both terminal paths. We fix one shortest path between each pair of vertices $u,v$, and define $\pi_\xi(x,y)$ by concatenating $\pi_{\xi_u}(x,u)$, the chosen shortest path from $u$ to $v$, and $\pi_{\xi_v}(v,y)$. If $x=u$ or $y=v$, the corresponding terminal path is constant and its edge sequence is empty. Observe that, in this setup, we have
\[
    \vert\pi_\xi(x,y)\vert
    =
    \vert\pi_{\xi_u}(x,u)\vert
    + d_S(u,v)
    + \vert\pi_{\xi_v}(v,y)\vert.
\]
Finally, let us define happiness formally. We define the \emph{number of visits} a path $\pi$ makes to face $f$ as the number of connected components of $\pi \cap f$. Recall that we take $\pi$ to include its endpoints and $f$ to include its edges and vertices. We say a portalgon is \emph{$h$-happy} if the number of visits $\pi$ makes to $f$ is at most $h$ for every shortest path $\pi$ and face $f$. For context, it is not difficult to prove that a polygonal surface defined in a Euclidean space will always be $1$-happy.

\subsection{The shortest path map}
We now introduce shortest path maps, an important tool in the exact algorithm. More concretely, they allow us to control saddled paths. Mitchell, Mount, and Papadimitriou~\cite{mitchell87} developed this approach for polyhedral surfaces. We use its adaptation to portalgons by L\"offler, Ophelders, Silveira, and Staals~\cite{PortalgonShortestPaths}.

\begin{theorem}[\cite{PortalgonShortestPaths}]
\label{theorem_shortestpathmap}
Let $S$ be an $h$-happy triangulated portalgon of complexity $n$, and let $r$ be a point on $S$. We can compute a subdivision of $S$, called the \emph{shortest path map} of source $r$, with the following properties:
\begin{romanenumerate}
    \item Each region lies in a face of $S$, and its boundary consists of segments of algebraic curves of degree at most two.

    \item Each region $R$ of the map is associated with a point $v\in V(S)\cup\{r\}$ and an edge sequence $\xi$ such that the following holds. For each point $x$ in $R$ (including its boundary), there exists a shortest path from $r$ to $x$ formed by a shortest path from $r$ to $v$ and $\pi_{\xi}(v,x)$. In particular, $x$ and $v$ are weakly visible under $\xi$.
    
    \item The subdivision has total complexity $O(n^2h)$, including
    its restriction to the edges of $S$.
\end{romanenumerate}
The map can be computed in $O(n^2h\log^3(nh))$ time.
\end{theorem}

The construction time stated in \cite{PortalgonShortestPaths} is $O(\lambda_4(n^2h)\log^2(nh))$, where $\lambda_4(m)$ is the maximum length of an order-four Davenport--Schinzel sequence on $m$ symbols.
We use the weaker bound $\lambda_4(m)=O(m\log m)$, which follows from \cite{AgarwalSharirShor1989}.

\subsection{Computational model and Thom encoding}
We work on a real RAM that stores real numbers exactly. Addition, subtraction, multiplication, division, comparisons, and taking the nonnegative square root of a nonnegative real each take constant time. Our running time counts these operations.

In Section~\ref{section_saddlefreepaths}, we work with results that allow us to optimize polynomials over semi-algebraic domains. The results of such optimizations may not be expressible using the operations our computational model supports. We express such numbers using \emph{Thom encodings}. This encoding identifies a number $x$ by a polynomial of which $x$ is a root and the signs of the derivatives of said polynomial at $x$. We direct the reader to \cite{AlgInRealAlgGeo} for more detail. There the notion of Thom encoding is defined in more detail, and the algorithms for operating on numbers given by their Thom encodings are given. Note that the real numbers we can store in our registry are those generated from the input data by our allowed operations. These coefficients form the coefficient field we work under when applying results from \cite{AlgInRealAlgGeo}. Such algorithms only require the coefficient field to be an ordered field, which our field satisfies in virtue of being contained inside the real numbers.

One might ask whether it is possible to solve our problem on a real RAM that does not allow square roots. With only arithmetic operations and comparisons, even the diameter of a unit square cannot be returned as an exact numerical value from rational input. An algebraic encoding could avoid this obstruction, but then polynomial complexity would not be possible with our current representation. It can be seen that even rational polygonal domains of bounded aspect ratio can have diameter of algebraic degree exponential in the complexity of the domain.

\section{Exact algorithm}\label{section_saddlefreepaths}

\subsection{Happiness reduction}
The main aim of \autoref{section_saddlefreepaths} is proving the following theorem, which is essentially \autoref{theorem_exactmain} but depending on $n$ and $h$ instead of $n$ and $\log r$.
\begin{theorem}\label{theorem_exactnh}
Let $S$ be a portalgon of complexity $n$ and happiness $h$. We can compute the
geodesic diameter of $S$ and a pair of points realizing it in time
$O(n^{111}h^{29})$.    
\end{theorem}

To deduce our main result, \autoref{theorem_exactmain}, we will apply the following preprocessing result, followed by \autoref{theorem_exactnh}. This preprocessing routine allows us to transform a surface of complexity $n$ and aspect ratio $r$ into a surface with complexity and happiness both polynomial in $n$ and $\log r$.

\begin{restatable}{theorem}{happinesspreprocessing}
\label{theorem_happinesspreprocessing}
    Let $S$ be a connected triangulated portalgon of complexity $n$ and aspect ratio $r$, possibly nonorientable and with boundary. In time $O(n^2\log^4 n\log^4 r)$, we can compute an isometric triangulated portalgon $S'$ of complexity $O(n\log r)$ and happiness $O(n\log n\log^2 r)$, together with a data structure representing an isometry from $S'$ to $S$. Given a point of $S'$ by its face and coordinates, the data structure returns its image in $S$, also given by its face and coordinates, in time $O(n^2\log^4 n\log^4 r)$. Here, logarithms are understood to be at least one.
\end{restatable}

This preprocessing was already known for orientable surfaces (see Proposition~4 in \cite{DuboisIntrinsicDelaunay}). We extend this result to the nonorientable case and defer the proof to \autoref{appendix_happinesspreprocessing}.

\subsection{Square root polynomial optimization}
In this section, we introduce the necessary background and state the main algebraic tool we will use in the exact algorithm. Essentially, what we need is an algorithm that allows us to optimize polynomials over semialgebraic domains defined by equations involving the typical polynomial operations and square roots. We need a few definitions in order to state the result precisely.

 A \emph{quantifier-free formula} $\Phi(X)$ is a logic expression that takes $X \in \RR^m$ as input and returns a Boolean value. It may use the logic symbols $\land, \lor, \neg$ and the mathematical symbols $\ne$, $>$, and $=$ for comparing polynomial expressions in $X$. A \emph{semialgebraic set} is the set of points realizing some quantifier-free formula. For instance, $(x^2+y^2 = 1)\land (x\ge 1)$ for $(x,y)\in\RR^2$ is a quantifier-free formula defining the semialgebraic set $\{(1,0)\}$. 

\begin{definition}
    For $d\ge 0$, we define the set of \emph{depth-$d$ square root polynomials} on $m$ variables, denoted $\RR[x_1,\dots,x_m]_{d}$, as follows.
    \begin{romanenumerate}
        \item If $d=0$, we define $\RR[x_1,\dots,x_m]_0$ as just $\RR[x_1,\dots,x_m]$.
        \item If $d\ge 1$, we inductively define $\RR[x_1,\dots,x_m]_d$ as the set of functions of the form
        \[
        P_0(X) + \sum_{i = 1}^r \pm\sqrt{P_i(X)}
        \]
        where $r\ge 0$ and $P_i \in \RR[x_1,\dots,x_m]_{d-1}$ for $0\le i \le r$. The signs are chosen independently for each term.
    \end{romanenumerate}
\end{definition}

Informally, $\RR[x_1,\dots,x_m]_d$ contains expressions which are polynomials except for the square roots, which reach depth at most $d$. We define the \emph{degree} of a square-root polynomial $P(X) \in \RR[x_1,\dots,x_m]_d$ as the largest total degree among all monomials in $P(X)$ when $P$ is written recursively as in the above definition.

We define a \emph{depth-$d$ square root quantifier-free formula} in the same way as a regular quantifier-free formula, but allowing depth-$d$ square root polynomials in the atoms. We define the \emph{depth} of an atom as the maximum depth of nested square roots in it, and the \emph{depth} of a formula as the maximum depth of any atom in it. We similarly define the \emph{degree} of an atom as the degree of the square-root polynomial that defines it, and the \emph{degree} of a formula as the maximum degree among all of its atoms.

Let $\Phi$ be any depth-$d$ square root formula and let $X$ be a fixed input. Let $\mathcal A_X$ be the set of atoms $A$ of $\Phi$ where a square root of a negative number appears when plugging $X$ in $A$. Formally, we say $A \in \mathcal A_X$ if, upon writing 
\[
A(X) = \left( P_0(X) + \sum_{i = 1}^r \pm\sqrt{P_i(X)} \right) > 0,
\]
we have that $P_i(X) < 0$ for some $1\le i\le r$ (and similarly if we replace $>$ with $=$ or $\ge$). For an assignment $f\colon \mathcal A_X\to \{0,1\}$ of a Boolean value to each atom $A\in \mathcal A_X$, we define $\Phi_f$ as the formula obtained by replacing each atom $A\in \mathcal A_X$ with $f(A)$ in $\Phi$. We say input $X$ is \emph{well-defined} with respect to $\Phi$ if $\Phi_f(X)$ does not depend on the choice of $f$. We say a formula $\Phi$ is \emph{well-defined} if all inputs are well-defined with respect to $\Phi$. For instance, 
\[
\Phi(x,y) = (\sqrt{x}+\sqrt{y} \ge 0)\land (x\ge 1) \land (y\ge x-1)
\]
is well-defined, but $\Phi(x) = (\sqrt{x+1}\ge 3)$ is not. Essentially, if $\Phi$ is well-defined, then we can consistently evaluate it at any point by assigning an arbitrary Boolean value to the atoms where a square root of a negative number appears. We will only work with well-defined formulas. 

The following is the key algebraic result we will use.
\begin{restatable}{theorem}{bruteforcemain}\label{theorem_bruteforcemain}
    Let $S\subset \RR^m$ be a semialgebraic set defined by a depth-$d$ square root quantifier-free formula $\Phi$ on $m$ variables with $t$ atoms and degree $D$, such that every atom involves at most $s$ square roots. Let $F\in \RR[x_1,\dots,x_m]$ be any polynomial.

    Suppose that $d$, $D$, $m$, $s$, and the degree of $F$ are constant. Then, we can compute in time $O(t^{2m+1})$ the infimum of $F$ over $S$ and, if it exists, a point $X\in S$ attaining said infimum. If $S$ is empty, the algorithm reports so and does not return an infimum.
\end{restatable}

The analogue of this result for regular quantifier-free formulas is already known (see Algorithm 14.9 in \cite{AlgInRealAlgGeo}). In \autoref{appendix_algebraictools} we deduce \autoref{theorem_bruteforcemain} from said result using quantifier elimination.

\subsection{Preprocessing and subroutines}
In this subsection, we prove some simple lemmas that will be used throughout the exact algorithm. 

The first lemma comes in the form of a preprocessing routine that allows us to assume some often convenient properties of $S$.

\begin{lemma}\label{lemma_removeidentifiedendpoints}
Given an $h$-happy triangulated portalgon of complexity $n$, we can compute in $O(n)$ time an isometric triangulated portalgon of complexity $O(n)$ and happiness at most $h$ in which every edge has distinct endpoints and any two distinct faces share at most one edge.
\end{lemma}
\begin{proof}
    We split every face of the portalgon into six triangles by choosing an arbitrary point inside each face and slicing the face along the six segments joining said interior point with the midpoints of the edges and the vertices of the face. Indeed, the two sides of a slice are identified. The resulting surface is isometric to the original, has complexity $O(n)$, is $h$-happy, and avoids edges with identified endpoints. Moreover, each new face has only one side on the boundary of its original face, so two new faces belonging to different original faces also share at most one edge. Since two faces belonging to the same original face also share at most one edge, the second property of the preprocessing follows.
\end{proof}

The following basic lemma is often useful.
\begin{lemma}\label{lemma_pathkindlength}
    On an $h$-happy portalgon of complexity $n$, all saddle-free shortest paths have edge sequences of length $O(nh)$. In particular, there are finitely many combinatorial shortest path kinds.
\end{lemma}
\begin{proof}
    Due to happiness, a shortest path can traverse each edge of $S$ at most $h$ times. Since $S$ has $O(n)$ edges, the first part of the lemma follows. 

    As any shortest path can traverse finitely many edges, it follows that there is a finite number of saddle-free shortest path kinds: indeed, their number may be bounded by $n^{O(nh)}$. As a consequence, there is a finite number of saddled path kinds, since each such kind requires two edge sequences (the endpoint-to-vertex sequences), and there are at most $O(n^2)$ saddled kinds with prescribed edge sequences.
\end{proof}

The following lemma will be used very often.

\begin{lemma}\label{lemma_computeunfolding}
Given a sequence of $k$ sequentially adjacent face occurrences of $S$ and their gluing rules, we can compute their unfolding on a real RAM in time $O(k)$.
\end{lemma}
\begin{proof}
Recall that each face of the unfolding is described by the coordinates of its vertices in some reference. Suppose we are given a triangle $abc$ in an orthonormal reference $R_1$ and a triangle $a'b'd'$ in a reference $R_2$, with the guarantee that $|ab|=|a'b'|$. Suppose the gluing identifies $a'$ with $a$ and $b'$ with $b$. It is enough to show that we can compute the coordinates in $R_1$ of a point $d$ such that triangle $abd$ has the corresponding side lengths of $a'b'd'$ and its interior is disjoint from that of $abc$. Indeed, iterating the above procedure for each face occurrence will compute the entire unfolding in the same reference.

We now show that we can compute said point $d$ on a real RAM. Consider points $a'',b'',d''$ in reference $R_1$ respectively defined by the coordinates of $a',b',d'$ in $R_2$. Since $R_1$ and $R_2$ are both orthonormal references, triangles $a'b'd'$ and $a''b''d''$ are congruent and similarly oriented. Now working in $R_1$, we compute the unique orientation-preserving isometry mapping $a''$ to $a$ and $b''$ to $b$. The coefficients of said isometry can be computed by solving a system of four linear equations. By Cramer's formula, the system can be solved through elementary operations. Hence we can compute the coefficients of the isometry on a real RAM.

Apply the isometry to $d''$. If its image lies on the same side of $ab$ as $c$, reflect it across the line $ab$. The resulting point is the desired point $d$. All these operations take constant time, so the total running time is $O(k)$.
\end{proof}

We now give some basic properties of shortest paths. 
\begin{lemma}\label{lemma_shortestpathsaredisjoint}
Let $p$ and $q$ be two distinct points on $S$, and let $\pi_1$ and $\pi_2$ be two distinct vertex-free shortest paths between $p$ and $q$. Then their interiors are disjoint.

More generally, if $\pi_1$ is a vertex-free shortest path and $\pi_2$ is a shortest path that does not overlap with $\pi_1$, their interiors intersect at most once.
\end{lemma}

\begin{proof}
Suppose for the sake of contradiction that the interiors of two distinct vertex-free shortest paths $\pi_1,\pi_2$ from $p$ to $q$ intersect, and let $r$ be the first point where they do. Since $\pi_1$ and $\pi_2$ are vertex-free, $r$ is not a vertex. Observe that the distance between $p$ and $r$ must be the same along both paths.

Assume first that $r$ does not lie on an edge of $S$. Observe that in a neighborhood of $r$, $\pi_1$ and $\pi_2$ are straight segments. If they coincide locally, local straightness allows us to continue this coincidence back to $p$ and forward to $q$, contradicting that the paths are distinct. Thus their supporting lines are different. Let $r_1$ and $r_2$ be the points $\varepsilon$ units of distance before and after $r$ on $\pi_1$ and $\pi_2$, respectively, where $\varepsilon$ is taken small enough to guarantee that $r_1$ and $r_2$ lie in said neighborhood. Consider the path $\pi$ formed by going from $p$ to $r_1$ along $\pi_1$, from $r_1$ to $r_2$ in a straight line, and from $r_2$ to $q$ along $\pi_2$. By the triangle inequality, we have $|\pi|<|\pi_1|=|\pi_2|$, contradicting shortestness.

If $r$ lies on a non-boundary edge of $S$, we may use the same argument. Indeed, if $r$ lies on the edge $e$ connecting faces $f_1$ and $f_2$, we may unfold these faces in a neighborhood of $r$ and argue as before.

If $r$ lies on a boundary edge $e$ of $S$, local straightness forces both paths to follow $e$ near $r$. Continuing along the paths, they must either reach an endpoint of $e$, contradicting vertex-freeness, or coincide from $p$ to $q$.

For the second statement, suppose there are two distinct intersection points in the interiors of the paths. The two subpaths between these points have the same length. Replacing one by the other therefore gives a shortest path. At either intersection, local straightness forces the paths to overlap, since otherwise the replacement could be shortened as above. This contradicts the assumption.
\end{proof}

Next, we use \autoref{theorem_shortestpathmap} to compute all saddled shortest path kinds up to a technicality.
\begin{lemma}\label{lemma_saddledkinds}
We can compute a set $M$ of size $O(n^6h^2)$ containing
all saddled shortest path kinds.\footnote{We overlook the
following technicality for the sake of simplicity. We may
not detect every saddled shortest path kind. However,
whenever $x,y\in S$ admit a saddled shortest path, there is
some $\xi\in M$ under which $x,y$ are weakly visible and
$|\pi_\xi(x,y)|=d_S(x,y)$. Thus omitted kinds can be replaced
without increasing the distance.}
\end{lemma}
\begin{proof}
We first compute the shortest path map of every vertex of $S$, together with all vertex-to-vertex distances.

We iterate over all pairs $(u,v)$ of vertices of $S$. For each such pair, we iterate over the pairs of regions $(R_u,R_v)$ respectively belonging to the shortest path maps of sources $u$ and $v$. The two regions give terminal edge sequences $\xi_u$ and $\xi_v$ with associated last vertices $s_u$ and $s_v$, respectively. We include in $M$ the saddled kind formed by the reverse of $\xi_u$, vertex $s_u$, vertex $s_v$, and $\xi_v$.

Thanks to \autoref{theorem_shortestpathmap}, there are $O(n^2h)$ regions in each map. Thus $M$ has size $O(n^2(n^2h)^2)=O(n^6h^2)$.

We now show that the computed $M$ satisfies the required property. Suppose a shortest path from $x$ to $y$ contains a vertex $u$. Choose regions in the shortest path map of $u$ whose closures contain $x$ and $y$, and let $v$ and $w$ be their associated last vertices. Their terminal paths, together with a shortest path from $v$ to $w$, give a candidate in $M$. Its length is at most
\[
    d_S(x,u)+d_S(u,y)=d_S(x,y),
\]
because the shortest path from $v$ to $w$ is no longer than the route through $u$. Since the candidate represents a path from $x$ to $y$, equality follows.
\end{proof}

Now, we construct some simple quantifier-free formulas that we will use in subsections \ref{subsection_sequencecomputation} and \ref{subsection_exactfinal}.

\begin{lemma}\label{lemma_VISformula}
    Let $\xi$ be a combinatorial path kind connecting faces $f_1$ and $f_2$. We fix any orthonormal reference for each face, so that points in $f_1$ and $f_2$ are given by two coordinates.
    
    There is a quantifier-free formula $\vis_{\xi}(x,y)$ of degree at most four and taking four real inputs that is satisfied exactly by the points $(x,y)\in f_1\times f_2$ that are visible under $\xi$. Furthermore, the formula uses $O(\vert\xi\vert) = O(nh)$ atoms.

    Similarly, there is a quantifier-free formula $\wvis_{\xi}(x,y)$ satisfied only by the $(x,y)\in f_1\times f_2$ that are weakly visible under $\xi$, under the same size constraints as $\vis$.
\end{lemma}
\begin{proof}
    If $\xi$ is the empty edge sequence (representing straight segments inside the face) and thus $f_1=f_2$, then $\wvis_\xi$ will always return true, and $\vis_\xi$ will be set to true if and only if the straight segment $xy$ (excluding endpoints) lies in the interior of $f_1$. Such a $\vis_\xi$ can be easily constructed as the conjunction of three clauses checking that the interiors of $xy$ and of each edge of the face do not intersect.
    
    From now on, assume $\xi$ is nonempty. Note that our desired formula will take four inputs: the two coordinates of $x$ in $f_1$'s reference and the two coordinates of $y$ in $f_2$'s reference. However, to keep notation simple, we will use $x$ and $y$ instead of their coordinates when possible.

    Suppose first that $\xi$ is saddle-free. We consider the unfolding of $\xi$ and the positions of $x$ and $y$ in such an unfolding. The first step is to compute the coordinates of all the vertices of the unfolding plus $x$ and $y$ in the same reference. For instance, we may do so in $f_1$'s reference. Finding the coordinates of any point in $f_1$'s reference can be done with a rotation, translation and possibly a reflection. Note that the parameters of such a transformation can be computed through elementary operations by solving a system of equations.

    Suppose now that we're working exclusively in a common reference. Let $e_1$ and $e_2$ be the first and last edges of $\xi$, and let $p$ and $q$ be the endpoints of $e_1$. Let $A$ be the set of vertices of the unfolding between $p$ and $e_2$, and let $B$ be the set of vertices of the unfolding between $q$ and $e_2$, including the endpoints in both cases (see \autoref{fig:visibility-sets}).

    \begin{figure}[!tb]
        \centering
        \includegraphics{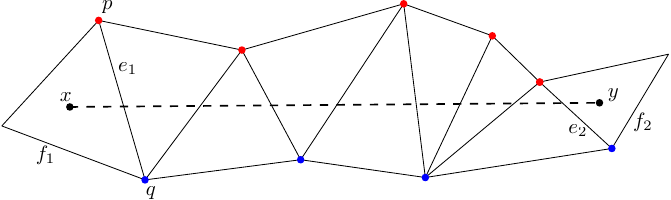}
        \caption{The red points are $A$, and the blue ones are $B$.}
        \label{fig:visibility-sets}
    \end{figure}

    Note that $x$ and $y$ will be visible if and only if all points of $A$ and $B$ respectively lie on the same side of the line $xy$ as $p$ and $q$, and these sides of the line $xy$ are different. For any point $r = (r_1,r_2)$, define
    \[
    \tau(r) = (y_1-x_1)(r_2-x_2) - (y_2-x_2)(r_1-x_1)
    \]
    and notice that $r$ lies on the same side of $xy$ as $p$ if and only if $\tau(r)$ and $\tau(p)$ have the same sign. So we can let
    \[
    \vis_{\xi}(x,y) =
    \left(\bigwedge_{a\in A} \tau(a) > 0 \land \bigwedge_{b\in B}\tau(b) < 0\right) \lor
    \left(\bigwedge_{a\in A} \tau(a) < 0 \land \bigwedge_{b\in B}\tau(b) > 0\right).
    \]
    Note that we must take the strict inequality, since equality would imply that $xy$ contains a vertex.

    To construct $\wvis_\xi$, the idea is to just take $\vis_\xi$ and relax all the strict inequalities to non-strict ones. Indeed, this allows vertices of the unfoldings to belong to $\pi_{\xi}(x,y)$, but the unfolded path will still lie inside the unfolding. However, this approach runs into technical issues whenever $x=y$. Note that here, $x=y$ can hold even if the original points on the surface are distinct, since face overlap can bring $x$ and $y$ together in the unfolding. If $x=y$, we set $\wvis_\xi$ to return true if and only if $x$ (and thus $y$) lies on every edge of $\xi$. Let's show why this is correct. It's clear that if $x=y$ belongs to every edge of $\xi$ then they're weakly visible. If they do not, then segment $xy$ does not intersect some of the edges of $\xi$, hence $\xi$ cannot be the edge sequence of this path from $x$ to $y$.

    We give the explicit construction of $\wvis_\xi$ following the above approach. Denote by $\pwvis_\xi$ the formula obtained by relaxing all strict inequalities in $\vis_\xi$. We take
    \[
    \begin{aligned}
    \wvis_\xi(x,y)
    &=\left((x\ne y)\land\pwvis_\xi(x,y)\right)\\
    &\quad\lor\left((x=y)\land\bigwedge_{i=1}^{|\xi|} E_i(x)\right),
    \end{aligned}
    \]
    where
    \[
    \begin{aligned}
    E_i(x)\coloneqq{}&
    \bigl((b_{i,1}-a_{i,1})(x_2-a_{i,2})
          -(b_{i,2}-a_{i,2})(x_1-a_{i,1})=0\bigr)\\
    &\land\bigl((x_1-a_{i,1})(x_1-b_{i,1})
          +(x_2-a_{i,2})(x_2-b_{i,2})\le0\bigr).
    \end{aligned}
    \]
    Here, $a_i=(a_{i,1},a_{i,2})$ and $b_i=(b_{i,1},b_{i,2})$ are the endpoints of the $i$th edge occurrence of $\xi$ in the unfolding, and $x=(x_1,x_2)$ is expressed in the same reference. The equality states that $x$ lies on the line through $a_i$ and $b_i$, and the inequality states that it lies between them, including the endpoints.

    Suppose now that $\xi$ is not vertex-free. Let $v_1$ and $v_2$ be the first and last vertices of $\xi$, and let $\xi_1$ and $\xi_2$ respectively denote the edge sequences in $\xi$ between $f_1$ and $v_1$ and between $v_2$ and $f_2$. Then, we may just take
    \[
    \begin{aligned}
    \vis_{\xi}(x,y) &= \vis_{\xi_1}(x,v_1)\land\vis_{\xi_2}(v_2,y),\\
    \wvis_{\xi}(x,y) &= \wvis_{\xi_1}(x,v_1)\land\wvis_{\xi_2}(v_2,y).
    \end{aligned}
    \]
    It is clear that in either case, $\vis_{\xi}(x,y)$ and $\wvis_{\xi}(x,y)$ have degree at most four, four inputs, and $O(|\xi|)$ atoms.
    Finally, thanks to \autoref{lemma_pathkindlength}, we have $O(\vert\xi\vert) = O(nh)$ in all cases.
\end{proof}

Note that, from the setup of the above lemma, the length $\vert \pi_{\xi}(x,y)\vert$ may be computed as a square root polynomial in terms of the coordinates of $x$ and $y$ in their respective references. Indeed, we may just take the usual Euclidean distance from $x$ to $y$ in the unfolding once we have their coordinates in a common reference.

Finally, we need some basic topological facts for \autoref{subsection_countshortestpathedgesequences}. We let $\chi(X)$ denote the Euler characteristic of a surface $X$. We need two general results.

\begin{lemma}\label{lemma_euler1}
    If $S$ has complexity $O(n)$, then $\chi(S)$ is $O(n)$.
\end{lemma}
\begin{proof}
    Note that by Euler's formula $\chi(S) = \vert V(S)\vert - \vert E(S)\vert + \vert F(S)\vert$. Since each of these three terms is $O(n)$, it follows that $\chi(S) = O(n)$.
\end{proof}

The following lemma allows us to track the Euler characteristic of a surface after puncturing it. Recall that a puncture on a surface is simply the removal of a single nonboundary point from it.

\begin{lemma}\label{lemma_euler2}
    Let $S$ be a surface, and suppose $S'$ is obtained by performing $k$ punctures on different interior points of $S$. Then
    \[
    \chi(S') = \chi(S)-k.
    \]
\end{lemma}
\begin{proof}
    We just need to see that puncturing one point reduces Euler characteristic by one. Note that puncturing at a point of $S$ is homotopy equivalent to removing a small open disk around it. Thus we can recover $S$ from $S'$ by opening the puncture into a missing disk, then gluing a disk to $S'$ along the boundary of the removed disk. Therefore, we have
    \[
    \chi(S) = \chi(S') + \chi(\mathbb{D}^2) - \chi(\mathbb{S}^1) = \chi(S') + 1.
    \]
    by the additivity of Euler characteristic under gluing. 
\end{proof}

\subsection{The number of shortest path edge sequences}
\label{appendix_subsection_countshortestpathedgesequences}
\label{subsection_countshortestpathedgesequences}
In this section, we give a polynomial bound for the number of saddle-free shortest path edge sequences.

\theoremnumberofsequencespolyhedral*

We will use two external results. The first is single-source shortest-path maps for portalgons, which we have already introduced in \autoref{theorem_shortestpathmap}. The other is a theorem of Przytycki, which we need some terminology to introduce. A \emph{punctured surface} is a surface from which a finite set of points has been removed. Often we will deal with arcs on the surface whose endpoints are punctures of said surface. When dealing with such arcs, deformations and homotopy must leave said endpoints fixed at the punctures where they lie.
We say a surface is \emph{of finite type} if it is homeomorphic to a compact surface (potentially with a boundary) with finitely many points removed. We say an arc on $S$ is \emph{simple} if it does not self-intersect, and we say it is \emph{essential} if it is not homotopic into a puncture neighborhood, that is, if there is no puncture $p$ such that for any neighborhood $U$ of $p$ the arc can be deformed to be contained in $U$. Note that an arc is essential if its endpoints are distinct punctures or, if both punctures are the same, then the arc is essential if it cannot be deformed to be arbitrarily close to said puncture.

\begin{theorem}[{\cite[Theorem 1.5]{przytycki2014}}]\label{theorem_przytycki}
    Let $S$ be an oriented punctured surface of finite type, without boundary, and with Euler characteristic $\chi < 0$. Let $\mathcal A$ be a set of essential simple arcs on $S$ that are pairwise non-homotopic and intersect pairwise at most $k$ times. Then, $\vert \mathcal A\vert = O(\vert \chi\vert^{k+1})$.
\end{theorem}

Note that this result only concerns \emph{orientable} surfaces without boundary. In the proof of \autoref{theorem_numberofsequencespolyhedral} we also need to deal with non-orientable surfaces: we will use the orientable double cover of the surface to reduce the problem to the orientable case stated here.

The main idea of the proof of \autoref{theorem_numberofsequencespolyhedral} is as follows. Suppose we fix our surface $S$, and let $S'$ be the surface that results from puncturing $S$ at all its vertices. Then, two saddle-free shortest paths on $S$ with the same endpoints $x,y$ lying in face interiors have the same edge sequence if and only if they're homotopic in $S'$ (where we take homotopy with fixed $x$ and $y$). A certain rephrasing of this idea, formalized and proved in \autoref{claim_recoveredgeseq}, allows us to transfer the notion of edge sequences to homotopy relations among paths in a punctured surface. In this more topological setup, we can apply \autoref{theorem_przytycki} with the right collection of arcs. Indeed, some care is needed to address the technicalities arising in the argument. This is mostly handled in lemmas \ref{lemma_picksigma} and \ref{lemma_pickhats}.

Observe that there is a finite number of combinatorial path kinds: every path kind has length at most $O(nh)$, so we can crudely bound the total number of path kinds by $n^{O(nh)}$.

Let $r$ be an arbitrary nonvertex point of $S$, and consider its shortest path map. Let $K = O(n^2h)$ be the number of regions in said shortest path map as given by \autoref{theorem_shortestpathmap}. Let us fix a consistent tie-breaking rule for its shortest-path map, thus fixing a shortest path from $r$ to $z$ for each point $z\in S$, denoted by $\sigma_z$. By consistent, we mean that if a point $u$ lies on $\sigma_z$, then $\sigma_u$ is contained in $\sigma_z$.

We say a saddle-free shortest path $\pi$ in $S$ with endpoints $x,y$ is \emph{$r$-good} (or just \emph{good}) if 
\begin{romanenumerate}
    \item $\pi$ does not contain $r$.
    \item $x$ and $y$ lie in open regions of the shortest path map of source $r$.
    \item $\sigma_x$ and $\sigma_y$ do not overlap with $\pi$.
\end{romanenumerate}

Here we say two paths overlap whenever they share a subpath of positive length. For a good shortest path $\pi$ with endpoints $x$ and $y$, define its \emph{characteristic loop} $C_\pi$ as the loop formed by $\sigma_x$, $\pi$, and $\sigma_y$. Note that $C_\pi$ need not be simple, since it may self-intersect.

The following technical lemma allows us to pick one good path representing each path kind satisfying some technical conditions.

\begin{restatable}{lemma}{picksigmalemma}\label{lemma_picksigma}
    We can simultaneously pick a representative good shortest path $\pi_\xi$ for each saddle-free path kind $\xi$ so that:
    \begin{romanenumerate}
        \item No two representatives share endpoints.
        \item No characteristic loop of a representative contains an endpoint of another representative.
        \item No representative path overlaps the characteristic loop of a different path.
    \end{romanenumerate}
\end{restatable}

Let $\Sigma$ denote the family of representative paths chosen in the above lemma, and let $Z$ be the set of endpoints of the paths in $\Sigma$. For a surface $S$ with a boundary, we define the double of $S$ along its boundary as the surface obtained by attaching two copies of $S$ along their boundaries by identifying each point in the boundary of a copy with the same point in the other copy. For instance, the topological double of a disk is a sphere, and the topological double of a cylinder is a torus.

If $S$ has a boundary, let $\ol S$ be the double of $S$ along its boundary, and shorten $V = V(S)$, $\ol V = V(\ol S)$. Otherwise, set $\ol S = S$ and $\ol V = V = V(S)$. Define $M = \ol S\backslash\ol V$. 
Fix an arbitrary point $c_f$ in the interior of each face $f$ of $S\subset \ol S$. For each $z\in Z \subset S \subset \ol S$, consider the face $f_z$ of $S$ containing $z$, and let $\nu_z$ be the straight segment from $z$ to $c_{f_z}$ inside $f_z$. 

We need the following technical lemma, which modifies the paths from $r$ to the points $z\in Z$ given by the shortest path map so that the paths satisfy the conditions needed to apply \autoref{theorem_przytycki}.

\begin{restatable}{lemma}{pickhatslemma}\label{lemma_pickhats}
    There exist modified paths $\hat\sigma_z$ in $M$ from $r$ to any point $z \in Z$ such that the following properties hold.
    \begin{romanenumerate}
        \item The paths $\hat\sigma_z$ over $z\in Z$ have mutually disjoint interiors.
        \item Each $\pi \in \Sigma$ with endpoints $x$ and $y$ meets $\hat\sigma_x$ and $\hat\sigma_y$ only at $x$ and $y$, respectively.
        \item If $\pi\in\Sigma$ and $z\in Z$ is not an endpoint of $\pi$, then paths $\pi$ and $\hat\sigma_z$ intersect at most once, and if they do, the intersection is transverse and lies in the relative interior of both paths.
        \item The paths $\hat\sigma_z\nu_z$ for $z\in Z$ belong to at most $2K$ homotopy classes in $M$ relative to their endpoints $r$ and $c_{f_z}$. Note that two of these paths $\hat\sigma_{z_1}\nu_{z_1}$ and $\hat\sigma_{z_2}\nu_{z_2}$ can only be homotopy equivalent relative to $r$ and their corresponding $c_{f_z}$ if $z_1, z_2\in Z$ lie on the same face of $S$.
    \end{romanenumerate}
\end{restatable}
\begin{figure}[!tb]
    \centering
    % Requires tikz and its arrows.meta library. Natural width: approximately 9 cm.
\begin{tikzpicture}[x=1cm,y=.65cm,line cap=round,line join=round,
    font=\small,>=Stealth,
    face/.style={fill=black!3,draw=black!55,line width=.4pt},
    source/.style={draw=black,line width=.65pt},
    representative/.style={draw={rgb,255:red,0;green,0;blue,128},line width=1.1pt},
    auxiliary/.style={draw={rgb,255:red,160;green,65;blue,55},line width=.65pt,densely dashed},
    point/.style={circle,fill=black,inner sep=1.2pt}]
\coordinate (r) at (4.2,5.05);
\coordinate (x) at (1.65,2.65);
\coordinate (y) at (6.75,2.65);
\coordinate (cx) at (1.12,2.98);
\coordinate (cy) at (7.30,2.96);
% The shaded triangles are the endpoint faces of S.
\path[face] (.25,2.05)--(2.80,2.10)--(1.02,3.85)--cycle;
\path[face] (5.62,2.10)--(8.17,2.05)--(7.35,3.85)--cycle;
\node[left] at (.20,2.85) {$f_x$};
\node[right] at (8.22,2.85) {$f_y$};
% These three paths form the modified characteristic loop.
\draw[source,->] (r) .. controls (2.55,5.05) and (1.05,4.10) .. (x);
\draw[source,->] (r) .. controls (5.85,5.05) and (7.35,4.10) .. (y);
\draw[representative,->] (x)--(y);
\node[above,text={rgb,255:red,0;green,0;blue,128}] at (4.25,2.6) {$\pi$};
\node[left] at (2.13,4.64) {$\hat\sigma_x$};
\node[right] at (6.27,4.64) {$\hat\sigma_y$};
\node at (4.20,4.02) {$L_\pi$};
% Paths to the fixed interior points of the endpoint faces.
\draw[auxiliary,->] (x)--(cx);
\draw[auxiliary,->] (y)--(cy);
\node[left,text={rgb,255:red,160;green,65;blue,55}] at (1.35,2.59) {$\nu_x$};
\node[right,text={rgb,255:red,160;green,65;blue,55}] at (7.07,2.59) {$\nu_y$};
\node[point,label={[inner sep=1pt,label distance=1pt]below:$x$}] at (x) {};
\node[point,label={[inner sep=1pt,label distance=1pt]below:$y$}] at (y) {};
\node[point,label=above:$r$] at (r) {};
\node[point,label={[inner sep=1pt,label distance=0pt]above:$c_{f_x}$}] at (cx) {};
\node[point,label={[inner sep=1pt,label distance=0pt]above:$c_{f_y}$}] at (cy) {};

\end{tikzpicture}
    \caption{Setup of \autoref{lemma_pickhats} for a representative $\pi$. $L_\pi$ denotes the loop $\hat\sigma_x\pi\hat\sigma_y^{-1}$.}
    \label{fig:path-kind-setup}
\end{figure}
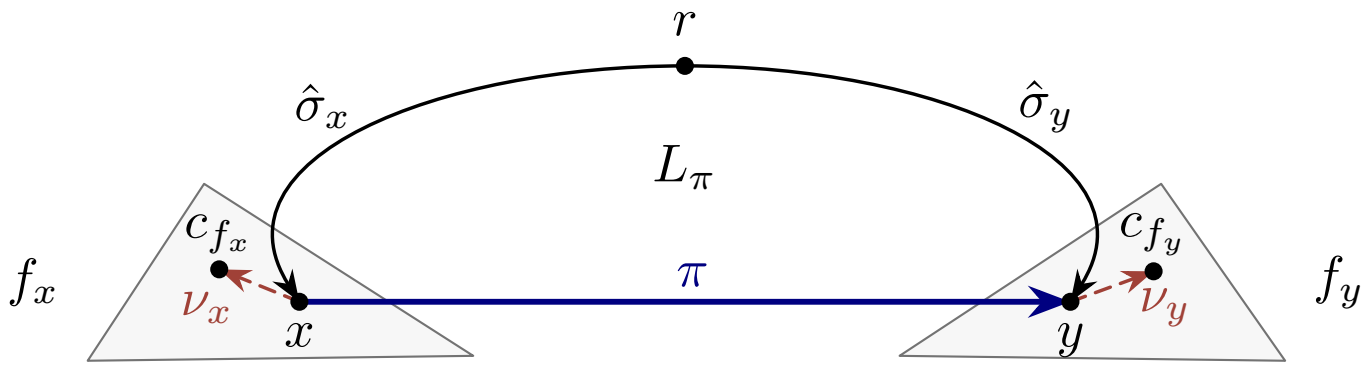

The modified paths $\hat\sigma_z$ do not need to be shortest paths: at this point, we're only interested in them from a topological point of view.

Now we are ready to prove the main result using this setup.
\begin{proof}[Proof of \autoref{theorem_numberofsequencespolyhedral}]
    We fix a source $r$ in the interior of a face and its consistently tie-broken shortest path map. Let $K$ be the number of regions of said shortest path map, and recall that $K=O(n^2h)$ by \autoref{theorem_shortestpathmap}. Let $\Sigma$ be the set of good representatives obtained in \autoref{lemma_picksigma}, and apply \autoref{lemma_pickhats} to obtain the modified paths $\hat\sigma_z$. Keep the notation $\nu_z$ and $M$ from \autoref{lemma_pickhats}, and let $F = M\backslash\{r\}$ be $M$ with a puncture at $r$. 

    For a good representative $\pi$, arbitrarily ordered as going from $x$ to $y$, define its \emph{modified characteristic loop} $L_\pi = \hat\sigma_x\pi\hat\sigma_y^{-1}$. By conditions (i) and (ii) in \autoref{lemma_pickhats}, $L_\pi$ is a simple arc in $F$. We claim that for different $\pi_1,\pi_2\in \Sigma$, $L_{\pi_1}$ and $L_{\pi_2}$ intersect in at most $5$ points. Let $x_i$ and $y_i$ be the endpoints of $\pi_i$ for $i=1,2$. We know that $\hat\sigma_{x_1}$ and $\hat\sigma_{y_1}$ intersect $\pi_2$ at most once by condition (iii), and vice versa. By condition (i), we have that $\hat\sigma_{x_1},\hat\sigma_{y_1},\hat\sigma_{x_2},\hat\sigma_{y_2}$ have mutually disjoint interiors. Therefore, the only possible intersections are one between $\pi_1$ and $\pi_2$, two between $\hat\sigma_{x_1}\cup\hat\sigma_{y_1}$ and $\pi_2$, and two between $\hat\sigma_{x_2}\cup\hat\sigma_{y_2}$ and $\pi_1$.

    We claim that $F$ has negative Euler characteristic with absolute value $\vert \chi(F)\vert = O(n)$. Indeed, these facts follow directly from \autoref{lemma_euler1}, \autoref{lemma_euler2}, and Euler's formula.

    Let us choose one representative of each homotopy class in $F$ among the $L_\pi$ for $\pi\in\Sigma$, and denote this set of representatives by $\Lambda$. We claim that $\vert\Lambda\vert = O(n^6)$. Let $\Lambda'$ be obtained from $\Lambda$ by removing the representative of the homotopy class of nonessential loops, if present. Indeed, any two nonessential loops with both endpoints at the puncture $r$ must be homotopic. Note that it suffices to prove $\vert\Lambda'\vert = O(n^6)$. This  is a technicality needed to apply \autoref{theorem_przytycki}, since the result requires the set of loops it is applied to contain only  essential loops. 
    
    If $F$ is orientable, this follows directly from \autoref{theorem_przytycki} applied to $\Lambda'$ on $F$. If $F$ is not orientable, we may apply a similar argument on its orientable double cover. Indeed, let $p\colon \tilde F \to F$ be the orientable double cover. Recall that $\chi(\tilde F) = 2\chi(F)$, as can be seen by noticing that the double cover is a degree-two covering and applying Euler's formula.
    Let $r^+$ and $r^-$ be the two lifts of $r$ in the double cover. Note that $r^+$ and $r^-$ denote two punctures in  the double cover, rather than points.  
    Note that the lifts of the loops in $\Lambda'$ are still essential, since otherwise projecting them would yield nonessential loops.
    For each $L_\pi \in \Lambda'$, consider its lift $\hat L_\pi$ to the double cover starting at $r^+$. Note that $\hat L_\pi$ will end at either $r^+$ or $r^-$ depending on whether $L_\pi$ reverses local orientation on $F$. Observe that the loops in $\Lambda$ are still pairwise non-homotopic after the lift, and still intersect at most five times pairwise. Since $\tilde F$ is orientable, and $\chi(\tilde F) = 2\chi(F) < 0$, we may apply \autoref{theorem_przytycki} to the lifts of the paths of $\Lambda'$ on $\tilde F$ to obtain that $\vert \Lambda'\vert = O(n^6)$.

    We now show that if the homotopy class of $L_\pi$ is given, then there are $O(K^2)$ possible edge sequences that $\pi$ can take. Suppose $\pi$ has endpoints $x$ and $y$ respectively lying on faces $f_x$ and $f_y$. Let $c_x \coloneqq c_{f_x}$ and $c_y \coloneqq c_{f_y}$ be the interior points of $f_x$ and $f_y$ given in point (iv) of \autoref{lemma_pickhats}. Recall that $L_\pi$ is given by $\hat\sigma_x\pi\hat\sigma_y^{-1}$. Let $W_\pi$ be the path from $c_x$ to $c_y$ in $M$ given by $\nu_x^{-1}\pi\nu_y$. 

    The following claim is the key to our approach, as was outlined in the overview.
    \begin{restatable}{claim}{claimrecover}\label{claim_recoveredgeseq}
        The homotopy class of $W_\pi$ in $M$, relative to its endpoints $c_x$ and $c_y$, uniquely determines the path kind of $\pi$.
    \end{restatable}

    Finally, note that since $W_\pi$ can be obtained by deforming
    \[
    \nu_x^{-1}\pi\nu_y = (\hat\sigma_x\nu_x)^{-1}L_\pi(\hat\sigma_y\nu_y),
    \]
    on $M$, the homotopy class of $W_\pi$ in $M$ is uniquely determined by the homotopy classes of $\hat\sigma_x\nu_x$, $\hat\sigma_y\nu_y$, and $L_\pi$. By \autoref{lemma_pickhats}, there are at most $2K$ possible homotopy classes for each of $\hat\sigma_x\nu_x$ and $\hat\sigma_y\nu_y$. And, since we showed $\vert\Lambda\vert = O(n^6)$, there are at most $O(n^6)$ possible homotopy classes for $L_\pi$. Therefore, there are at most $O((2K)^2n^6) = O(K^2n^6) = O(n^{10}h^2)$ possible homotopy classes for $W_\pi$. Since we observed that one can recover the edge sequence of $\pi$ from the homotopy class of $W_\pi$, we can conclude that there are $O(n^{10}h^2)$ possible edge sequences for a saddle-free shortest path $\pi$.
\end{proof}

\picksigmalemma*

\begin{proof}
    Observe that for each path kind $\xi$, there are open disks $U_\xi, V_\xi\subset S$ such that for every pair of points $(x,y)\in U_\xi \times V_\xi$, there is a shortest path from $x$ to $y$ of edge sequence $\xi$. Indeed, let $\pi$ be any representative of $\xi$. Let $\pi'$ be a shortest path contained in $\pi$ obtained by moving $\pi$'s endpoints into itself by a sufficiently small distance. Note that $\pi'$ is still a shortest path, and let $a$ and $b$ be its endpoints. Notice that $\pi'$ is the only shortest path from $a$ to $b$. Indeed, if a different shortest path $\sigma$ from $a$ to $b$ existed, it would have to leave $a$ and $b$ at angles different from those of $\pi'$. Then, after substituting $\pi'$ for $\sigma$ in $\pi$, the resulting path would be a shortest path with a turn inside a face, impossible. We claim that every shortest path between points sufficiently close to $a$ and $b$ has edge sequence $\xi$. Otherwise, by compactness, a sequence of shortest paths with endpoints tending to $a$ and $b$ and with different edge sequences would converge, after taking a subsequence, to $\pi'$, the unique shortest path from $a$ to $b$. Since $\pi'$ avoids vertices and crosses edges transversely, local straightness forces these nearby shortest paths to cross the same edges in the same order, a contradiction. We may therefore choose sufficiently small open disks $U_\xi$ and $V_\xi$ centered at $a$ and $b$.
    
    Now the problem reduces to choosing a pair of endpoints $(x_\xi,y_\xi) \in U_\xi\times V_\xi$ for every path kind $\xi$ such that the conditions are satisfied. This can be done by choosing $x_\xi,y_\xi$ one path kind $\xi$ at a time: each restriction needed to keep satisfying (i), (ii) and (iii) rules out a measure-zero subset of $U_\xi\times V_\xi$, so $x_\xi$ and $y_\xi$ can be chosen at each step. 
\end{proof}

\pickhatslemma*

\begin{proof}
    Note that the $\hat\sigma_z$ paths in the lemma (see \autoref{fig:path-kind-setup}) need not be shortest paths. The idea is to slightly deform the already existing paths $\sigma_z$ for $z\in Z$ to satisfy the given conditions. We start with $\hat\sigma_z = \sigma_z$. Note that the paths $\sigma_z$ already satisfy (ii) and (iii) thanks to the representatives being good and satisfying the conditions in \autoref{lemma_picksigma}. Thus, those conditions only need to be maintained.
    
    Observe that any two paths $\sigma_x$ and $\sigma_y$ agree up to any of their common points since the shortest-path map from $r$ is consistently tie-broken. Therefore, the union of all the paths $\sigma_z$ for $z\in Z$ is an embedded tree $A$ with leaf set $Z$. Note that the tree only splits into different branches at $r$ or vertices of $\ol S$.
    
    First, we modify $\hat\sigma_z$ to avoid vertices of $S$. We can do this in small disjoint disk neighborhoods of the vertices of $\ol S$ traversed by $A$. Inside each disk, replace the vertex by a small circle, join the incident branches to it, and remove an open interval between consecutive attachment points. This gives an embedded tree $A'\subset M$, whose paths from $r$ to $z$ define the modified $\hat\sigma_z$. The neighborhoods are picked small enough to avoid every $\pi\in\Sigma$. This is possible since every $\pi\in\Sigma$ is vertex-free. Note that this transformation maintains (ii) and (iii).

    Now, we modify the $\hat\sigma_z$ to ensure their interiors are disjoint. This can be done by working on a sufficiently small neighborhood of the tree $A'$, which will be a topological disk contained inside $M$, and separating the paths according to the order of the branches in this disk. This separation is a homotopy in $M$ fixing the endpoints. By making the transformation small enough, no new intersections between the $\hat\sigma_z$ and $\pi\in\Sigma$ are introduced, and the existing ones do not disappear. Thus, this transformation also maintains (ii) and (iii).

    After these two transformations, (i), (ii), and (iii) are guaranteed, and the $\hat\sigma_z$ paths are well-defined paths in $M$. It remains to show that (iv) holds. Fix a region $R$ of the shortest path map, and consider paths $\sigma_z$ for $z\in Z\cap R$. Observe that these paths have the form of a common prefix up to a last saddle $v$, followed by some saddle-free path with fixed edge sequence. If no such saddle exists, set $v=r$. When we modified the $\sigma_z$ paths to avoid vertices of $S$, the modifications along their common prefix before $v$ were the same. At $v\ne r$, the modified paths enter the small circle at the same point and follow one of its two directions without passing through the removed interval. For each direction, the fixed final edge sequence, followed by $\nu_z$, determines a homotopy class in $M$ relative to $r$ and $c_{f_z}$. Indeed, we may move the crossing points within their edges and $z$ within its face while keeping these endpoints fixed and avoiding vertices. If $v=r$, there is only one class, since $r$ is retained in $M$. The subsequent separation does not change these classes. Therefore, with $R$ fixed, we get at most two possible homotopy classes in $M$ for the paths $\hat\sigma_z\nu_z$. Since there are $K$ possible regions, (iv) follows.
\end{proof}

\claimrecover*
\begin{claimproof}
        Since $M$ is obtained from $\ol S$ by removing its vertices, it can be deformation retracted onto the dual graph of its triangulation, with one dual vertex in each face and one dual edge crossing each edge of $\ol S$. We choose the dual vertices in the faces of $S$ to be the points $c_f$.
    
        Under this retraction, $W_\pi$ is homotopic to the dual walk recording the edges crossed by $\pi$; the paths $\nu_x^{-1}$ and $\nu_y$ contribute no crossings. This walk has no immediate backtracking: within each face, $\pi$ is straight and therefore cannot enter and leave through the same side. In a graph, a homotopy class relative to its endpoints has a unique reduced walk. Thus the homotopy class of $W_\pi$ determines this walk, and hence the edge sequence of $\pi$.
    \end{claimproof}

\subsection{Constructing shortest path edge sequences}
\label{subsection_sequencecomputation}
\iffalse
\textbf{Notation.}
\begin{itemize}
    \item A path $\pa$ on $S$ is said to \emph{traverse} a sequence of edge $\xi$ if the edges of $S$ crossed by $\pa$ are exactly those in $\xi$, and in the same order.
    \item A sequence of edges of $S$ is called a saddle-free shortest path edge sequence if there exists a saddle-free shortest path $\pa$ that traverses $\xi$.  
    \item We say $x$ and $y$ are visible in unfolding if ...
    \item  We denote by $\pa_{\xi}(x,y)$ the shortest path from $x$ to $y$ that traverses $\xi$.
    \item Particular things for this section: See below.
    \item \rli{During all of this section, when I consider an edge of $S$, I think of it as a closed (not open) segment. What is the standard in this throughout the paper?} \rli{Yeah they are closed.}
\end{itemize}
\fi
We present an algorithm to find all saddle-free shortest path edge sequences in a given polygonal surface $S$. Our approach here is based on that of \cite{Hwang89}. Their paper provides an $O(n^6\log n)$ algorithm that, among other things, computes all shortest path edge sequences of a convex polyhedron. However, we need to make several adaptations to their algorithm to account for nonconvexity.

Throughout this subsection, we include the starting and ending edges in an edge sequence whenever the corresponding path endpoints lie on edges.

The following theorem describes how to construct the data structure we will maintain and use to find all saddle-free shortest path edge sequences starting at a certain edge.

\theoremsaddlefreekinds*
\begin{proof}
    We will construct $T$ iteratively, adding one vertex at each step. Let us state some definitions before describing the algorithm.   
    Given $b\in T$, we say an edge sequence $\xi$ in $S$ is an \emph{endpoint-extension} of $\xi(b)$ if it consists of $\xi(b)$ followed by a sequence of edges all having a fixed endpoint of $\phi(b)$ as an endpoint. Furthermore, we say an endpoint-extension $\xi$ of $\xi(b)$ is \emph{nonrepeating} if the part of $\xi$ after $\xi(b)$ does not contain any edge of $S$ twice.
    
    Note that there are at most $O(n)$ edge sequences that are nonrepeating endpoint-extensions of $\xi(b)$, but the same is not true if we don't restrict ourselves to nonrepeating. The following claim allows us to consider only nonrepeating endpoint-extensions.
    
    \begin{claim}\label{claim_nonrepeating_extension}
         Let $\pi$ be a saddle-free shortest path and let $v$ be a vertex of $S$. Suppose $(e_1,\dots,e_k)$ is a subsegment of the edge sequence of $\pi$ such that $v$ is an endpoint of all $e_i$. Then $e_1,\dots,e_k$ are pairwise distinct.
    \end{claim}
    \begin{claimproof}
        Suppose that $\pi$ traverses the same edge $e$ twice, at points $p$ and $q$. Within each face traversed between these points, consider the Euclidean distance to its corner $v$. These distances agree across the intervening edges, since all those edges have $v$ as an endpoint. Each straight portion of $\pi$ joins interior points of two distinct sides incident to $v$, so it does not lie on a line through $v$. Its length is therefore strictly greater than the absolute change in its distance to $v$. Summing this inequality for the straight portions of $\pi$ between $p$ and $q$ yields that the length of the section of $\pi$ between $p$ and $q$ is strictly greater than $\vert\vert vp\vert - \vert vq\vert\vert$. But the right-hand side is exactly the length of the segment joining $p$ and $q$ along $e$. Therefore, replacing the section of $\pi$ between $p$ and $q$ by this segment reduces the length of $\pi$, thus contradicting the fact that $\pi$ is a shortest path.
    \end{claimproof}
    
    Suppose that, at a certain point in the procedure, $a$ is a vertex of $T$. We define $R(a)$ as the set of pairs of points $(x,y) \in e_0\times \phi(a)$ such that 
    \begin{alphaenumerate}
        \ii $x$ and $y$ are visible in $\xi(a)$.
        \ii $\vert \pa_{\xi(a)}(x,y)\vert \le \vert \pa_{\xi}(x,y)\vert$ for every nonrepeating endpoint-extension $\xi$ of $\xi(b)$ for some $b\in T$, ending at $\phi(a)$ and under which $x,y$ are visible.
        \ii $\vert \pa_{\xi(a)}(x,y)\vert \le \vert \pa\vert$ for all saddled paths $\pa$ from $x$ to $y$.
    \end{alphaenumerate}
    Note that (b) implies that $\vert \pa_{\xi(a)}(x,y)\vert \le \vert \pa_{\xi(b)}(x,y)\vert$ for all $b\in T$ such that $\phi(a) = \phi(b)$ and $x,y$ are visible in $\xi(b)$. For clarity, we shall refer to this weaker condition as (b'). 
    
    Let $\ol{R(a)}$ denote the closure of $R(a)$ in $e_0\times \phi(a)$ with its usual topology. Note that all $(x,y) \in \ol{R(a)}$ satisfy (b) and (c), but not necessarily (a), since $(x,y)\in\ol{R(a)}$ must be weakly visible in $\xi$ but not necessarily visible. Note that the converse of this statement is false: there might be $(x,y)\in e_0\times\phi(a)$ that are weakly visible in $\xi$ and satisfy (b) and (c) but that do not belong to $\ol{R(a)}$. 

    We define the weight of a vertex $a$ as
    \[
    W(a) = \min\{\vert\pa_{\xi(a)}(x,y)\vert \mid (x,y) \in \ol{R(a)}\}
    \]
    and its equality set as 
    \[
    Eq(a) = \{(x,y) \in \ol{R(a)} \mid \vert\pa_{\xi(a)}(x,y)\vert = W(a)\}
    \]
    If $\ol{R(a)}$ is empty, we set $W(a)$ to be infinity and $Eq(a)$ to be empty. Note that since $\ol{R(a)}$ is compact, $W(a)$ is indeed well defined.

    \begin{claim}\label{claim_computeW}
    Given a vertex $a$ of $T$, we may compute $W(a)$ in time $O(n^{60}h^{15})$.
    \end{claim}
    We postpone the proof of this claim to the end of the whole proof, and focus on the construction of the tree, which we now describe.
    Initially, set $T = \{r\}$ to contain only the root $r$ with $\phi(r) = e_0$. 
    
    At each step, we do as follows. For each leaf $a$ of $T$, we compute $W(a)$. If $W(a)$ is infinite for all leaves $a$, then we terminate the algorithm and return $T$. Otherwise, we select any leaf $a$ of minimal weight and do as follows. 
    We find all edges $e \ne \phi(a)$ of $S$ sharing an endpoint with $\phi(a)$, such that, if $p$ is the parent of $a$ in $T$, then $e$ lies on a face $f$ of $S$ such that $\phi(a)$ is an edge of $f$ but $\phi(p)$ is not an edge of $f$. For all such edges $e$, we add a vertex $v$ to $T$ as a child of $a$, with $\phi(v) = e$. If no such edge $e$ exists, the node $a$ is marked as useless and not considered as a candidate leaf for extension at any future point in the algorithm. When we refer to the leaves of the tree, we ignore leaves declared useless by default, even if not explicitly stated.
        
    In the first iteration of the algorithm, where $T = \{r\}$, the root $r$ is selected automatically as the leaf $a$ of minimal weight. A vertex $v$ with $\phi(v) = e$ is added as a child of $r$ for each edge $e \ne e_0$ belonging to any face $e_0$ also belongs to.
    
    \begin{claim}
    Suppose that, during the above procedure, a leaf $a$ is selected. Then $\xi(a)$ is a vertex-free shortest path edge sequence. 
    \end{claim}
    \begin{claimproof}
        Since the procedure selected $a$, we have that $W(a)$ is not infinite. We can choose any point $(x(a), y(a))\in Eq(a)$, which must exist since $\ol{R(a)}$ is compact and $W(a)$ is finite. We consider two cases.
    
        \textbf{Case 1.} Suppose that $(x, y) = (x(a), y(a)) \in Eq(a)$ is such that $\pa_{\xi(a)}(x,y)$ is saddle-free. We claim that $\pa_{\xi(a)}(x,y)$ is a shortest path. Suppose for the sake of contradiction that there exists a shortest path $\pa$ from $x$ to $y$ with $\vert \pa\vert < \vert \pa_{\xi(a)}(x,y)\vert$. Observe that, because of property (c), $\pa$ must be saddle-free. Let $\xi'$ be the sequence of edges traversed by $\pa$. Because of how $T$ has been constructed, there must exist either a node $b$ such that $\xi' = \xi(b)$, or a leaf $b$ such that $\xi(b)$ is a strict prefix of $\xi'$. If the former happens, then we would have
        \[
        \vert \pa_{\xi(b)}(x,y)\vert = \vert \pa\vert < \vert \pa_{\xi(a)}(x,y)\vert
        \]
        contradicting (b'). If the latter happens, we will contradict the minimality of $W(a)$. Let $z$ be the point where $\pa$ intersects $\phi(b)$. As $\pa$ is a shortest path from $x$ to $y$ and $\pa_{\xi(b)}(x,z)$ is a subpath of $\pa$, $\pa_{\xi(b)}(x,z)$ is a shortest path from $x$ to $z$. This implies that $(x,z)\in\ol{R(b)}$, and hence we have
        \[
        W(b) \le \vert \pa_{\xi(b)}(x,z)\vert \le \vert \pa\vert < \vert \pa_{\xi(a)}(x,y)\vert = W(a),
        \]
        contradicting that $W(a)$ is minimal.
    
        \textbf{Case 2.} Suppose now that $(x,y) = (x(a),y(a)) \in Eq(a)$ is such that $\pa_{\xi(a)}(x,y)$ is not saddle-free. Since $(x,y)\in \ol{R(a)}$, there is a sequence $((x_i,y_i))_{i\ge 1}$ of points in $R(a)$ converging to $(x,y)$. We claim that $\pa_{\xi(a)}(x_i, y_i)$ is a saddle-free shortest path for any large enough $i$.
    
        We argue by contradiction. Suppose that there exists a shortest path $\pa_i$ from $x_i$ to $y_i$ with $\vert\pi_i\vert < \vert\pi_{\xi(a)}(x_i,y_i)\vert$. Again, because of condition (c), $\pi_i$ must be saddle-free. Let $\xi'_i$ denote its edge sequence. Similarly to case 1, we take a node $b_i$ such that either $\xi(b_i) = \xi'_i$ or $\xi(b_i)$ is a strict prefix of $\xi'_i$ and $b_i$ is a leaf. The former case again contradicts property (b'). Since there are finitely many possibilities for $(b_i, \xi'_i)$, we may take a subsequence of indices $i$ over which $(b_i, \xi'_i)$ is the same. Abusing notation, we now suppose that $(b_i, \xi'_i)$ is the same for each $i$ and drop the subindex.
        
        For the latter case, observe that if $\xi'$ endpoint-extends $\xi(b)$, then \autoref{claim_nonrepeating_extension} implies that $\xi'$ is a nonrepeating endpoint-extension since $\pi_i$ is a saddle-free shortest path. Therefore $\vert\pi_i\vert<\vert\pi_{\xi(a)}(x_i,y_i)\vert$ contradicts condition (b), so $\xi'$ cannot endpoint-extend $\xi(b)$. Thus $\phi(a)$ and $\phi(b)$ do not share an endpoint when unfolding along $\xi'$. Therefore, the shortest distance $d$ between $y$ and $\phi(b)$ along $\xi'$ is strictly positive. Define $d_i$ as the shortest distance on $\xi'$ from $y_i$ to $\phi(b)$. It is geometrically clear that $\lim_{i\to\infty} d_i = d > 0$.
        
        Let $z_i$ be the intersection of $\pi_{\xi'}(x_i,y_i)$ and $\phi(b)$. Note that since $\pi_{\xi'}(x_i,y_i)$ is a saddle-free shortest path, $\pi_{\xi'}(x_i,z_i)$ is also a saddle-free shortest path. Hence $(x_i,z_i)\in R(b)$.
        Furthermore,
        \[
        \vert \pi_{\xi'}(x_i,z_i)\vert \le \vert \pi_{\xi'}(x_i,y_i)\vert - d_i.
        \]
        Since $(x_i,y_i)$ tends to $(x,y)$ and $\lim_{i\to\infty}d_i > 0$, for any $i$ large enough we have
        \[
        \vert \pi_{\xi(a)}(x_i,y_i)\vert \le d_i + \vert \pi_{\xi(a)}(x,y)\vert.
        \]
        Therefore, for such an $i$, we may bound
        \begin{align*}
        W(b) &\le 
        \vert \pa_{\xi(b)}(x_i,z_i)\vert 
        \le \vert \pi_{\xi'}(x_i,y_i)\vert - d_i \\
        &\le \vert \pi_{\xi'}(x_i,y_i)\vert + \vert \pi_{\xi(a)}(x,y)\vert - \vert \pi_{\xi(a)}(x_i,y_i)\vert
        < \vert \pa_{\xi(a)}(x,y)\vert
        = W(a).
        \end{align*}
        This contradicts that $a$ is a leaf of minimal weight.
    \end{claimproof}
    
    We can now check that the algorithm indeed produces a pair $(T,\phi)$ with the required property. Indeed, by the claim above, $\xi(a)$ is a shortest path edge sequence starting at $e_0$ for any non-leaf $a \in V(T)$. 
    We need to check that any shortest path edge sequence starting at $e_0$ appears as $\xi(a)$ for some non-leaf $a$. Suppose $\xi = (e_0,e_1,\dots,e_k)$ is a saddle-free shortest path edge sequence of minimal length not appearing as $\xi(a)$ for some non-leaf node $a$. Because $\xi$ is of minimal length, there exists a leaf $a$ of $T$ such that $\xi=\xi(a)$ and thus $e_k = \phi(a)$.
    
    Since $\xi$ is a saddle-free shortest path edge sequence, there are $(x,y)\in e_0\times e_k$ such that $\pi_{\xi}(x,y)$ is a saddle-free shortest path. Such $(x,y)$ must belong to $R(a)$, since it satisfies conditions (a), (b), and (c) due to being a saddle-free shortest path. Therefore, $R(a)$ is not empty, so our algorithm could not have terminated at this point.
    
    As a consequence of the algorithm's correctness, and because of \autoref{theorem_numberofsequencespolyhedral}, the algorithm terminates and $\vert T\vert \le O(n^{11}h^2)$ at all points of the algorithm.

    To end the proof, let us prove \autoref{claim_computeW}, which allows us to compute $W(a)$.

    \begin{claimproof}[Proof of \autoref{claim_computeW}]
    We parametrize $x\in e_0$ and $y\in\phi(a)$ by two variables $\lambda_x,\lambda_y\in [0,1]$. We will describe $R(a)$ as a formula on $\lambda_x$ and $\lambda_y$ in order to apply \autoref{theorem_bruteforcemain}. The formula will take the form $A\land B\land C$, where $A$, $B$, and $C$ encode conditions (a), (b), and (c), respectively. Let us describe how we build each of these pieces.
    \begin{alphaenumerate}
        \ii We may take $A$ to be just $\vis_{\xi(a)}(x,y)$ as described in \autoref{lemma_VISformula}. Indeed, we may write $x$ and $y$ in the correct reference and in terms of $\lambda_x$ and $\lambda_y$. As we know, this requires $O(\vert\xi\vert)$ atoms, which in turn is $O(nh)$ thanks to \autoref{lemma_pathkindlength}.
        
        \item This takes $O(\vert T\vert nh)$ atoms of degree two. First, we compute the set $K$ of edge sequences ending at $\phi(a)$ that are nonrepeating endpoint-extensions of $\xi(b)$ for some $b\in T$. This may be done by iterating over each $b$. Observe that $\vert K\vert = O(\vert T\vert)$ since there are $O(1)$ edge sequences ending at $\phi(a)$ extending $\xi(b)$ for each $b$. We now take 
        \[
        B(\lambda_x,\lambda_y) = \bigwedge_{\substack{\xi\in K}}\left(\lnot\vis_{\xi}(x,y)\lor \vert\pi_{\xi(a)}(x,y)\vert \le \vert\pi_{\xi}(x,y)\vert\right).
        \]
        Note that the inequality $\vert\pi_{\xi(a)}(x,y)\vert \le \vert\pi_{\xi}(x,y)\vert$ may be written in terms of only $\lambda_x$ and $\lambda_y$ by writing the coordinates of $x$ and $y$ on the pertinent unfoldings in terms of $\lambda_x$ and $\lambda_y$. As we saw in the last point, the same applies to $\vis_{\xi}(x,y)$. Again by \autoref{lemma_VISformula}, this takes $O(\vert K\vert nh) = O(\vert T\vert nh)$ atoms.
        
        \item This takes $O(n^6h^2)$ atoms. Let $L$ be the set of combinatorial kinds of saddled shortest paths connecting a point of $e_0$ to a point of $\phi(a)$. This set can be found as follows. Iterate over pairs $(v_1,v_2)$ of vertices of $S$, then over each region of $e_0$ in the shortest path map from $v_1$, and each region of $\phi(a)$ in the shortest path map from $v_2$. There are $O(n^2)$ pairs $(v_1,v_2)$ and $O(n^2h)$ regions on each edge. For each $\xi\in L$, denote by $I_{\xi,e_0}$ the interval of $e_0$ that intersects the region of the shortest path map from $v_1$ corresponding to $\xi$. Similarly, denote by $I_{\xi,\phi(a)}$ the interval of $\phi(a)$ that intersects the region of the shortest path map from $v_2$ corresponding to $\xi$. We take
        \[
        C(\lambda_x,\lambda_y) = \bigwedge_{\substack{\xi\in L}}\left(\lnot (x\in I_{\xi,e_0})\lor \lnot (y\in I_{\xi,\phi(a)})\lor \vert\pi_{\xi(a)}(x,y)\vert \le \vert\pi_{\xi}(x,y)\vert\right).
        \]
        Note that, as in the previous case, we may write everything on the right-hand side in terms of $\lambda_x$ and $\lambda_y$.
    \end{alphaenumerate}
    
    Hence, we may build $\Phi(\lambda_x,\lambda_y) = A\land B\land C$, so that $\Phi$ describes $R(a)$. Furthermore, $\Phi$ has $O(\vert T\vert nh + n^6h^2)$ atoms, constant degree and square-root depth one. Thus we can apply \autoref{theorem_bruteforcemain} on $\Phi$ to optimize $\vert\pi_{\xi(a)}(x,y)\vert^2$ over $R(a)$. Note that, since \autoref{theorem_bruteforcemain} returns an infimum if the minimum is not attained, this is equivalent to optimizing over $\ol{R(a)}$, so the optimization indeed returns $W(a)^2$, from which we can obtain $W(a)$ by taking the square root. The time complexity will be $O(\vert T\vert^5n^{5}h^5 + n^{30}h^{10})$. Using that $\vert T\vert \le O(n^{11}h^2)$ at all points of the algorithm, we conclude that the complexity is $O(n^{60}h^{15}+n^{30}h^{10}) = O(n^{60}h^{15})$.
    \end{claimproof}
    
    Finally, since we need to compute $W(a)$ at most $\vert T\vert$ times for each $a$, it follows that the complexity of the algorithm is  $O(\vert T\vert^2n^{60}h^{15}) = O(n^{82}h^{19})$.
\end{proof}

\iffalse

\subsubsection{Computation of $W$ and $\theta$}\label{subsubsec_W}
\rli{You want to use Global Optimization (Algorithm 14.9 in \cite{AlgInRealAlgGeo}), and the main task is to describe $\ol{R(a)}$ with a quantifier-free formula. With something naive you need $O(n^6)$ polynomials for the formula, leading to $O(n^{30})$ complexity for computing $W(a)$. However, I think that you can do somewhat better if you are smart about choosing the formula. Maybe something like $O(n^3\cdot n^3\cdot (n^{2})^5) = O(n^{16})$. These ways respectively lead to $O(n^{36})$ and $O(n^{22})$ total cost for enumerating all saddle-free shortest path edge sequences. I think this does not matter (or matters little) for our final algorithm, but maybe we still want to write down the faster version of this algorithm? It is like half-one page more work.}

Faster algorithm sketch. If you did naively, you will need $n^6$ polynomials, one for each kind of saddle path from $x$ to $y$ (there are $n^2$ choices for the two vertices of $S$, then $n^2$ for each path kind leading to them). So you do as follows. We partition $e_0$ into $n^3$ intervals. In each interval, the path kinds for the shortest path from $x$ to each vertex $p$ of $S$ are constant. You do the same for $\phi(a)$. Now you iterate over the $n^3\times n^3$ pairs of intervals, and for each pair, you run Global Optimization restricting yourself to the product of those intervals. That way you only need $n^2$ polynomials each time you run global optimization.
\fi

\subsection{Exact algorithm wrap-up}\label{subsection_exactfinal}
Finally, let us prove our main exact result using the results we showed in the last few subsections. We begin proving \autoref{theorem_exactnh}.

\begin{proof}[Proof of \autoref{theorem_exactnh}]
    We first prove that, on a surface $S$ of complexity $n$ and happiness $h$, the diameter and a realizing pair may be computed in time $O(n^{111}h^{29})$.

    First, we apply \autoref{lemma_removeidentifiedendpoints} to $S$. This allows us to assume without loss of generality that no edge of $S$ has its endpoints identified.
    
    We will iterate over pairs of faces $(f_1,f_2)$ of $S$, and for each find a pair of points $(x,y)\in f_1\times f_2$ maximizing $d(x,y)$.

    The main idea is as follows. Thanks to \autoref{lemma_saddledkinds} and \autoref{theorem_saddlefreekinds}, we can build a superset $A$ of the set of all combinatorial path kinds (up to the omission described in the footnote to \autoref{lemma_saddledkinds}) connecting a point from $f_1$ to a point of $f_2$, and $\vert A\vert = O(n^{10}h^2 + n^6h^2) = O(n^{10}h^2)$. Note that if $f_1=f_2$, $A$ is also taken to include the empty edge sequence, which is associated with straight segments inside the face. 
    We will iterate over each combinatorial kind $\xi$ in $A$. For each kind, we will use \autoref{theorem_bruteforcemain} to maximize $\vert \pi_{\xi}(x,y)\vert$ over all $(x,y)\in f_1\times f_2$ such that $\vert \pi_{\xi}(x,y)\vert \le \vert \pi_{\xi'}(x,y)\vert$ for any other kind $\xi' \in A\backslash \{\xi\}$.  
    The main complication is that, in the case where $\xi$ is saddled, a change of reference is needed so that the objective function we maximize becomes polynomial.

    \begin{claim}\label{claim_computexy}
        Given $f_1$, $f_2$, and any path kind $\xi \in A$, we may compute in time $O(n^{99}h^{27})$ a pair $(x,y)\in f_1\times f_2$ maximizing $\vert \pi_{\xi}(x,y)\vert$ such that $x$ and $y$ are weakly visible under $\xi$ and $\vert \pi_{\xi}(x,y)\vert \le \vert \pi_{\xi'}(x,y)\vert$ for any other kind $\xi' \in A\backslash \{\xi\}$ such that $x$ and $y$ are weakly visible in $\xi'$, or report that no $(x,y)\in f_1\times f_2$ satisfies the requirement.
    \end{claim}
    \begin{claimproof}
    Let us first tackle the case where $\xi\in A$ is saddle-free. We parametrize $x = (x_1,x_2)$ using any orthonormal basis on $f_1$, and $y = (y_1,y_2)$ using any orthonormal basis on $f_2$. We will construct a formula $\Phi(x_1,x_2,y_1,y_2)$ and optimize $\vert \pi_{\xi}(x,y)\vert^2$ over its realization. We will construct $\Phi$ as $A\land B\land C$, where $A$, $B$ and $C$ are as follows.
    \begin{alphaenumerate}
        \ii The formula $A$ requires that $x\in f_1$ and $y\in f_2$. Indeed, this can be built as the conjunction of six linear inequalities on $x_1,x_2,y_1,y_2$.
        
        \ii The formula $B$ will impose that $x$ and $y$ are weakly visible in $\xi$. We may thus let $B = \wvis_{\xi}(x,y)$ with $\wvis_{\xi}$ written in terms of $x_1,x_2,y_1,y_2$. This can be done after computing the unfolding of $\xi$ and doing a change of reference.
        
        \ii Formula $C$ will impose that $\vert \pi_{\xi}(x,y)\vert \le \vert \pi_{\xi'}(x,y)\vert$ for any $\xi' \in A\backslash \{\xi\}$. Indeed, we may take
        \[
        C = \bigwedge_{\xi'\in A\backslash \{\xi\}} \left(\lnot \wvis_{\xi'}(x,y)\lor \vert \pi_{\xi}(x,y)\vert \le \vert \pi_{\xi'}(x,y)\vert\right).
        \]
        Once again, we can employ the needed reference changes to express everything in terms of $x_1$, $x_2$, $y_1$ and $y_2$.
    \end{alphaenumerate}
    Let us discuss the complexity of the formula $\Phi$. It is clear that the degree is constant and that the square-root depth is at most $1$. On the other hand, the number of atoms is $O(\vert A\vert nh)$, with the dominant source of atoms being the $\vert A\vert - 1$ WVIS clauses in $C$, each containing $O(nh)$ atoms.
    
    Assume now that $\xi$ is not saddle-free. Suppose $\xi$ has initial and final vertices $v_1$ and $v_2$, so that $\xi$ can be seen as an unfolding from $f_1$ to $v_1$, a fixed shortest path from $v_1$ to $v_2$, and an unfolding from $v_2$ to $f_2$. 
    \begin{figure}[!tb]
        \centering
        \includegraphics[width=\textwidth]{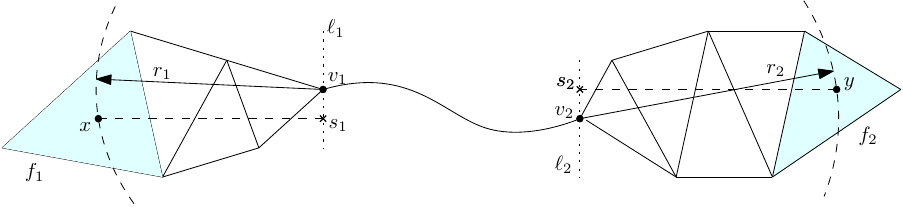}
        \caption{Reparametrization of $x$ and $y$. Note how there is a single $x\in f_1$ for each $(r_1,s_1)$ and a single $y\in f_2$ for each $(r_2,s_2)$.}
        \label{fig:reference-change}
    \end{figure}
    Let us work on the unfolding of $\xi$ between $f_1$ and $v_1$, as illustrated in \autoref{fig:reference-change}. Fix any line $\ell_1$ through $v_1$ such that $f_1$ lies in one of the closed half-planes $\ell_1$ determines. Fix any linear coordinate on $\ell_1$. We identify each $x \in f_1$ by a pair $(r_1,s_1)$, where $r_1$ is the distance between $x$ and $v_1$, and $s_1$ is the position on $\ell_1$ of the projection of $x$ onto $\ell_1$. Consider the standard reference on $f_1$ with $v_1$ at $(0,0)$, vertical axis $\ell_1$, and a nonnegative horizontal coordinate for every point in $f_1$. We may uniquely recover any $x\in f_1$ in this reference from $r_1$ and $s_1$ simply as $(\sqrt{r_1^2-s_1^2}, s_1)$. We may analogously parametrize $y$ as a pair $(r_2,s_2)$.

    We can now argue as in the previous case: we may write each formula $A$, $B$ and $C$ in terms of $r_1,s_1,r_2,s_2$, without changing the number of atoms, leaving the degree constant, and increasing the square-root depth by one. In this reference, we may optimize $r_1+r_2+d(v_1,v_2)$, which is a polynomial. When rewriting the formulas $A,B,C$ in terms of $r_1,s_1,r_2,s_2$, we will add 
    \[
    \land (r_1\ge 0)\land (r_2\ge 0) \land (r_1^2\ge s_1^2) \land (r_2^2 \ge s_2^2)
    \]
    to the right of the formula to ensure the resulting formulas are well-defined. Note that these $4$ inequalities are automatically true for $r_1,s_1,r_2,s_2$ coming from actual points $x,y$.
    
    Hence, we may apply \autoref{theorem_bruteforcemain} in both cases to obtain the desired pair $(x,y)$. Note that, since we're optimizing over a compact set, the concrete pair $(x,y)$ will always be returned when the feasible set is nonempty. Furthermore, by \autoref{lemma_VISformula} and our bounds on $\vert A\vert$, it follows that $\Phi$ has $O(\vert A\vert nh) = O(n^{11}h^3)$ atoms in both cases, so the complexity will be $O(n^{99}h^{27})$.
    \end{claimproof}

Using the claim, we do as said. We iterate over all tuples $(f_1,f_2,\xi)$ of two faces and a kind joining at least one pair of points between the faces, and apply \autoref{claim_computexy} to obtain the associated pair of points $(x,y)$ and $\vert\pi_{\xi}(x,y)\vert$. If \autoref{claim_computexy} reports no feasible $(x,y)$ exists, we skip the choice of $(f_1,f_2,\xi)$.

\begin{claim}
    Among the obtained pairs $(x,y)$, the one maximizing $\vert \pi_{\xi}(x,y)\vert$ for the pertinent path kind $\xi$ is a diametral pair.
\end{claim}
\begin{claimproof}
    Observe that, if \autoref{claim_computexy} returns $(x,y)$ for the input $(f_1,f_2,\xi)$, then $\pi_{\xi}(x,y)$ indeed is a shortest path, and thus $d(x,y) = \vert\pi_{\xi}(x,y)\vert$. In particular, $\vert \pi_{\xi}(x,y)\vert$ will never surpass the diameter of $S$.
    
    Now suppose that $x_0,y_0\in S$ form a diametral pair. Let $f_1$ and $f_2$ be any faces respectively containing $x_0$ and $y_0$, and choose $\xi\in A$ under which $x_0,y_0$ are weakly visible and $|\pi_\xi(x_0,y_0)|=d_S(x_0,y_0)$; such a choice exists by our construction of $A$. It follows that when applying \autoref{claim_computexy} to $f_1,f_2,\xi$, we will obtain a pair $(x,y)$ with $d(x,y) = \vert \pi_{\xi}(x,y)\vert = \vert \pi_{\xi}(x_0,y_0)\vert = d(x_0,y_0)$, hence a diametral pair.
\end{claimproof}

Let us discuss the complexity of our algorithm. The two potential bottlenecks are the computation of all saddle-free shortest path kinds in \autoref{subsection_sequencecomputation} and this final proof. The former took time $O(n^{83}h^{19})$. The complexity of the latter comes from multiplying the number of choices of $(f_1,f_2,\xi)$, which is $O(n^2\vert A\vert) = O(n^{12}h^2)$, to the complexity $O(n^{99}h^{27})$ of \autoref{claim_computexy}. This results in complexity $O(n^{111}h^{29})$, which will be the bottleneck of the whole algorithm.
\end{proof}

Finally, we put \autoref{theorem_exactnh} and \autoref{theorem_happinesspreprocessing} together to prove our main result.

\ExactDiameterTheorem*
\begin{proof}
    We first apply \autoref{theorem_happinesspreprocessing} on our input portalgon $S$. Indeed, with the preprocessing routine, we obtain a surface $S'$ isometric to $S$ of complexity $O(n\log r)$ and happiness $O(n\log n\log^2 r)$. By applying \autoref{theorem_exactnh} on $S'$, we find its diameter in time
    \[
    O((n\log n\log^2 r)^{29}(n\log r)^{111}) = O(n^{140}\log^{29}n\log^{169}r).
    \]
    Afterwards, since $S$ and $S'$ are isometric and \autoref{theorem_happinesspreprocessing} gives a data structure allowing point recovery, we may recover the diameter and a diametral pair of $S$ from the corresponding results for $S'$.
\end{proof}

\section{Approximation algorithm via an embedded Steiner spanner}
We approximate the geodesic diameter by constructing a weighted graph embedded on $S$.
Its terminals form a net of the surface, and its distances between terminals approximate their geodesic distances. 
Let $D=\diam(S)$, and let $L_{\max}$ denote the length of the longest input edge.

\ApproximateDiameterTheorem*

We first reduce the theorem to a discretization lemma and state the graph algorithms used in the reduction. 
The rest of the section gives the construction, bounds its size, and proves the discretization lemma.

\subsection{Reducing to a discretization problem}
\label{subsec:approx_reduction}

For a weighted graph $G$ and a set $Q\subseteq V(G)$, let $\diam_Q(G)=\max_{x,y\in Q}d_G(x,y)$ be its \emph{terminal diameter on $Q$}.

\lemmamaindiscretization*

The lemma lets us find a far-apart pair on $S$ by finding a pair of terminals whose graph distance is close to $\diam_{Q_\delta}(G_\delta)$.
The graph algorithms we use consider all vertex pairs. The following lemma lets us turn a pair returned by one of these algorithms into a pair of terminals.

\begin{lemma}
\label{lem:approx_terminal_reduction}
Let $G$ be a connected, undirected graph with nonnegative edge weights and terminals $Q$, with $D_Q=\diam_Q(G)>0$. 
In $O((|V(G)|+|E(G)|)\log |V(G)|)$ time we can construct a graph $G'$ of the same asymptotic size and no larger Euler genus, and a number $\Delta$ with $\Delta\le D_Q\le2\Delta$, such that $\diam(G')=D_Q+2\Delta$.
\end{lemma}

\begin{proof}
We run Dijkstra's algorithm from any $q_0\in Q$ and set $\Delta=\max_{q\in Q}d_G(q_0,q)$.
The triangle inequality gives $\Delta\le D_Q\le2\Delta$.
We then run multi-source Dijkstra from $Q$ to compute each vertex's distance to $Q$ and delete the vertices at distance greater than $\Delta$.
Every vertex on a shortest path between two terminals is within $D_Q/2\le\Delta$ of one of its endpoints, so the deletions preserve all terminal distances.
Now let $v$ be any remaining vertex and let $q\in Q$ be a nearest terminal.
A shortest path from $v$ to $q$ has length at most $\Delta$, so every vertex along it is within $\Delta$ of $q$ and remains in the graph.
Every remaining vertex can therefore reach a terminal, and all terminals are connected to one another.

We obtain $G'$ by attaching a leaf to each terminal by an edge of weight $\Delta$.
The deletions and leaf insertions maintain the given embedding on the same surface, so the Euler genus of the supporting surface remains unchanged.
Every vertex of $G'$ is within $\Delta$ of a terminal, so $\diam(G')\le D_Q+2\Delta$. 
The leaves attached to a diametral terminal pair attain equality. 
The two Dijkstra computations and the graph modifications take the stated time.
\end{proof}

Given $u,v\in V(G')$, we recover terminals $x,y\in Q$ as follows.
For an original vertex, we find a nearest terminal by running Dijkstra's algorithm in $G$. For an added leaf, we take its neighbor in $G'$.
Each chosen terminal is within distance $\Delta$ of the corresponding vertex in $G'$. Since terminal distances are the same in $G$ and $G'$, the triangle inequality gives
\[
 d_G(x,y)\ge d_{G'}(u,v)-2\Delta.
\]

We will use the following algorithms to compute or approximate the diameter of planar or minor-free graphs.

\begin{theorem}[{\cite[Theorem 1]{planarGraphDiamApprox}}] \label{thm:planar_diam_approx}
Given a weighted, undirected planar graph $G$ of $n$ vertices with non-negative edge lengths, we can compute a $(1+\varepsilon)$-approximation of its diameter and a pair of vertices at distance at least $(1-\varepsilon)\diam(G)$ in $O(n\log n(\log n+(1/\varepsilon)^5))$ time.
\end{theorem}

\begin{theorem}[{\cite[Theorem~1]{ZhengPriganPlanarDiameter}}] \label{thm:planar_diam_exact}
Given a real-weighted directed planar graph with $n$ vertices and no negative-length cycles, we can compute its diameter and a pair of vertices realizing it in deterministic $\apo(n^{3/2})$ time.
\end{theorem}

\begin{theorem}[{\cite[Theorem~2]{GraphDiamApprox}, using \cite[Theorem~1.3]{CatchingRats}}] \label{thm:apex_diam_approx}
Given an undirected edge-weighted graph $G$ on $n$ vertices excluding an $h$-vertex apex graph as a minor and $\varepsilon>0$, we can compute a $(1+\varepsilon)$-approximation of its diameter and a pair of vertices at distance at least $(1-\varepsilon)\diam(G)$ in deterministic time $h^{O(h)}n\log^2 n/\varepsilon^{3h+2}$.
\end{theorem}

\begin{theorem}[{\cite[Corollary~2]{WeightedMinorFreeDiameter}}]
\label{thm:weighted_minor_free_diam_exact}
Given a real-weighted $n$-vertex $K_h$-minor-free digraph $G$, a Las Vegas algorithm computes its diameter and a pair of vertices realizing it in expected time $\apo_h(n^{2-1/(2h-2)})$, where the hidden constant may depend on $h$.
\end{theorem}

\begin{proof}[Proof of \autoref{thm:approx_main_theorem}]
We can assume $0 < \eps < 1$ as any two vertices will work if $\eps \ge 1$.
First, construct $G_\delta$ and its terminal set $Q_\delta$ using \autoref{lem:main_discretization}, where $\delta = c\eps/\log n$, for some sufficiently small constant $c$.
Apply \autoref{lem:approx_terminal_reduction} to $G_\delta$ and $Q_\delta$ to obtain $G'$.
Delete loops from $G'$ and replace each set of parallel edges by a minimum-weight edge. This preserves all vertex distances.
Run one of the four graph diameter algorithms above on $G'$, choosing a planar algorithm if $g=0$ and a minor-free algorithm otherwise.
Use parameter $\eps/9$ for an approximation algorithm.
For an exact algorithm, use the directed graph obtained by replacing each edge with two oppositely directed arcs of the same weight.
For each vertex in the pair found by the diameter algorithm, take its neighbor in $G'$ if it is an added leaf. 
Otherwise, use Dijkstra's algorithm in $G_\delta$ to find a nearest terminal. Return the resulting pair $x,y$.

Now we show that the output pair indeed has a good approximation guarantee for the diameter.
Let $D_Q=\diam_{Q_\delta}(G_\delta)$. 
By \autoref{lem:main_discretization}, each point of $S$ is within $c^\star\delta L_{\max}\le\eps D/6$ of a terminal, since $L_{\max}\le D$ and the constant in the choice of $\delta$ is sufficiently small.
Hence, there exist two points in $Q_{\delta}$ such that their surface distance is at least $(1-\eps/3)D$. 
Since graph distances are at least surface distances, $D_Q\ge(1-\eps/3)D$.

Let $u,v$ be the two vertices returned by the graph algorithm. They satisfy $d_{G'}(u,v) \ge (1-\eps /9) \diam(G')$.
By the terminal reduction, $d_{G_\delta}(x,y)\ge d_{G'}(u,v)-2\Delta$. Since $\diam(G')=D_Q+2\Delta\le3D_Q$, we get
\[
 d_{G_\delta}(x,y)
 \ge (1-\eps/9)\diam(G')-2\Delta
 = D_Q-(\eps/9)\diam(G')
 \ge (1-\eps/3)D_Q.
\]

Finally, \eqref{eq:approx_terminal_distances} bounds the difference between the graph and surface distances of any terminal pair by $2c^\star\delta\log n\,D\le\eps D/3$. Thus
\[
 d_S(x,y)\ge (1-\eps/3)D_Q-\eps D/3
 \ge \bigl((1-\eps/3)^2-\eps/3\bigr)D
 \ge (1-\eps)D.
\]

Lastly, we prove the claimed running time.
The construction of $G_{\delta}$ and $Q_{\delta}$ takes $\apo(n\delta^{-7/2})=\apo(n\eps^{-7/2})$ time and produces a graph of that size.
Constructing $G'$ takes near-linear time by \autoref{lem:approx_terminal_reduction}. Simplifying it takes near-linear time by sorting its edges by their endpoints.

Recovering the two output terminals from the vertex pair returned by the graph diameter algorithm takes near-linear time in the size of \(G_\delta\), using at most two Dijkstra searches.
Let $N$ be the size of $G'$, so $N=\apo(n\eps^{-7/2})$.

If $g=0$, $G'$ is planar. 
The exact algorithm of \autoref{thm:planar_diam_exact} takes deterministic time $\apo(N^{3/2})=\apo(n^{3/2}\eps^{-21/4})$.
The approximation algorithm of \autoref{thm:planar_diam_approx} takes deterministic time $\apo(N\eps^{-5})=\apo(n\eps^{-17/2})$.

Suppose $g\ge1$. 
The graph $G'$ also embeds in the closed surface of Euler genus $g$ obtained by capping the boundary of $S$.
By the Heawood bound~\cite[Section~1]{DeanHutchinsonHeawood}, a clique embeddable on this surface has at most
$h(g)=\lfloor(7+\sqrt{1+24g})/2\rfloor$ vertices.
Since minors preserve embeddability, $G'$ excludes $K_{h(g)+1}$ as a minor.
By \autoref{thm:weighted_minor_free_diam_exact}, the expected running time is
$\apo_g(N^{2-1/(2h(g))})$.
Since $2h(g)\le 7+\sqrt{1+24g}\le 7+5\sqrt g$, this gives
\[
 \apo_g\!\left((n\eps^{-7/2})^{2-1/(7+5\sqrt g)}\right).
\]

For the deterministic algorithm when $g\ge1$, we use \autoref{thm:apex_diam_approx} with the excluded minor $K_{3,2g+3}$.
It is apex because deleting one of the three vertices in its smaller part leaves a planar graph.
By Euler's formula, an embedded simple bipartite graph satisfies $|E|\le2|V|-4+2g$ when $|V|\ge3$.
For $K_{3,2g+3}$ this would give $6g+9\le6g+8$, so it cannot embed on the surface.
With $2g+6$ vertices in the excluded minor, the deterministic running time is
\[
 g^{O(g)}\,\apo(N\eps^{-3(2g+6)-2})
 =g^{O(g)}\,\apo(n\eps^{-(6g+47/2)}).
\]

Each graph-algorithm bound dominates the preprocessing time, completing all four running-time claims.
\end{proof}

\subsection{Geometric preliminaries}
\label{subsec:approx_geometry}
Fix the absolute angle $\alpha\in(0,\pi/2)$ with $\tan\alpha=10^{-10}$.
We test whether an input angle is below $\alpha$ by comparing its cross product magnitude with $10^{-10}$ times its dot product.
A triangle is \emph{thin} if its smallest angle is less than $\alpha$, and \emph{fat} otherwise. 
A thin triangle has a unique thin angle $\theta$, and its adjacent sides are called \emph{long sides}, while the opposite side is its \emph{short side}.  
Its two other angles belong to $[\pi/2-\alpha,\pi/2]$.

\begin{lemma}\label{lem:approx_side_variation}
If a non-obtuse triangle has thin angle $\theta$, long sides $a,b$, short side $s$, and area $A$, then $\cos\theta\le a/b\le\sec\theta$ and $|a^2-b^2|\le s^2\le2 A\tan\theta$.
\end{lemma}
\begin{proof}
The two non-obtuse base angles give $a\ge b\cos\theta$ and $b\ge a\cos\theta$, and also $|a^2-b^2|\le s^2$.
The cosine rule and $2A=ab\sin\theta$ give
\[
 \frac{s^2}{2A}
 =\frac{a^2+b^2-2ab\cos \theta}{ab \sin \theta}
 =\frac{a/b+b/a-2\cos\theta}{\sin\theta}.
\]
The function $f(x) = x+ x^{-1}$ is convex as $f''(x) = 2x^{-3} > 0 $ for $x >0$.
Therefore, for $x = a/b \in [\cos \theta, \sec \theta]$,  $f(x)$ is maximized at the endpoints.
This gives $f(a/b) = a/b + b/a \le \sec \theta + \cos \theta$, proving the result
\[
 \frac{s^2}{2A}
 \le\frac{\sec\theta -\cos\theta}{\sin\theta}
 =\tan\theta.
\]
\end{proof}

\begin{lemma}
\label{lem:approx_unfolding}
Let $\gamma$ be a locally straight path whose interior contains no input vertices.
Suppose $\varphi$ is the edge sequence crossed by $\gamma$ and $P_{\varphi}$ is the corresponding unfolding.
Place $\gamma$ on the $x$-axis, directed from left to right.
Then:
\begin{enumerate}
    \item The triangle interiors are pairwise disjoint and $P_{\varphi}$ is a simple polygon.
    \item If $\gamma$ starts at an input vertex $u$, the entire unfolding lies in the half-plane $x \ge x(u)$.
    Similarly, if $\gamma$ ends at an input vertex $v$, the entire unfolding lies in the half-plane $x \le x(v)$.
\end{enumerate}
\end{lemma}

\begin{proof}
If $\gamma$ lies along an input edge, use one incident triangle. The half-plane bounds follow from non-obtuseness.
Otherwise, extend the segment backwards and forwards to the boundaries of its first and last triangles. Write $T_1,\ldots,T_m$ for the traversed triangles and $E_0,\ldots,E_m$ for the sides met by the extended segment, in order. An endpoint of the extension that is a vertex counts as a degenerate side.

Consider a triangle $APQ$ entered at $X=A+t(P-A)$ and left at $Y=A+s(Q-A)$. Then
\(
 (Y-X)\cdot(Q-P)=s(Q-A)\cdot(Q-P)+t(A-P)\cdot(Q-P)>0.
\)
Both terms are nonnegative by non-obtuseness at $P$ and $Q$, and they cannot both vanish. Thus $x(P)<x(Q)$.
At a vertex where the extended segment starts, both incident sides go to the right by non-obtuseness. They go to the left at a vertex where the segment ends.

Extend each $E_i$ vertically beyond its endpoints, using a vertical line for a degenerate side. These curves are ordered from left to right. To see this, consider the two sides crossed in $APQ$. Where both sides are present, they have the same order as their crossings on the axis, since they meet only at $A$. Past $A$, their vertical extensions coincide. Between the heights of $P$ and $Q$, one side continues vertically and the other is straight. Their order at the two heights follows from the order of the original sides and from $x(P)<x(Q)$. Beyond both heights the order is unchanged. At a degenerate side, the vertex bound gives strict order with the adjacent curve.

Each triangle lies between its two extended sides and meets each curve only on the original side. Indeed, if one side ends at a height where the other continues, the exposed side $PQ$ stays on the triangle's side of the vertical continuation because $x(P)<x(Q)$. Thus the triangle interiors are pairwise disjoint. Consecutive triangles meet only along their common side.
If two nonconsecutive triangles meet, the contact lies on every intervening curve and on the original side of the first triangle. Two consecutive curves agree only at their common vertex and along their common vertical continuation. Hence the contact must be that vertex, shared by all the intervening triangles. The unfolding is therefore a simple polygon.

If $\gamma$ starts at an input vertex $U$, the first curve is the line $x=x(U)$, so the entire unfolding lies in $x\ge x(U)$. Reversing the path gives the half-plane bound at $V$.
\end{proof}

\subsection{Tools for the construction}
We will use three tools in the construction: a triangulation of a polygon with few crossings along any segment, a Steiner spanner contained in a triangle, and a discretization rule that places points more densely near input vertices.
\label{subsec:approx_tools}
\begin{theorem}[{\cite[Theorem~6.1]{logTriangulationJournal}}]
\label{thm:log_triangle}
Given a simple polygon $P$ with $m$ vertices, a Steiner triangulation with $O(m)$ triangles can be constructed in $O(m)$ time such that any ray starting in $P$ crosses at most $O(\log(m))$ triangles before reaching $\partial P$.
All Steiner points are in the interior of $P$.
\end{theorem}

To bound the rounding error near input vertices, we need points spaced more closely near their projections onto an edge.
\begin{lemma}\label{lem:approx_graded_gates}
Let $I$ be a segment of length at most $L_{\max}$, and let $V$ be a nonempty set of at most three points in the plane.  
For every $\gamma\in(0,1]$, we can construct a set of points $X\subseteq I$, which we call \emph{gates}, including both endpoints of $I$, such that every $r\in I$ satisfies
\begin{equation}\label{eq:approx_graded_gates}
 \rho(r):=\dist(r,X)\le \gamma\left(\dist(r,V)+\frac{L_{\max}}{n}\right).
\end{equation}
The number of gates and the construction time are $O(\gamma^{-1}\log n)$.
\end{lemma}
\begin{proof}
If $I$ is a point, take $X=I$.
Fix $v\in V$ and let $p$ be the closest point on $I$ to $v$.
We place gates densely near $p$ and double their spacing at successive distance scales.
On each side of $p$, partition $I$ into the interval within distance $L_{\max}/n$ and the intervals at distances $[2^jL_{\max}/n,2^{j+1}L_{\max}/n]$, for $j\ge0$.
Subdivide each positive-length interval into $\lceil1/\gamma\rceil$ equal pieces and include all subdivision endpoints.
Repeat for each $v\in V$, and let $X$ be the union of the resulting gate sets.

On either side of $p$ there are $O(\log n)$ intervals, each contributing $O(\gamma^{-1})$ gates.
We can generate and merge the at most three sorted lists in time linear in the number of gates.

It remains to bound the distance to the nearest gate.
Fix $r\in I$ and choose a nearest point $v\in V$.
Let $p$ again be the closest point to $v$ on $I$.
If $|r-p|\le L_{\max}/n$, the gates placed for $v$ give $\rho(r)\le\gamma L_{\max}/n$.
Otherwise, $r$ lies in an interval at some scale $2^jL_{\max}/n$, so $\rho(r)\le\gamma2^jL_{\max}/n\le\gamma|r-p|$.
Since $p$ is $v$'s closest point on $I$,  we have $|r-p|\le|r-v|$. 
In both cases,
\(
 \rho(r)\le\gamma\bigl(L_{\max}/n+|r-v|\bigr)
          =\gamma\bigl(L_{\max}/n+\dist(r,V)\bigr),
\)
which proves the claim.
\end{proof}
\begin{theorem}[{\cite[Theorem~3]{spanner2026}}]\label{thm:spanners}
For every $\varepsilon > 0$ and every set of $n$ points in the Euclidean plane, there is a noncrossing Steiner $(1+\varepsilon)$-spanner with $O\!\left(n/\varepsilon^{3/2}\right)$ Steiner vertices.
Furthermore, there is such a spanner that is cone-restricted and can be computed in $O((n\log n)/\eps^{3/2})$ time.
\end{theorem}

\subsection{Construction of \texorpdfstring{$G_\delta$}{G-delta}}
\label{subsec:approx_construction}
\label{subsubsec:construction}

Fix $\delta\in(0,1]$.
We construct $Q_\delta$ and $G_\delta$ in seven steps. 

\paragraph*{Step 1: Cut the surface into fat faces and thin chains.}
We construct a multigraph $H$ with one vertex for each input edge in $E(S)$.
For every thin face, we add a link between the vertices corresponding to its two long sides and label it with that face.
Each input edge is incident to at most two thin faces along long sides, so $H$ has maximum degree two.
Thus its components are paths, cycles (possibly formed by two parallel links), and isolated vertices.

For each input edge $e$ formed by gluing two sides, undo that gluing if the corresponding vertex of $H$ has degree at most one. 
Call these edges \emph{ordinary cuts}.
Unpaired sides lie on $\partial S$. 
For each cycle of $H$, choose one vertex and undo the gluing across its corresponding input edge, called a \emph{cycle cut}.

Each remaining gluing joins two thin faces along a side that is long in both.
The cycle cuts open the cycles into chains, so the pieces are individual fat faces and linear chains of thin faces. 
Each cut exposes two separate boundary sides. 
For a cycle cut, one side lies at each end of the same chain.
We glue the two sides of each cut back together in Step~7.

\begin{figure}[!tb]
  \centering
  \begin{tikzpicture}
    \node[anchor=south,inner sep=0] (overlap) at (0,0)
      {\includegraphics{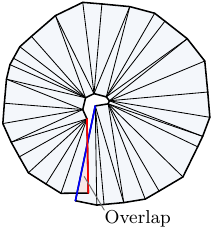}};
    \node[anchor=south,inner sep=0] (square) at (5,0)
      {\includegraphics{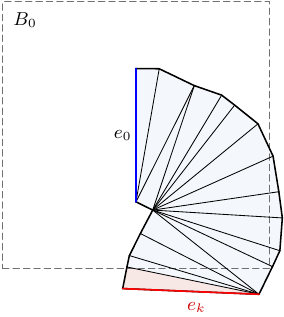}};
    \node[anchor=north,font=\small\bfseries,inner sep=0]
      at ([yshift=-4pt]overlap.south) {(a)};
    \node[anchor=north,font=\small\bfseries,inner sep=0]
      at ([yshift=-4pt]square.south) {(b)};
  \end{tikzpicture}
  \caption{The red region in (a) marks an overlap in the unfolding of a thin
  chain. In (b), the square $B_0$ is centered at the midpoint of the first
  long edge $e_0$, and $e_k$ is the first long edge disjoint from $B_0$.}
  \label{fig:patch-unfoldings}
\end{figure}

The unfolding of a thin chain can overlap itself, as shown in \autoref{fig:patch-unfoldings}(a). 
We therefore split the chains further.

\begin{figure}[!b]
  \centering
  \includegraphics{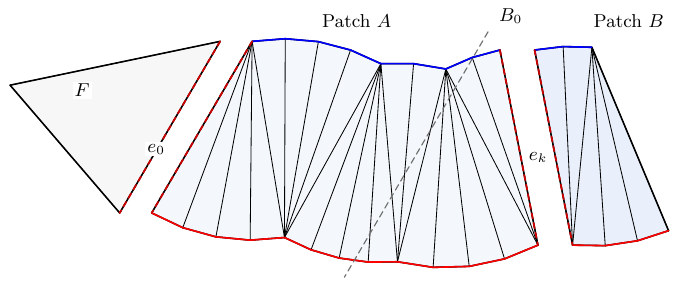}
  \caption{The ordinary cut $e_0$ separates the fat face $F$ from the thin
  chain. The artificial cut $e_k$ splits the chain into patches $A$ and $B$.
  The dashed segment is the side of the square $B_0$ crossed by the chain.}
  \label{fig:construction-cuts}
\end{figure}

\paragraph*{Step 2: Partition thin chains into simple patches.}
Process each thin chain in order. 
Start a patch at a long edge $e_0$ of length $L_0$, and unfold the subsequent faces into a plane with $e_0$ vertical.  
Let $B_0$ be the axis-parallel square of side length $2L_0$ centered at its midpoint (see \autoref{fig:patch-unfoldings}(b)). 
We add triangles in order as long as the unfolding remains a simple polygon. If adding the next triangle makes it non-simple, we take the current prefix as a \emph{maximal-simple patch}.
After adding each triangle, we check whether the last long edge meets $B_0$.
If it is disjoint from $B_0$, we call the prefix through the triangle just added a \emph{square-exit patch}, as in \autoref{fig:patch-unfoldings}(b).
If we reach the end of the chain and the last long edge still meets $B_0$, we call the result a \emph{terminal patch}.
If the chain continues, we start the next patch at the last long edge of the current patch.
The cuts dividing consecutive patches, together with the cycle cuts, are the \emph{artificial cuts}. 
Ordinary and artificial cuts lie on input edges and are collectively called \emph{input cuts}.
An illustration of the cuts is in \autoref{fig:construction-cuts}.

The boundary sides of the thin patches and fat faces are copies of input cuts or edges on $\partial S$. 
We call them \emph{patch-boundary edges}.

\begin{figure}[!tb]
  \centering
  \begin{tikzpicture}[x=1bp,y=1bp]
    \node[anchor=south west,inner sep=0] at (0,0)
      {\includegraphics{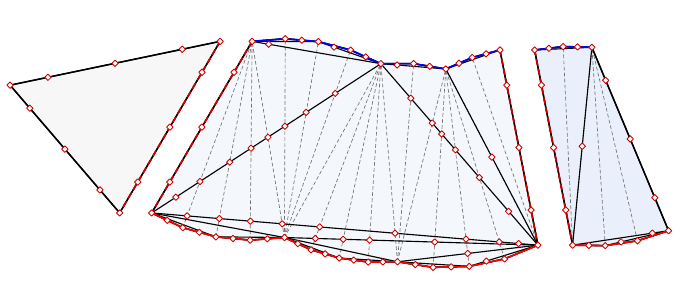}};
    \node[font=\small,fill=white,inner sep=.8pt] at (171,59) {$C$};
  \end{tikzpicture}
  \caption{Solid black diagonals subdivide the unfolded patches into triangular
  cells, including cell $C$ in patch $A$. The gray dashed diagonals are input
  edges. Red diamonds mark gates on patch boundaries and internal cell edges.}
  \label{fig:construction-cells-gates}
\end{figure}

\paragraph*{Step 3: Partition patches into convex cells.}
We apply \autoref{thm:log_triangle} to the unfolding of each thin patch and treat each fat face as one cell.
Let $\mathcal C$ be the family of the resulting closed positive-area triangular cells, which may be obtuse. 
An interval shared by two cells in the same patch is an \emph{internal cell edge}.
The solid diagonals in \autoref{fig:construction-cells-gates} show the cell subdivision of the patches from \autoref{fig:construction-cuts}.

\paragraph*{Step 4: Place gates.}
Gates are the points used to round path crossings of patch-boundary and internal cell edges.

On each patch-boundary edge $e=pq$ of length $R$, take the union of uniformly spaced gates with spacing at most $\delta R$ and the graded gates from \autoref{lem:approx_graded_gates} with $V=\{p,q\}$ and $\gamma=\delta$.
Include both endpoints.  
The uniformly spaced gates bound the rounding displacement by $\delta R$.
The graded gates give a finer bound near $p$ and $q$.

An internal cell edge may cross several original triangles.
We overlay the cell boundaries with the input edges. Intersections at a point and endpoints of collinear overlaps divide each internal cell edge into pieces.
Each resulting piece $I$ is contained in an original triangle $F$.
Apply \autoref{lem:approx_graded_gates} to $I$ with $V=V(F)$, the three vertices of $F$, and parameter $\gamma=\delta/\log n$.
This smaller parameter accounts for the $O(\log n)$ proper cell-edge crossings per patch visit.
If $I$ lies along an original edge, take the union of the gates obtained from both incident triangles in the patch.
Include the endpoints of every cell boundary interval as gates.
The red diamonds in \autoref{fig:construction-cells-gates} show the resulting gates.

\paragraph*{Step 5: Place the terminals.}
Set $K=\lceil1/\delta\rceil$.  
In each original triangle, divide every side into $K$ equal segments and draw the corresponding lines parallel to the triangle sides.  
This partitions the triangle into $K^2$ smaller triangles, each similar to the original with scale factor $1/K$.
Let $Q_\delta$ consist of all subdivision vertices.

The set $Q_\delta$ has $O(n\delta^{-2})$ points and includes all input vertices.  
Every point of $S$ shares a small triangle with a point of $Q_\delta$, so its geodesic distance to $Q_\delta$ is at most $L_{\max}/K\le\delta L_{\max}$.
The gates are also vertices of the local spanners. The terminal set for the diameter reduction is $Q_\delta$.

\paragraph*{Step 6: Build the local spanners.}
For each cell $C$, take the terminals, gates, and patch-boundary vertices in $C$.
Include each prescribed point on a shared boundary in both cells, matching positions across input cuts by the gluing maps.
Let $T_C$ be the resulting set of points for $C$.

By \autoref{thm:spanners}, we build a noncrossing Steiner $(1+\delta)$-spanner on $T_C$.
We take the connected component containing these points and project it onto $C$ by nearest-point projection. This leaves the portions inside $C$ fixed and sends the portions outside $C$ to $\partial C$.
On each side of $C$, we sort the corners, projected vertices, and segment endpoints that lie on that side. 
We join consecutive distinct points by a single edge, so overlapping projected segments use the same boundary edges.
The interior portions are unchanged, so the resulting graph $G_C$ is planar. 
Each edge has weight equal to its Euclidean length. Since $C$ is convex, nearest-point projection sends each spanner path between points of $T_C$ to a walk in $G_C$ of at most its original length. Thus $G_C$ has stretch at most $1+\delta$ on $T_C$.

\paragraph*{Step 7: Glue the local spanners.}
The local spanners and their projections may add Steiner vertices at different positions on the two sides of a shared boundary.
Subdivide both sides of each shared boundary at every vertex on either side, matching positions as in Step~6. Give each subedge its Euclidean length.
To obtain $G_\delta$, identify matching boundary subedges and all boundary vertices that represent the same point of $S$.

\subsection{Properties and complexity of the construction}
\label{subsec:approx_construction_analysis}
\label{subsec:approx_patches}
\begin{lemma}\label{lem:approx_patch_scale}
For every thin patch starting at an edge of length $L_0$, all its long edges have length $(1+O(\alpha))L_0$, and its diameter is $O(L_0)$.
Any path across a square-exit patch from its first to its last long edge has length at least $L_0/2$.  
A vertex-free locally straight path cannot traverse a maximal-simple patch between the interiors of these two edges.
All patches can be computed in $O(n\log^2 n)$ time.
\end{lemma}
\begin{proof}
Write $L_0,L_1,\ldots,L_j$ for the consecutive long-edge lengths of a simple prefix.  
Since the triangle interiors do not overlap, \autoref{lem:approx_side_variation} gives
\begin{equation}\label{eq:approx_area_charge}
 \sum_{i=1}^j|L_i^2-L_{i-1}^2|
       \le2\tan\alpha\,\Area(P_j),
\end{equation}
where $P_j$ is the planar unfolding of the first $j$ triangles.
Suppose $j$ is the first index with $L_j\notin[L_0/2,2L_0]$.
Every earlier long edge meets $B_0$, and each triangle up to index $j$ has diameter at most $2\sec\alpha L_0$.  
Hence $P_j$ lies in a disk of radius $(\sqrt{2}+2\sec\alpha)L_0$ about the center of $B_0$, so its area is less than $40L_0^2$.
By \eqref{eq:approx_area_charge}, we would then have $|L_j^2-L_0^2|\le80\tan\alpha L_0^2<3L_0^2/4$, contradicting the choice of $j$.
Hence every long edge has length in $[L_0/2,2L_0]$, and the same disk contains the whole patch.  
Another application of \eqref{eq:approx_area_charge} gives $|L_i^2-L_0^2|=O(\alpha L_0^2)$, proving the bounds on long-edge lengths and diameter.

The first edge lies in the disk of radius $L_0/2$ about the square center, whereas the last edge of a square-exit patch lies outside the square.
Their distance is at least $L_0/2$. 

A straight traversal of a maximal-simple patch would extend into the excluded triangle.  
By \autoref{lem:approx_unfolding}, the extended unfolding would be simple, contradicting the stopping rule.

A prefix is valid if it is simple and all but its last long edge meet $B_0$.
For a prefix of $\ell$ triangles, test validity in $O(\ell\log(2+\ell))$ time using the boundary sweep of Shamos and Hoey~\cite{Shamos}, allowing only shared endpoints of consecutive sides. 

Every prefix of a valid prefix is valid, so we can find the longest valid prefix by doubling and binary search.
A patch of $t$ triangles requires $O(\log(2+t))$ tests on prefixes of length $O(t)$, for a total of $O(t\log^2(2+t))$ time. 
If the patch sizes are $t_1,\ldots,t_r$, then $\sum_i t_i\le n$ and
\[
 \sum_i t_i\log^2(2+t_i)
 \le \log^2(2+n)\sum_i t_i
 = O(n\log^2 n).
\]
Every boundary edge is a side of an input triangle in its patch. 
Thus there are at most $3n$ boundary edges over all patches, and each simple polygonal boundary has as many vertices as edges.
\end{proof}

\begin{lemma}\label{lem:approx_gate_accuracy}
On a patch-boundary edge $e=pq$ of length $R$, the gates of Step~4 give every
$r\in e$ a rounding displacement satisfying
\begin{equation}\label{eq:approx_cut_gates}
 \rho(r)\le\delta R,\qquad
 \rho(r)\le C\delta\bigl(\min\{|rp|,|rq|\}+\frac{L_{\max}}{n}\bigr).
\end{equation}
For a point $r$ on an internal cell edge in an original triangle $F$,
\begin{equation}\label{eq:approx_internal_gates}
 \rho(r)\le C\frac{\delta}{\log n}
                       \bigl(d_F(r)+\frac{L_{\max}}{n}\bigr),
 \qquad d_F(r)=\min_{v\in V(F)}|rv|.
\end{equation}
\end{lemma}

\begin{proof}
The uniformly spaced gates give $\rho(r)\le\delta R$.
\autoref{lem:approx_graded_gates} gives the remaining bounds with $V=\{p,q\}$ and $\gamma=\delta$ on patch-boundary edges. 
On internal intervals, use $V=V(F)$ and $\gamma=\delta/\log n$ as in Step~4.
The interval endpoints are gates, and adding gates from the other side of an edge can only reduce the displacement.
\end{proof}

\begin{lemma}
\label{lem:approx_construction_size}
The construction produces a graph $G_\delta$ embedded on $S$ with size and construction time $\apo(n\delta^{-7/2})$, where edge weights are lengths of surface paths.
Every point of $S$ is within geodesic distance $\delta L_{\max}$ of a point in $Q_\delta$.
\end{lemma}

\begin{proof}
By \autoref{lem:approx_patch_scale}, Step~2 takes $O(n\log^2 n)$ time
and the patch boundaries have $O(n)$ vertices in total.
\autoref{thm:log_triangle} gives $O(n)$ cells and $O(n)$ boundary intervals
with their incidences in $O(n\log n)$ time.
The relative interior of each internal input edge lies inside its patch.
By \autoref{thm:log_triangle}, each such edge crosses $O(\log n)$ cell edges, for a total of $O(n\log n)$ proper crossings.
Other contacts contribute $O(n)$ incidences at endpoints after collinear
overlaps are split and merged. A segment sweep groups contacts at the same
point, so the overlay has $O(n\log n)$ complexity and can be computed in
$O(n\log^2 n)$ time.

Step~4 places $O(n\delta^{-1}\log n)$ gates on patch-boundary edges.
The intervals along internal cell edges contribute
\(
 O\!\left((n\log n)\frac{\log^2 n}{\delta}\right)
                         =O(n\delta^{-1}\log^3 n)
\)
in total. 

Step~5 creates $K^2$ small triangles per input face, giving $O(nK^2)=O(n\delta^{-2})$ terminals and input-face incidences.
Every surface point lies in a small triangle of diameter at most $L_{\max}/K\le\delta L_{\max}$. 
A segment to any vertex of that small triangle stays within it, proving the geodesic net property.

To assign the terminals to cells, we locate the distinct terminals in a linear-size conforming refinement of the cell subdivision.
With incidence lists, planar point location takes $\apo(n\delta^{-2})$ time plus the time to report the incidences.
On the two sides of each cut, we merge the sorted lists of gates and remove duplicates.
Each prescribed point contributes at most two cell incidences away from
interval endpoints, and the endpoints contribute $O(n)$ incidences in total.
Thus
\begin{equation*}
 \sum_{C\in\mathcal C}|T_C|
=O(n\delta^{-2}+n\delta^{-1}\log^3 n).
\end{equation*}
Theorem~\ref{thm:spanners} and its construction~\cite[Section~3]{spanner2026}
give bounds of $\apo((|T_C|+1)\delta^{-3/2})$ on the size and construction time per cell.
The time bound includes boundary sorting, since projection is affine on seven convex regions and
therefore yields $O(1)$ segments per edge.
Summing over all cells gives total size and construction time
\begin{equation*}
 \apo\bigl((n\delta^{-2}+n\delta^{-1}\log^3 n)\delta^{-3/2}\bigr)
=\apo(n\delta^{-7/2}).
\end{equation*}

Each local graph is planar and contained in its closed cell. 
Since the cell interiors are disjoint and we glue cells along their common boundaries on $S$, the resulting graph $G_\delta$ embeds on $S$ and has Euler genus at most $g$.
Each graph edge has weight equal to the length of its segment on $S$, so $d_{G_\delta}\ge d_S$.
Each local spanner is connected and contains its cell boundary.
Since $S$ is connected and all shared boundaries are glued, $G_\delta$ is connected.
Boundary subdivision preserves prescribed points and local distances. We can match the boundary vertices and identify the corresponding subedges in near-linear time in the total graph size.
\end{proof}

\subsection{Bounding the total rounding error}
\label{subsec:approx_error}
We bound how far the crossings of a shortest path move when we round them to gates.
For long portions of the path, we use the bound proportional to the patch size that comes from the uniformly spaced gates.
For short portions, we use the finer bound from gates near input vertices.
The following two lemmas give the geometric estimates we need.
\begin{lemma}\label{lem:approx_packing}
Let $\sigma$ be a segment of length $L$, and let $\mathcal T$ contain $M$ triangles with bounded interior overlap multiplicity. 
Suppose that each $T\in\mathcal T$, of longest side $\ell_T$, satisfies
$\Area(T)\ge a\ell_T^2$,
$\ell_T\le bL_{\max}$,
and $\dist(z,\sigma)\le b\ell_T$ for every $z\in T$,
where $a,b>0$ are fixed constants.  
Then
\begin{equation}\label{eq:approx_packing}
 \sum_{T\in\mathcal T}\ell_T
            =O\bigl(L\log(2+M)+L_{\max}\bigr).
\end{equation}
\end{lemma}

\begin{proof}
The case $M=0$ is immediate. Let $c_0$ bound the number of triangle interiors
containing any point.
Set $B=bL_{\max}$ and $t_j=B2^{-j}$ for $j\ge0$.  
Group the triangles by size, with $\mathcal T_j=\{T\in\mathcal T:t_j/2<\ell_T\le t_j\}$.

Every triangle in $\mathcal T_j$ lies within distance $bt_j$ of $\sigma$.
This neighborhood is contained in a rectangle of length $L+2bt_j$ and
width $2bt_j$, so the rectangle has area $2bLt_j+4b^2t_j^2$.
Each triangle in $\mathcal T_j$ has area at least $at_j^2/4$.  
Since every point is covered by at most $c_0$ triangle interiors,
\[
 |\mathcal T_j|\,\frac{at_j^2}{4}
 \le \sum_{T\in\mathcal T_j}\Area(T)
 \le c_0\bigl(2bLt_j+ 4 b^2t_j^2\bigr).
\]
The rectangle giving the area bound is shown in \autoref{fig:approx-packing-scale}.
Consequently, $|\mathcal T_j|=O(L/t_j+1)$, and the sum of longest side lengths at this scale satisfies
\[
 \sum_{T\in\mathcal T_j}\ell_T
 \le t_j|\mathcal T_j|=O(L+t_j).
\]

We use this bound for $0\le j\le J$, where $J=\lceil\log M\rceil$, and bound the contribution of the smaller triangles together.
Since $\sum_{j=0}^J t_j\le2B$, these scales contribute
\[
 \sum_{j=0}^J\sum_{T\in\mathcal T_j}\ell_T
 =O\!\left((J+1)L+\sum_{j=0}^Jt_j\right)
 =O\bigl(L\log(2+M)+B\bigr).
\]

Every remaining triangle has longest side at most $t_{J+1}$.
There are at most $M$ such triangles, so their total contribution is
\[
 \sum_{\substack{T\in\mathcal T\\\ell_T\le t_{J+1}}}\ell_T
 \le Mt_{J+1}
 =MB2^{-(J+1)}
 \le\frac{MB}{2M}
 \le B.
\]
Combining the two bounds and substituting $B=bL_{\max}$ proves
\eqref{eq:approx_packing}.
\begin{figure}[!tb]
  \centering
  \includegraphics{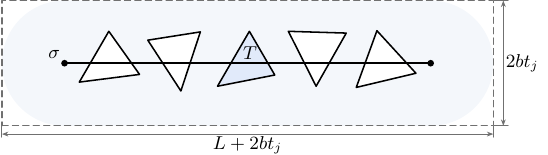}
  \caption{At scale $j$, the triangles lie within distance $bt_j$ of $\sigma$.
  The dashed rectangle contains this neighborhood and bounds its area.}
  \label{fig:approx-packing-scale}
\end{figure}
\end{proof}

\begin{lemma}
\label{lem:approx_run_proximity}
Let $\sigma=st$ traverse a chain of non-obtuse thin triangle occurrences through
long sides, all of length comparable to $R$, and suppose $s$ lies on a short-side
boundary chain of the unfolding. At every long-edge crossing $r$, some
endpoint $q$ of the crossed edge satisfies $|rq|\le C|\sigma|$. If $\sigma$
visits at least two triangle occurrences, then $d_F(z)\le C|\sigma|$ for
every point $z$ on its visit to $F$.
\end{lemma}

\begin{proof}
The two short-side boundary chains start as the first triangle's short side and opposite apex.
Each added triangle extends one chain by its short side, so the two chains
contain every vertex of the unfolding.

Label the vertices on the chain containing $s$ by $0$ and those on the other
chain by $1$. The affine extensions over the triangle occurrences agree on
shared long sides and define a continuous function $u$ on the glued copies.
In each occurrence, $u$ changes by one along the altitude to the short side.
This altitude is at least the length of either long side times $\cos\alpha$,
so $|\nabla u|=O(1/R)$.

At a long-edge crossing $r$ on $e$, integrating along $\sigma$ from
$u(s)=0$ gives $u(r)=O(|\sigma|/R)$. The endpoint $q$ with label $0$
therefore satisfies $|rq|=|e|u(r)=O(|\sigma|)$.

If $\sigma$ visits at least two occurrences, each visit to $F$ has an
entry or exit crossing $r$ on a shared long edge. Its endpoint $q$ of
label $0$ is a vertex of $F$, so any point $z$ in the visit satisfies
\[
 d_F(z)\le |zq|\le |zr|+|rq|=O(|\sigma|).
\]
\end{proof}

\begin{lemma}\label{lem:approx_boundary_rounding}
Let $\pi$ be a shortest path of length $L$ between two points of $Q_\delta$.
Round each proper crossing of an input cut or internal cell edge to the nearest gate on that edge, with displacement $\rho_i$.
Then $\sum_i\rho_i\le C\delta\bigl(L\log n+L_{\max}\bigr)$.
\end{lemma}

\begin{proof}
Split $\pi$ at the input vertices it meets. 
Unfold the full sequence of triangles traversed by each piece, leaving pieces along input edges as segments. 
Place the unfolded pieces end to end so that $\pi$ forms a single straight segment of length $L$. 
The unfolded triangle interiors are disjoint by \autoref{lem:approx_unfolding}.
Crossings at gates have zero displacement.

\paragraph*{The additive terms.}
Fix an incident face for each input edge. Every transverse crossing of that edge starts or ends a visit to the face. Each visit contributes at most two crossings, so there are at most $2\kappa$ crossings per edge.
A shortest path visits each input vertex at most once. The $O(n)$ pieces and $O(\kappa n)$ transverse input-edge crossings therefore give $O((1+\kappa)n)$ patch visits, including pieces on uncut input edges. Each visit crosses $O(\log n)$ internal cell edges by
\autoref{thm:log_triangle}. The additive terms in \eqref{eq:approx_cut_gates}
and \eqref{eq:approx_internal_gates} therefore sum to
\begin{equation}\label{eq:approx_truncation_budget}
 O\!\left(\kappa n\cdot\delta\frac{L_{\max}}{n}\right)
 +O\!\left((1+\kappa)n\log n\cdot\frac{\delta}{\log n}\frac{L_{\max}}{n}\right)
 =O(\delta L_{\max}).
\end{equation}

\paragraph*{Pieces along input edges.}
Along a cut or surface boundary, the path can use the boundary directly.
For a piece $\sigma$ along an uncut interior input edge, Step~4 supplies
gates for both incident triangles. If $\sigma$ has an input vertex as an endpoint, then
$d_F(r)\le|\sigma|$ at each crossing $r$, so \eqref{eq:approx_internal_gates}
and the bound of $O(\log n)$ internal crossings give a remaining cost of $O(\delta|\sigma|)$.
If neither endpoint is an input vertex, $\sigma$ is the whole path and
$d_F(r)\le L_{\max}$ gives cost $O(\delta L_{\max})$. These pieces
contribute $O(\delta L+\delta L_{\max})$.

\paragraph*{Ordinary cuts.}
By construction, every ordinary cut $e$ is incident to a fat face or to a thin face with short side $e$.
For each crossing of $e$, choose one such face. If it is fat, take the face itself.
If it is thin, take an equilateral triangle with base $e$ inside the face. It fits because both base angles exceed $\pi/3$.
The associated triangle has longest side $\ell\in[|e|,L_{\max}]$ and
area $\Theta(\ell^2)$. It lies within distance $\ell$ of the common segment.
Each face occurrence supplies at most two triangles, so their overlap
multiplicity is at most two. Applying \autoref{lem:approx_packing} to the
$O(\kappa n)$ associated triangles bounds the cost of ordinary cuts by
\begin{equation*}
 B_{\rm ord}:
 =\sum_{\text{ordinary crossings of }e}\delta|e|
 =O\bigl(\delta L\log n+\delta L_{\max}\bigr).
\end{equation*}

\paragraph*{Rounding in thin patches.}
Each fat patch is a single cell. A \emph{thin run} is a maximal portion of
an unfolded piece of $\pi$ that stays in thin faces and passes between
them through long sides. The run follows the chain in one direction because
it enters and leaves each intermediate triangle through different sides.

Suppose a run $\sigma$ crosses $k$ artificial cuts. Let $\sigma_0,\ldots,\sigma_k$
be its successive portions within patches, and let $R_i$ be the length of the first long edge of the patch containing $\sigma_i$.
By \autoref{lem:approx_patch_scale}, $d_F(r)=O(R_i)$ at each of the $O(\log n)$ internal crossings of $\sigma_i$.
Thus \eqref{eq:approx_internal_gates} bounds their remaining rounding error by $O(\delta R_i)$.
We assign each crossing of an artificial cut to one of the two adjacent portions. By \eqref{eq:approx_cut_gates}, a crossing assigned to $\sigma_i$ contributes $O(\delta R_i)$.
Let $E_i=O(\delta R_i)$ be the total rounding error assigned to $\sigma_i$.
We first consider all runs except those in cycles consisting of a single terminal patch.

\paragraph*{Three or more artificial cuts.}
Interior visits traverse their patch from end to end, which excludes
maximal-simple patches by \autoref{lem:approx_patch_scale}. In a path
component of $H$, the last long edge of a terminal patch ends the run.
In a cycle with several patches, consecutive visits are to different
patches and at most one patch is terminal. A one-patch cycle in this case
has a square-exit patch. Thus each pair of consecutive interior visits includes a traversal of a square-exit patch.
For each $i$, choose such a traversal $\sigma_{j(i)}$ with $|i-j(i)|\le2$.

The lengths $R_i$ for consecutive visits are comparable and $|\sigma_{j(i)}|\ge R_{j(i)}/2$,
so $E_i=O(\delta|\sigma_{j(i)}|)$. Each index $j$ is chosen at most five
times, giving $\sum_i E_i=O(\delta|\sigma|)$.

\paragraph*{At most two artificial cuts.}
There are at most three visits with scales comparable to $R=R_0\le L_{\max}$,
so the run costs $O(\delta R)$.

\emph{(a) An endpoint crosses an ordinary cut $e$ along a long side of the run.}
Charge $O(\delta R)=O(\delta|e|)$ to one such crossing. Each crossing
gets at most two charges, for a total of $O(B_{\rm ord})$.

\emph{(b) The run contains an endpoint of $\pi$ and (a) does not apply.}
There are at most two such runs, with total cost $O(\delta L_{\max})$.

\emph{(c) The remaining runs.}
Both endpoints are on the short-side chains of the unfolding, either
on short sides or at input vertices. For a run with at least two face
occurrences, \autoref{lem:approx_run_proximity} gives $d_F(r)=O(|\sigma|)$
at internal crossings and shows that each artificial-cut crossing is within $O(|\sigma|)$
of an endpoint of the cut. By \eqref{eq:approx_internal_gates} and
\eqref{eq:approx_cut_gates}, the $O(\log n)$ internal crossings and at
most two artificial cuts together cost $O(\delta|\sigma|)$.
A one-face segment along the short side is covered by the input-edge case.
A segment joining the short side to the apex has length $\Omega(R)$,
so its $O(\delta R)$ cost is also $O(\delta|\sigma|)$.

\paragraph*{Cycles consisting of one terminal patch.}
Each crossing of the cycle cut starts a new visit to the same patch, so a run makes at most $2\kappa+1$ visits, all at the same scale.
Both long sides of every face lie in the cycle, so only endpoint cases (b) and (c) apply. The same estimates give $O((1+\kappa)\delta L_{\max})$ in total for (b) and $O((1+\kappa)\delta|\sigma|)$ per run for (c).
\end{proof}

\begin{proof}[Proof of \autoref{lem:main_discretization}]
\autoref{lem:approx_construction_size} gives all claims except the upper distance bound. 

For distinct $x,y\in Q_\delta$, let $\pi$ be a shortest path of length
$L=d_S(x,y)$. Split it at input vertices, endpoints of cell boundary intervals,
and proper crossings of input cuts and internal cell edges. On a
boundary-following portion, also split at the endpoints of any input
edges it follows. This gives consecutive points $p_0=x,\ldots,p_t=y$, and each
portion lies in a closed cell. Away from input vertices, a straight
segment can begin or end an overlap with a boundary side only at a side
endpoint or a global endpoint. These points and all interval endpoints
are prescribed. The only split points that can move are proper crossings in
the relative interiors of boundary intervals.

As illustrated in \autoref{fig:blowingup}, we move each proper
crossing $p_i$ to a nearest gate $q_i$ on the same edge. At a fixed split
point, set $q_i=p_i$. Let $\rho_i=|p_iq_i|$ be the displacement.
On an input cut, both copies have the
same gates, including the endpoints of the boundary intervals from both sides.
Thus choosing a closest gate keeps the crossing in the same closed
interval on both copies. On an internal cell edge, the endpoints are gates
on both sides, so the same property holds.
Consequently $q_i,q_{i+1}$ are prescribed points of the closed cell
containing $\pi[p_i,p_{i+1}]$, and
\begin{equation}\label{eq:approx_local_detour}
 |q_iq_{i+1}|
       \le \rho_i+|\pi[p_i,p_{i+1}]|+\rho_{i+1}.
\end{equation}
Connect $q_i,q_{i+1}$ in that cell's spanner. Boundary-following portions
can also use the graph along the cell boundary. Concatenating the paths gives
\[
 d_{G_\delta}(x,y)
 \le(1+\delta)\left(L+2\sum_i\rho_i\right)
 \le L+c^\star\delta\log n(L+L_{\max}),
\]
by \autoref{lem:approx_boundary_rounding}, proving
\eqref{eq:approx_terminal_distances}.
\end{proof}

\bibliographystyle{plainurl}
\bibliography{ref_exact}

\appendix

\section*{AI Statement}

Almost all constructions and proofs were conceived by the authors, except for the extensions of happiness reduction on nonorientable surfaces (\autoref{appendix_happinesspreprocessing}) and some corrections of errors, most notably the argument in \autoref{lem:approx_terminal_reduction}. Moreover, we have used AI to create our figures and have also used it during editing. Almost all of the text is written directly by the authors, with the exception of some proofs in \autoref{appendix_happinesspreprocessing} and \autoref{subsec:intrinsic_delaunay} that were originally AI-written and were edited only lightly by the authors. The models used range from ChatGPT 5.6 through 6.2.

\section{Converting square-root expressions for semi-algebraic optimization}\label{appendix_algebraictools}
In this appendix, we prove \autoref{theorem_bruteforcemain}, which we restate for convenience.
\bruteforcemain*

For reference, we state Algorithm 14.9 of \cite{AlgInRealAlgGeo} in a convenient format, since it will be the starting point of our proof of \autoref{theorem_bruteforcemain}.

\begin{theorem}\label{theorem_GlobalOptimization}
    Let $S\subset \RR^m$ be a semialgebraic set defined by a quantifier-free formula $\Phi(X)$ that uses polynomials from a set $\mathcal P\subset \RR[x_1,\dots,x_m]$. Let $F\in \RR[x_1,\dots,x_m]$ be any polynomial. Suppose that the degrees of $F$ and the polynomials in $\mathcal P$ are bounded by an absolute constant.

    There is an $O(\vert \mathcal P\vert)^{2m+1}$-time algorithm that computes the infimum of $F$ over $S$ and returns a point $x\in S$ attaining the infimum if such a point exists. If $S$ is empty, the algorithm states so and does not return the infimum.
\end{theorem}

The idea of the proof of \autoref{theorem_bruteforcemain} is the following. Suppose that an atom of $\Phi$ involves a square root containing a polynomial expression $A = A(x)$ in its interior. Then, we can create an auxiliary variable $z$, replace $\sqrt{A}$ by $z$ in the atom, add the constraints $(z^2=A)\land(z\ge 0)$, and existentially quantify $z$ over the resulting conjunction. However, this process can generate too many auxiliary variables. To solve this, we use quantifier elimination.

\begin{proof}[Proof of \autoref{theorem_bruteforcemain}]
    Suppose $A(x)$ is an atom of $\Phi$. We define the formula $\tilde A(X)$ as follows. For successive indices $i$ starting at $i=1$, we pick a square root in $A$ that contains a polynomial $P(x)$. Then, we exchange $\sqrt{P(x)}$ for a new variable $z_i$ in $A(x)$, and add 
    \[
    \land (z_i \ge 0) \land (z_i^2 = P(x))
    \]
    to the right of $A(x)$. Finally, we add $\exists z_1,z_2,\dots$ to the left of $A(x)$. This process takes as many iterations as square roots $A(x)$ contains and leaves us with the formula $\tilde A(x)$. By construction, $A(x)$ and $\tilde A(x)$ agree on every $x$ for which $A(x)$ is well-defined.
    Note that the formula $\tilde A$ has at most $m+s$ variables and  $2s+1$ atoms. Furthermore, the degree of $\tilde A(x)$ is at most $\max\{D,2\}$. By the quantifier-elimination algorithm \cite[Theorem 14.16]{AlgInRealAlgGeo}, we can compute in constant time a quantifier-free formula $\ol A$ that is equivalent to $\tilde A$ whose number of atoms and their degrees are bounded by constants, since $D$, $m$ and $s$ are constant.

    By replacing every atom $A$ of $\Phi$ by $\ol A$, we obtain a quantifier-free formula $\ol \Phi$, which is equivalent to $\Phi$ and has $O(t)$ atoms of bounded degree. Since $\Phi$ is well-defined and $A$ is equivalent to $\ol A$ on its domain of definition, it follows that $\Phi$ and $\ol \Phi$ are equivalent. Transforming $\Phi$ into $\ol\Phi$ takes time $O(t)$, since transforming $A$ to $\ol A$ takes constant time.

    We can now apply \autoref{theorem_GlobalOptimization} to $F$ and $\ol\Phi$. This computes the infimum over $S$ and returns a point attaining it if such a point exists. If $S$ is empty, it reports that fact, as required. The total running time is $O(t)+O(t^{2m+1})=O(t^{2m+1})$.
\end{proof}

\section{Preprocessing for the approximation algorithm}\label{subsec:intrinsic_delaunay}

A triangulation of a portalgon is \emph{intrinsic Delaunay} if the two angles opposite
each interior edge sum to at most $\pi$~\cite{PortalgonShortestPaths}.

\begin{observation}\label{obs:delaunay-edge-length}
Every portalgon surface $S$ admits a bounded-happiness triangulation whose longest edge
has length at most $\diam(S)$.
\end{observation}
\begin{proof}
If $S$ is closed, take an intrinsic Delaunay triangulation of $S$. If $S$ has boundary,
glue two copies of $S$ along their boundary and take an intrinsic Delaunay triangulation
of the resulting closed surface. Here a closed surface is a compact surface without boundary. In the second case, choose the sites symmetrically and
include a site on the seam, the common boundary of the two copies. In both cases, the sites
include all cone points.

The Euclidean triangle of each face lies in an empty circumdisk whose radius is the
geodesic distance from its center to the nearest site~\cite[Appendix~I]{DuboisIntrinsicDelaunayFull}.
This radius is at most $\diam(S)$. In the boundary case, every point of the doubled
surface can reach the site on the seam within distance $\diam(S)$ in its own copy.
Thus each triangle has Euclidean diameter at most $2\diam(S)$.

In the boundary case, uniqueness of the subdivision into cyclic polygons underlying the
intrinsic Delaunay triangulation~\cite[Appendix~I]{DuboisIntrinsicDelaunayFull} makes this
subdivision invariant under exchange of the two copies. In the interior of any cyclic
polygon that meets the seam, this exchange acts as a Euclidean reflection, so the seam
cuts the polygon along a straight segment. Cut the triangles along the seam and
triangulate the pieces in one copy of $S$. Each resulting triangle lies within an
original triangle, so its edges have length at most $2\diam(S)$. Joining the three
edge midpoints in each triangle now makes every edge at most $\diam(S)$.

The intrinsic Delaunay triangulation has bounded happiness~\cite{PortalgonShortestPaths}.
In the boundary case, folding the doubled surface onto $S$ shows that a shortest path in
$S$ is also shortest in the doubled surface. Each visit to an original triangle is a
straight segment, which visits each subtriangle at most once during that visit.
\end{proof}

\begin{lemma}[Acute refinement]\label{lem:acute-refinement}
Let $S$ have a conforming triangulation with $n_0$ triangles and a piecewise-linear
isometric immersion into Euclidean space that is isometric on each input triangle.
Let $r$ be the ratio of the longest input edge to the smallest altitude of an input
triangle~\cite{DuboisIntrinsicDelaunay}. We can compute a conforming refinement into
$O(n_0r^2)$ acute triangles in $O(n_0r^2\log^2(2+n_0r^2))$ time in a real RAM with
constant-time algebraic predicates and constructions of bounded degree.
\end{lemma}
\begin{proof}
We use Maehara's construction~\cite[Sections~2--4]{MaeharaAcutePolyhedral} on the abstract
triangulation of $S$. It works within the Euclidean input triangles and uses the same
subdivision on both sides of each shared edge.

Let $a$ be the smallest input altitude, $L$ the longest input edge, $s$ the minimum
geodesic distance from an input vertex to a nonincident edge, and $\theta$ the smallest
input angle. A path from a vertex to a nonincident edge must reach a side opposite
that vertex in an incident triangle, so $s\ge a$. In a triangle with angle $\theta$,
the altitude to one adjacent side is the length of the other adjacent side times
$\sin\theta$. Hence $\theta\ge \sin\theta\ge a/L=1/r$.
We can therefore use $a$ and $1/r$ in place of $s$ and $\theta$ when setting
Maehara's disk radii. A scan of the input gives both parameters.

With these radii, Maehara's disk count is $O(n_0r^2)$. Generate the disks along each
edge and each corner arc in order. Each placement uses a fixed radius or a
constant-size circle tangency computation. The remaining regions bounded by circular
arcs have total complexity $O(n_0r^2)$. For a region with $k$ arcs, use the recursive
disk packing of Bern, Mitchell, and Ruppert~\cite[Section~3]{BernMitchellRuppertNonobtuse}.
Rebuilding the generalized Voronoi diagrams after each balanced splitting stage takes
$O(k\log^2(2+k))$ time over all stages. The resulting regions have three or four arcs
and can each be triangulated in constant time, using Maehara's rules for the
prescribed boundary contacts. Summing over the input faces gives
$O(n_0r^2\log^2(2+n_0r^2))$ time and $O(n_0r^2)$ triangles.

Maehara's final subdivision and local replacements make all the triangles
acute~\cite[Proposition~1]{MaeharaAcutePolyhedral}. In a local replacement, the new
coordinates are affine functions of the radius of a small circle around the interior
vertex being treated. For each affected triangle, its orientation and acute-angle
conditions are signs of polynomials of degree at most two in that radius. These
conditions hold for all sufficiently small positive radii by Maehara's construction.
Choose a positive radius smaller than every positive root of the nonzero polynomials
in the affected triangles. The roots and the choice of radius take constant work per
incident triangle. Maehara's replacements act on disjoint sets of triangles and
preserve the subdivisions of the input edges. This last step takes $O(n_0r^2)$ time
and increases the number of triangles by a constant factor.
\end{proof}

\begin{proof}[Proof of Corollary~\ref{corollary:immersed-surface}]
Let $f$ be the immersion. For points $x$ and $y$ in the same input triangle,
the segment $xy$ has length $|f(x)f(y)|$. Since $f$ preserves path lengths and
every Euclidean path from $f(x)$ to $f(y)$ has at least this length, $xy$ is a
shortest path. Any shortest path from $x$ to $y$ maps to the same Euclidean
segment, with the same parametrization by arclength. Local injectivity makes
the lift from $x$ unique. Indeed, two lifts with the same starting point
coincide on a set of parameter values that is closed by continuity and open
by local injectivity. Thus $xy$ is the unique shortest path.

A shortest path that visits a triangle twice would have a subpath between
points of the triangle that leaves it, contradicting uniqueness. Therefore
the triangulation has happiness one. Also, each edge is a shortest path
between its endpoints, so its length is at most $\diam(S)$.

If all input triangles are non-obtuse, Theorem~\ref{thm:approx_main_theorem}
applies with $n=n_0$. Otherwise, Lemma~\ref{lem:acute-refinement} constructs an
acute refinement with $n=O(n_0r^2)$ triangles in $\widetilde O(n_0r^2)$ time.
The same immersion is isometric on each refined triangle, so the happiness
and edge-length arguments apply to the refinement. Applying
Theorem~\ref{thm:approx_main_theorem} with this triangle count gives the second
set of bounds. Each bound absorbs the preprocessing time for
$0<\varepsilon\le 1$. For $\varepsilon>1$, use the algorithm with
$\varepsilon=1$.
\end{proof}

\section{Happiness reduction on non-orientable surfaces}
\label{appendix_happinesspreprocessing}
%\rli{This is mostly LLM output that I edited to be easier to follow. It's still quite hard to follow if you're not familiar with Dubois's algorithm, but i don't think there's much room for improvement on that end...}

We prove \autoref{theorem_happinesspreprocessing} by adapting the algorithm of Dubois~\cite{DuboisIntrinsicDelaunay}. We restate the result for convenience.

\happinesspreprocessing*

We use the full version of Dubois's paper \cite{DuboisIntrinsicDelaunayFull} when referring to its intermediate results and routines. In that version, the orientable preprocessing result is Proposition~1.4, and its flat-surface counterpart is Proposition~1.3. Both allow surfaces with boundary. 

\subsection{Definitions used in the preprocessing}
\label{subsection_preprocessingdefinitions}

We first describe the removal of caps and the regions maintained during retriangulation. These constructions are the same as in Dubois's work. We recall the definitions from~\cite{DuboisIntrinsicDelaunayFull} before explaining the modifications in the following subsections. A surface is \emph{flat} if every interior point has total angle $2\pi$; its boundary may contain singularities. The \emph{systole} of a surface is the infimum of the lengths of its noncontractible closed curves and is infinite if there are no such curves. We write $\operatorname{sys}(S)$ for the systole of $S$.

A \emph{segment} is a simple geodesic path whose relative interior contains no singularities. Its endpoints may coincide. For a segment $e$ in $S$, let $h_S(e)$ be the maximum number of connected components of $e\cap\pi$ over shortest paths $\pi$ in $S$. The \emph{segment-happiness} of a portalgon is the maximum of $h_S(e)$ over its edges. For triangular portalgons, happiness and segment-happiness differ by at most a constant factor~\cite[Section~2.2]{DuboisIntrinsicDelaunayFull}.

An edge with coincident endpoints is a \emph{loop edge}. An interior vertex not incident to any loop edge is \emph{weak}; all other vertices are \emph{strong}. A \emph{tube} is a triangular subportalgon whose surface is a flat annulus with exactly one vertex on each boundary component. A \emph{biface} is a tube consisting of two triangles. It has two boundary loop edges and two interior edges. It is \emph{good} if one interior edge is a shortest path and, after cutting along that edge, the other is a shortest diagonal of the resulting quadrilateral. A good biface is \emph{thin} if each interior edge is longer than each boundary edge, and \emph{thick} otherwise.

We first remove the interior singular vertices of the input $S$, following~\cite[Appendix~G]{DuboisIntrinsicDelaunayFull}. Let $d$ be the minimum altitude of an input triangle. For each interior vertex $v$ whose total angle differs from $2\pi$, mark a point at distance $d/6$ from $v$ along each incident edge end. Within each triangle incident to $v$, join the two marked points at its corner $v$ by a straight segment. The union of the small closed triangles between these segments and $v$ is the \emph{cap} $C_v$. The construction is performed on the triangle corners before gluing, so it also applies when several corners or edge ends are identified. It only uses the cyclic order in the disk star of $v$, and needs no global orientation.

The caps are disjoint. Define
\[
    S_1=S\backslash\bigcup_v\operatorname{int}(C_v),
\]
and triangulate the remaining polygonal pieces of the input faces. This takes $O(n)$ time and gives a connected triangulated portalgon of complexity $O(n)$. Every interior point of $S_1$ has total angle $2\pi$, so $S_1$ is locally flat. Boundary singularities are retained.

In \autoref{subsection_preprocessingtubes}, \autoref{subsection_preprocessingactive}, and \autoref{subsection_preprocessinggeometry}, we analyze the retriangulation of $S_1$; the intermediate lemmas are stated for general flat surfaces so that they also apply to its active regions and cut components. The caps remain unchanged until we put them back in \autoref{subsection_preprocessingcaps}.

During the retriangulation of $S_1$, the algorithm maintains an active subsurface $A\subseteq S_1$, possibly disconnected and represented by a collection of faces of the current portalgon. Initially, $A=S_1$. During the algorithm, $A$ can shrink but never grow as a subset of $S_1$. The faces of $S_1$ outside $A$ are grouped into good bifaces, each consisting of two triangles. These bifaces are attached to $A$ or to one another along their boundary edges. We call them \emph{inactive} because the algorithm has set them aside and will no longer modify them; only $A$ is still being processed. The boundary loop edges between $A$ and the inactive bifaces are called separating loops. The routine \textsc{InsertVertices} bisects interior edges, and \textsc{InsertEdges} triangulates faces by inserting shortest vertex-to-vertex shortcuts. The routine \textsc{DeleteVertices} deletes a maximal independent set of weak vertices of degree at most six and retriangulates their stars. The routine \textsc{SimplifyTubes} replaces selected tubes by good bifaces, making the thin outputs inactive. The routine \textsc{Gardening} does the same for active components that are themselves tubes. The precise routines are given in~\cite[Section~4]{DuboisIntrinsicDelaunayFull}.

For a possibly disconnected compact surface $X$, let $c(X)$ be its number of connected components, $b(X)$ its number of boundary components, and $\operatorname{eg}(X)$ its Euler genus. For a connected orientable surface, the Euler genus is twice the number of handles, and for a connected non-orientable surface it is its number of crosscaps. For disconnected surfaces we sum over components. Thus
\begin{equation}\label{equation_preprocessingeulergenus}
    \chi(X)=2c(X)-\operatorname{eg}(X)-b(X).
\end{equation}
A simple closed curve is \emph{one-sided} if its regular neighborhood is a M\"obius band, and \emph{two-sided} if that neighborhood is an annulus.

The broad idea of the algorithm is as follows. First, we remove the caps from $S$ to obtain $S_1$. We then repeatedly subdivide edges and retriangulate within $S_1$, replace tubes by good bifaces, and delete suitable weak vertices to keep the complexity of $A$ small. Thin bifaces are made inactive and are not modified further. Finally, we put the caps back. We prove that a shortest path visits each cap at most once, so this last step increases the happiness bound by at most an $O(n)$ factor.

We follow this argument of Dubois, with the following changes. In \autoref{subsection_preprocessingtubes}, we modify the tube selection to account for one-sided loops and cyclic arrangements of tubes that may form a Klein bottle. In \autoref{subsection_preprocessingactive}, we use Euler genus to show that the active complexity still stays $O(n)$. The remaining changes concern two geometric estimates: in \autoref{subsection_preprocessinggeometry}, we use the orientation double cover to recover an estimate that originally uses a consistent choice of crossing direction; in \autoref{subsection_preprocessingcaps}, we use it to bound the systole after removing the caps. The other operations and the final running-time analysis are those of Dubois.

\subsection{Modifying the tube routine}
\label{subsection_preprocessingtubes}

The routine \textsc{SimplifyTubes} is the step that replaces tubes in the active region $A$ by good bifaces. We modify how it selects these tubes and the counting argument that bounds the number of loop vertices left afterward. Dubois's counting argument for the orientable case needs a modification because a flat connected component of Euler characteristic zero may be a M\"obius band instead of a tube. Also, gluing a cyclic sequence of tubes may give a Klein bottle. In that case we must retain cuts before replacing the tubes. The following two lemmas give the bounds needed for the modified routine.

\begin{lemma}\label{lemma_preprocessingonesided}
    A compact surface $X$ contains at most $\operatorname{eg}(X)$ pairwise disjoint one-sided simple closed curves in its interior.
\end{lemma}
\begin{proof}
    It suffices to consider a connected $X$. Cutting along a one-sided curve does not disconnect the surface, preserves its Euler characteristic, and adds one boundary component. The other curves remain one-sided, since their regular neighborhoods are disjoint from the cut. Hence, after cutting along $q$ such curves, \autoref{equation_preprocessingeulergenus} gives Euler genus $\operatorname{eg}(X)-q\geq 0$.
\end{proof}

\begin{lemma}\label{lemma_preprocessingtubecount}
    Let $X$ be a connected flat triangulated portalgon, and let $I$ be a set of pairwise disjoint two-sided loop edges in its interior. All but at most
    \[
        6\operatorname{eg}(X)+9b(X)+1
    \]
    edges of $I$ are incident to two distinct components of the cut surface, both of which are tubes.
\end{lemma}
\begin{proof}
    Suppose $I$ is nonempty, and let $Z$ be the set of components obtained by cutting along $I$. For $Y\in Z$, let $d(Y)$ count its boundary components inherited from $\partial X$, and let $\nu(Y)$ be one if $Y$ is non-orientable and zero otherwise. Define
    \[
        \lambda(Y)=2d(Y)-\chi(Y)+\nu(Y).
    \]
    Put $m=|I|$ and $c=|Z|$. Cutting preserves Euler characteristic and gives $b(X)+2m$ boundary components. Also $c\leq m+1$. Therefore
    \[
        \sum_{Y\in Z}\operatorname{eg}(Y)
        =\operatorname{eg}(X)+2(c-m-1)\leq\operatorname{eg}(X),
    \]
    and in particular $\sum_{Y\in Z}\nu(Y)\leq\operatorname{eg}(X)$.

    We claim that $\lambda(Y)\geq 0$, with equality only if $Y$ is a tube. The only connected surface with boundary and positive Euler characteristic is a disk. Such a disk cannot have $d(Y)=0$: its boundary would consist of a single loop edge, contradicting Gauss--Bonnet for a flat disk with only one boundary corner, as in~\cite[Lemma~C.6]{DuboisIntrinsicDelaunayFull}. A disk with inherited boundary has positive $\lambda(Y)$. Otherwise $\chi(Y)\leq 0$, so $\lambda(Y)\geq 0$. Equality forces $d(Y)=\nu(Y)=0$ and $\chi(Y)=0$. Thus $Y$ is an annulus, and both its boundary components come from loop edges and contain exactly one vertex. Hence $Y$ is a tube.

    For every component $Y$ that is not a tube, $\lambda(Y)\geq 1$ and $-\chi(Y)\leq\lambda(Y)$, so
    \[
        b(Y)=2-\operatorname{eg}(Y)-\chi(Y)\leq 3\lambda(Y).
    \]
    Moreover,
    \[
        \sum_{Y\in Z}\lambda(Y)
        =2b(X)-\chi(X)+\sum_{Y\in Z}\nu(Y)
        \leq 2\operatorname{eg}(X)+3b(X).
    \]
    Consequently at most $6\operatorname{eg}(X)+9b(X)$ edges of $I$ are incident to a component that is not a tube.

    Finally, suppose both sides of an edge of $I$ are incident to the same tube. They are its two boundary components, so connectedness implies that this is the only cut edge and that the tube is the whole cut surface. There is at most one such exception.
\end{proof}

We now modify the loop-selection step of \textsc{SimplifyTubes}. Apply the following procedure separately to each connected component $X$ of the surface on which the routine is called.
\begin{enumerate}
    \item At each interior vertex incident to a loop edge, choose a two-sided loop edge if one exists. Let $J'$ be the set of chosen edges. If none exists, leave the vertex as an exception. The edges of $J'$ are pairwise disjoint, since their base vertices are distinct.
    \item Cut along $J'$ to determine the components. Form a multigraph $H$ whose vertices are the tube components and whose edges are the members of $J'$ incident to two distinct tube components. Every vertex of $H$ has degree at most two.
    \item Initially set $J=J'\backslash E(H)$. If $H$ contains a cycle, retain two distinct edges of that cycle in $J$. Such a cycle uses both boundary components of each of its tubes and therefore accounts for the whole connected surface $X$; there is at most one cycle.
    \item If $J'$ consists of a single edge whose two sides are incident to the same tube, leave $X$ unchanged. Otherwise cut along $J$ and replace every tube component by the good biface supplied by~\cite[Proposition~3.2]{DuboisIntrinsicDelaunayFull}.
\end{enumerate}

The replacements in the last step are valid even if the exterior gluings reverse orientation. Indeed, gluing annuli according to a path gives an annulus: orient the first annulus, and choose the orientation on each subsequent one compatibly along the glued boundary. The union has Euler characteristic zero and two boundary components. Retaining two edges of a cycle leaves paths of annuli, so those unions are also annuli. Each is a component of the surface cut along the retained edges. The biface replacement preserves the two labeled boundary circles and their base vertices; composing its boundary isometry with the exterior gluing maps therefore preserves the metric of the whole surface. One-sided loops are never cut by this routine.

All additional tests take linear time in the current complexity. Sidedness can be tested by transporting a local normal direction around a loop, and components, boundary cycles, and Euler characteristic can be computed by graph traversal. Thus these tests do not increase the asymptotic cost of the routine.

The next lemma replaces the bound on strong interior vertices in~\cite[Lemma~C.5]{DuboisIntrinsicDelaunayFull}.
\begin{lemma}\label{lemma_preprocessingstrong}
    After the modified \textup{\textsc{SimplifyTubes}}, a flat surface $X$ has at most
    \[
        7\operatorname{eg}(X)+9b(X)+4c(X)
    \]
    interior vertices incident to loop edges.
\end{lemma}
\begin{proof}
    Choose a one-sided loop at each exceptional vertex from the first step. These loops are pairwise disjoint, so \autoref{lemma_preprocessingonesided} bounds their number by $\operatorname{eg}(X)$. By \autoref{lemma_preprocessingtubecount}, applied to each component, at most $6\operatorname{eg}(X)+9b(X)+c(X)$ selected edges fail to join two distinct tubes. The cyclic case retains at most two more edges per component. Thus the retained set has size at most $6\operatorname{eg}(X)+9b(X)+3c(X)$.

    A selected edge not retained is an internal boundary between tubes in an annular chain, and its base vertex disappears when that chain is replaced by a biface. Thus every remaining interior loop vertex is either a one-sided exception, the base of a retained edge, or the base vertex of a single-edge exception in the last step. There is at most one exception of the last type per component. Adding these bounds proves the lemma.
\end{proof}

\subsection{Bounding the active complexity}
\label{subsection_preprocessingactive}

This subsection concerns the vertex-deletion step that follows edge subdivision and tube simplification. Subdividing the edges of the active region $A$ adds vertices. To prevent their number from growing over successive iterations, the algorithm repeatedly simplifies tubes and applies \textsc{DeleteVertices}, which removes suitable weak vertices and retriangulates their stars. We keep this deletion routine unchanged; what we adapt is Dubois's proof that enough vertices are deleted to offset the preceding subdivision.

More precisely, we show that whenever $A$ has more than a sufficiently large constant times $n$ vertices, each inner iteration removes a fixed fraction of them. This requires bounding the number of strong vertices, which cannot be deleted by this routine. We use the modified tube routine from \autoref{subsection_preprocessingtubes} and Euler genus to obtain that bound, allowing $A$ to be non-orientable and disconnected. We then compare the decrease from the inner iterations with the increase from subdivision to conclude that the active complexity stays $O(n)$.

For a triangulated surface $X$, write $v=|V(X)|$, $e=|E(X)|$, and $f=|F(X)|$. Since $3f\leq 2e$ and every boundary component contains a vertex, Euler's formula gives
\begin{equation}\label{equation_preprocessingedges}
    e\leq 3(v-\chi(X))\leq 6(v+\operatorname{eg}(X)).
\end{equation}
Also, counting boundary edges gives
\[
    \sum_{u\in V(X)}(6-\deg(u))
    =6v-2e\geq 6\chi(X)+2b(X)
    =12c(X)-6\operatorname{eg}(X)-4b(X).
\]
If $v>24(\operatorname{eg}(X)+b(X))$, the right-hand side is greater than $-v/2$. It follows that more than $v/12$ vertices have degree at most six: otherwise the vertices of degree at least seven would contribute at most $-11v/12$, and the remaining vertices at most $6v/12$, a contradiction. Let $v_s$ be the number of strong vertices. Since $b(X)\leq v_s$, if
\begin{equation}\label{equation_preprocessingdeletion}
    v>24(\operatorname{eg}(X)+v_s),
\end{equation}
then more than $v/24$ vertices are weak and have degree at most six. Every maximal independent set among them has more than $v/168$ vertices. Hence \textsc{DeleteVertices} leaves fewer than $167v/168$ vertices.

We also need a bound on the topology of the active region.
\begin{lemma}\label{lemma_preprocessingactivetopology}
    Suppose the connected ambient flat surface $S$ has Euler genus $e_0$ and $b_0$ boundary components. Immediately after \textup{\textsc{Gardening}}, the active region $A$ satisfies
    \[
        \operatorname{eg}(A)\leq e_0,\qquad
        b(A)\leq 6e_0+10b_0+1,\qquad
        c(A)\leq b(A)+1.
    \]
\end{lemma}
\begin{proof}
    If $A$ is empty or all of $S$, the Euler genus bound is immediate. Otherwise let $B$ be the closure of its complement and let $q$ be the number of their common boundary circles. Their component-incidence graph is connected, so $q\geq c(A)+c(B)-1$. Using $b(A)+b(B)=b_0+2q$ and $\chi(S)=\chi(A)+\chi(B)$, we obtain
    \[
        \operatorname{eg}(A)+\operatorname{eg}(B)-e_0
        =2(c(A)+c(B)-q-1)\leq 0.
    \]
    This proves the Euler genus bound.

    Every boundary component of $A$ is either inherited from $\partial S$ or is a separating loop. Apply \autoref{lemma_preprocessingtubecount} to the set of separating loops in $S$. After \textsc{Gardening}, the active component incident to each such loop is not a tube. Thus there are at most $6e_0+9b_0+1$ separating loops, proving the boundary bound. Finally, an active component without boundary must be all of the connected surface $S$. Otherwise each active component has a boundary component, which proves the last inequality.
\end{proof}

\begin{lemma}\label{lemma_preprocessingactivecomplexity}
    During the modified algorithm, the active region has complexity $O(n)$.
\end{lemma}
\begin{proof}
    Let $m$ be the number of input vertices and set $K=m+e_0+b_0+1=O(n)$. After the first \textsc{Gardening} call in an inner iteration, \autoref{lemma_preprocessingactivetopology} applies. The modified \textsc{SimplifyTubes} then gives the bound in \autoref{lemma_preprocessingstrong}, and the second \textsc{Gardening} call only removes active components. As in Dubois's algorithm, each active boundary vertex is either an input vertex or the base vertex of a separating loop. Thus, just before deletion, the number $m_A$ of strong active vertices satisfies
    \begin{align*}
        m_A&\leq m+b(A)+7\operatorname{eg}(A)+9b(A)+4c(A)\\
        &\leq m+91e_0+140b_0+18\leq 140K.
    \end{align*}

    Let $M$ be the active vertex count at the start of an inner iteration. No operation in that iteration inserts a vertex. If \autoref{equation_preprocessingdeletion} holds just before deletion, the count decreases by a factor less than $167/168$. Otherwise it is at most $24(e_0+m_A)\leq 3384K$. Consequently, whenever $M>4000K$, one inner iteration leaves fewer than $167M/168$ vertices.

    At the start of a main iteration, \textsc{InsertVertices} changes a vertex count $M$ to at most $7M+6e_0$, by \autoref{equation_preprocessingedges}. If $M>4000K$, this is less than $8M$. The following $350$ inner iterations either reduce the count below $4000K$ or multiply it by at most
    \[
        8(167/168)^{350}<1.
    \]
    If instead $M\leq4000K$, insertion creates at most $28006K$ vertices and the inner iterations create none. Induction therefore bounds all active vertex counts by $O(K)=O(n)$. The edge bound follows from \autoref{equation_preprocessingedges}, and the face bound follows from Euler's formula.
\end{proof}

\subsection{The geometric estimates}
\label{subsection_preprocessinggeometry}

The preceding subsection bounds the size of the active triangulation, but does not yet bound how often a shortest path can visit its triangles. This subsection concerns the geometric analysis of the repeated edge subdivisions, retriangulations, and tube replacements. Dubois measures an edge's enclosure by short loops crossing it, and relates this quantity to the number of times a shortest path can meet the edge. His analysis shows that edges whose enclosure remains large become shorter over successive iterations; the lower bound on the systole then gives a bound on their enclosure, and hence on happiness.

We keep the geometric operations unchanged. We adapt the estimate relating enclosure to shortest-path intersections, whose proof uses a consistent choice of crossing direction: for a one-sided loop, we instead apply that estimate in the orientation double cover. We then explain why the remaining geometric arguments apply unchanged and combine them with the active-complexity bound to obtain the preprocessing result for a flat surface. We first define the enclosure parameter used in these arguments. For an interior point $x$ of a segment $e$, let $\langle x\rangle_e$ be the smaller of the distances from $x$ to the two ends of $e$, measured along $e$. A loop $\gamma$ based at $x$, geodesic except possibly at $x$, \emph{encloses} $e$ if it crosses $e$ at $x$ and $|\gamma|<\langle x\rangle_e$. Its enclosure factor is $\langle x\rangle_e/|\gamma|$. Let $c_S(e)$ be the supremum of these factors, or one if there is no such loop. Crossing is a local condition and does not require an orientation of $S$.

The estimate in~\cite[Proposition~5.2]{DuboisIntrinsicDelaunayFull} uses crossings in the same direction. For a one-sided loop, there is no consistent global choice of sides, but the following argument gives the same bound.
\begin{lemma}\label{lemma_preprocessingenclosure}
    Let $S$ be a non-orientable flat surface with a triangulation of $n$ triangles and maximum edge length $L$. For any segment $e$ and any $0<s<\operatorname{sys}(S)$,
    \[
        h_S(e)=O\!\left(c_S(e)\left(1+\log c_S(e)+\log n+
        \log\lceil L/s\rceil\right)\right),
        \qquad
        \frac{|e|}{s}=O\!\left(c_S(e)n\lceil L/s\rceil^2\right).
    \]
\end{lemma}
\begin{proof}
    Let $p\colon\widetilde S\to S$ be the orientation double cover. The lifted triangulation has $2n$ triangles and the same maximum edge length. Moreover, $\operatorname{sys}(\widetilde S)\geq\operatorname{sys}(S)$, since a noncontractible loop upstairs projects to a noncontractible loop of the same length.

    Regard $e$ as a parameterized path, and let $\widetilde e_0,\widetilde e_1$ be its two lifts, one from each lift of its initial point. If $e$ is a one-sided loop, these are the two halves of its closed double lift. A shortest path in $S$ lifts to a shortest path in $\widetilde S$, and every intersection with $e$ lifts to an intersection with one of these two segments. Thus
    \[
        h_S(e)\leq h_{\widetilde S}(\widetilde e_0)
                    +h_{\widetilde S}(\widetilde e_1).
    \]
    An enclosing loop for either lift projects to an enclosing loop for $e$ with the same length, distance to the segment endpoints, and local crossing at its basepoint. Hence
    \[
        c_{\widetilde S}(\widetilde e_i)\leq c_S(e),\qquad i=0,1.
    \]
    Apply~\cite[Proposition~5.2]{DuboisIntrinsicDelaunayFull} to each lifted segment. The replacement of $n$ by $2n$ only changes the constants, and both lifts have length $|e|$.
\end{proof}

The remaining geometric arguments require no global orientation. In~\cite[Proposition~5.9]{DuboisIntrinsicDelaunayFull}, Lemma~D.2 is applied inside a Euclidean polygon. Its topological input, Lemma~D.1, chooses left and right in the universal cover, which is orientable even when the original surface is not; it does not require deck transformations to preserve that orientation. Proposition~D.3 adds a quadrilateral argument inside a good biface, and Proposition~5.4 uses Lemmas~D.5--D.6 inside an annulus. These enclosure-transfer arguments therefore apply unchanged.

Lemma~5.11 uses the fact that a contractible simple closed curve bounds a disk, which also holds on non-orientable surfaces~\cite[Theorem~1.7]{Epstein1966Curves}. Its Gauss--Bonnet argument then takes place in that disk. The other geometric bounds, namely Lemmas~5.3 and~5.6--5.10 and Proposition~5.5 of~\cite{DuboisIntrinsicDelaunayFull}, follow from these results and \autoref{lemma_preprocessingenclosure} by the same inequalities.

Finally, the insert and delete operations take place within a polygon or the disk star of a flat interior vertex. We can choose an orientation on each such disk independently, reflecting polygon copies when required by the gluing maps. The tube replacement takes place in an annulus and preserves its labeled boundary, as explained in \autoref{subsection_preprocessingtubes}. Thus all operations preserve the metric surface and allow orientation-reversing gluings.

We can now apply the size and running-time analysis of the flat-surface algorithm.
\begin{lemma}\label{lemma_preprocessingflat}
    Let $S$ be a connected flat triangulated portalgon of complexity $n$ with all edges shorter than $L$, and let $0<s<\operatorname{sys}(S)$. We can compute an isometric triangulated portalgon with complexity
    \[
        O(n\log(2+L/s))
    \]
    and segment-happiness $O(\log n\log^2(2+L/s))$ in time
    \[
        O(n\log^2 n\log^2(2+L/s)).
    \]
\end{lemma}
\begin{proof}
    Run the algorithm of~\cite[Section~4]{DuboisIntrinsicDelaunayFull} with the modified \textsc{SimplifyTubes}. By \autoref{lemma_preprocessingactivecomplexity}, the active complexity is $O(n)$. The preceding arguments give the geometric estimates used in its analysis. Every tube passed to Proposition~3.2 is an annulus, so its replacement has the same cost as in the orientable case. Substituting these bounds into the analysis in~\cite[Section~5.4]{DuboisIntrinsicDelaunayFull} gives the stated complexity, segment-happiness, and running time.
\end{proof}

\subsection{Reinserting the singular vertices}
\label{subsection_preprocessingcaps}

The last step puts the caps back into the retriangulated surface $S_1$. We follow Dubois's argument to show that this increases happiness by at most an $O(n)$ factor. Before applying the flat-surface result, however, we need a lower bound on the systole of $S_1$; this is where we modify~\cite[Appendix~G]{DuboisIntrinsicDelaunayFull}, using the orientation double cover.

\begin{proof}[Proof of \autoref{theorem_happinesspreprocessing}]
    Recall the caps $C_v$, the minimum input altitude $d$, and the locally flat surface $S_1$ constructed in \autoref{subsection_preprocessingdefinitions}.

    Every point of $C_v$ is at distance at most $d/6$ from $v$, and its boundary segments have length at least $d/(6r)$. Also define the protected region $P_v$ using the midpoints of the incident edges instead of points at distance $d/6$. Every path of length less than $d/2$ starting at $v$ stays in $P_v$. These are the local estimates from~\cite[Appendix~G]{DuboisIntrinsicDelaunayFull}.

    In the orientable case, that appendix proves $\operatorname{sys}(S_1)\geq d/(6r)$. To handle the non-orientable case, take the orientation double cover $\widetilde S_1$. It is obtained by the same cap construction on the lifted input triangulation, whose aspect ratio and minimum altitude are unchanged. Thus
    \[
        \operatorname{sys}(\widetilde S_1)\geq d/(6r).
    \]
    An orientation-preserving noncontractible loop in $S_1$ has a noncontractible closed lift of the same length. If the loop reverses orientation, its double traversal has a closed lift of twice the length, and this lift is also noncontractible. Indeed, its homotopy class could be trivial only if the original class had order two. The fundamental group of a compact surface is torsion-free except for the projective plane. If $S_1$ has boundary, it is not the projective plane. If it has no boundary, its flatness excludes the projective plane by Gauss--Bonnet. Consequently
    \[
        \operatorname{sys}(S_1)\geq d/(12r).
    \]

    Choose $s=d/(24r)$ and let $L$ be a strict upper bound within a constant factor of the maximum input edge length. The edges of the truncated triangulation have length $O(L)$, and $L/d=O(r)$. Hence $\log(2+L/s)=O(\log r)$. By \autoref{lemma_preprocessingflat}, $S_1$ admits an isometric triangulation of complexity $O(n\log r)$ and segment-happiness $O(\log n\log^2 r)$, computable in time $O(n\log^2 n\log^2 r)$.

    Put the caps back, as in~\cite[Appendix~G]{DuboisIntrinsicDelaunayFull}. To bound the resulting happiness, take any shortest path $\pi$ in $S$. Split it into maximal subpaths in cap closures and the intervening subpaths whose interiors avoid all caps. Each intervening subpath is a shortest path in $S_1$, so it meets each output edge in at most $O(\log n\log^2 r)$ connected components. The local triangular-star argument in that appendix shows that each cap subpath meets each output edge at most once.

    Furthermore, $\pi$ cannot visit the same cap twice. Indeed, the cap construction implies that a subpath leaving a cap and returning to it must leave the associated protected region. For points $x_0,x_1$ in two consecutive visits to $C_v$, the route through $v$ has length at most $d/3$. In contrast, reaching the exterior of $P_v$ from $x_0$ costs more than $d/2-d/6=d/3$. This contradicts shortestness. This argument, including the protected-region property used here, is local to the star of $v$ and is unchanged by orientation-reversing gluings elsewhere.

    There are $O(n)$ caps, so $\pi$ has $O(n)$ cap subpaths and intervening subpaths. Reinserting the caps therefore multiplies segment-happiness by at most $O(n)$, giving $O(n\log n\log^2 r)$. The final portalgon is triangular, so its happiness has the same asymptotic bound. Cap construction and reinsertion take linear time and add $O(n)$ triangles. The final complexity is consequently $O(n\log r)$, and constructing this portalgon takes $O(n\log^2 n\log^2 r)$ time. We next describe the additional bookkeeping needed to recover points on the input surface.

    It remains to explain how to recover points on the input surface. We retain the history of the geometric modifications, including the old faces and the coordinate transformations used at each step. Subdivisions and retriangulations inside a polygon can be reversed for a given point by locating it in an old face. We also retain the original coordinates of the caps. If the point belongs to a shared edge, either incident face gives a valid representation of the same surface point.

    The only modification requiring additional care is the change of cut in a biface, since the new cut may cross the old edges many times. We implement this step using the compressed geodesic-tracing procedure of \cite[Section~7]{EricksonNayyeriTracing}, retaining its history and coordinate transformations. Section~7.5 of that paper describes how to reverse this history while locating a point in the original triangulation. The same procedure applies to any point in the resulting decomposition: at each reversed step, one determines which old face contains the point and updates its local coordinates. The biface has constant complexity, so tracing a simple cut with $k$ crossings and recovering a point both take $O(1+\log(2+k))$ time. After tracing the cut, the remaining changes to obtain the new biface involve only a constant-size decomposition, whose coordinate transformations we also retain. Cuts that coincide with existing edges require no tracing, and a cut reaching a vertex is stopped there.
    
    This handles the individual biface replacements used in \cite[Appendix A]{DuboisIntrinsicDelaunayFull}. The other steps of a tube replacement are bounded-degree vertex deletions and merges of good bifaces, for which the local subdivisions can be retained explicitly. Thus every recorded modification can be reversed for a given point. The constructions take place within disks and annuli, so this tracking does not require orientability of the surrounding surface.
    
    For a conservative bound, put $N=n\log^2 n\log^2 r$. The original preprocessing, including the compressed tracing operations, takes $O(N)$ time. Retaining its history and, if needed, a full copy of the current representation at each recorded modification uses at most $O(N^2)$ time and space. There are $O(N)$ recorded modifications, and reversing any one of them costs at most $O(N)$, including the coordinate recovery through a compressed tracing history. Consequently, recovering a point costs $O(N^2)=O(n^2\log^4 n\log^4 r)$ time. Reversing the history preserves the surface point at every step and therefore evaluates a fixed isometry from the resulting portalgon to the input surface.
\end{proof}

\end{document}